\documentclass[11pt]{article}
\pdfoutput=1
\usepackage{jheppub}
\usepackage[usenames,dvipsnames,table]{xcolor}
\usepackage{graphicx,amsmath,amssymb,multirow,array,bm,booktabs}
\usepackage[mathscr]{eucal}
\usepackage[numbers,sort&compress]{natbib}
\usepackage{tikz}
\usetikzlibrary{arrows.meta, calc, decorations.pathreplacing}
\usepackage[breakable]{tcolorbox}
\usepackage{mathtools}
\usepackage{enumerate}

\definecolor{figO}{HTML}{BD511C}
\definecolor{figT}{HTML}{03836F}
\definecolor{figB}{HTML}{2D62B5}
\definecolor{figG}{HTML}{798187}
\colorlet{figfloor}{black!6}
\colorlet{figshade}{black!14}
\tikzset{
	figaxis/.style={-{Stealth[length=3.9pt,width=3.1pt]},figG,line width=.45pt},
	figaux/.style={figG,line width=.42pt},
	figpt/.style={circle,fill=black,inner sep=0pt,minimum size=3.6pt},
	figcorner/.style={circle,fill=black!55,inner sep=0pt,minimum size=3.2pt},
	figdot/.style={circle,fill=figO,inner sep=0pt,minimum size=3.4pt},
	figsample/.style={circle,inner sep=0pt,draw=white,fill=figO!85!black,
		minimum size=4.3pt,line width=.35pt},
	figlab/.style={font=\scriptsize,text=black},
	figlabg/.style={font=\scriptsize,text=black!73},
	figimag/.style={dash pattern=on 3pt off 2pt},
	figflow/.style={-{Stealth[length=3.6pt,width=3pt]}},
}
\newcommand{\figpaneltext}[2]{{\small\textbf{(#1)}\if\relax\detokenize{#2}\relax\else\enspace#2\fi}}
\newcommand{\figpanel}[2]{\par\vspace{4pt}\figpaneltext{#1}{#2}}

\makeatletter
\def\@fpheader{\phantom{Prepared for submission to JHEP}}
\makeatother

\def \sgn{\mbox{sgn\,}}
\def \Tr{\mbox{Tr\,}}

\newif\ifboard \boardtrue

\DeclareMathOperator{\dx}{d\!}                   
\newcommand{\dxn}[1][2]{\ensuremath{\mathrm{d}^{#1}}}
\renewcommand{\Re}{\ensuremath{\operatorname{Re}}}
\renewcommand{\Im}{\ensuremath{\operatorname{Im}}}

\DeclarePairedDelimiter{\absv}{\lvert}{\rvert}    
\DeclarePairedDelimiter{\sets}{\lbrace}{\rbrace}  
\DeclarePairedDelimiter{\pts}{(}{)}              
\DeclarePairedDelimiter{\ketv}{\lvert}{\rangle}   
\DeclarePairedDelimiter{\sq}{\lbrack}{\rbrack}   

\DeclarePairedDelimiterX\Sets[1]\{\}{
	
	#1
}
\DeclarePairedDelimiterX{\inner}[2]{\langle}{\rangle}{
	#1\,\delimsize\vert\,\mathopen{}#2
}
\DeclarePairedDelimiterX{\innerx}[2]{\langle}{\rangle}{
	#1\,,\,#2
}
\DeclarePairedDelimiterX{\braketv}[3]{\langle}{\rangle}{
	#1\delimsize\vert\mathopen{}#2\delimsize\vert\mathopen{}#3
}

\newcommand{\bbR}{\ensuremath{\mathbb{R}}}

\newcommand{\dif}[2]{\ensuremath{\frac{\dx #1}{\dx #2}}}

\newcommand{\pd}[2]{\ensuremath{\frac{\partial #1}{\partial #2}}}

\allowdisplaybreaks[4] 

\usepackage{cleveref}
\crefname{figure}{figure}{figures}
\usepackage{placeins}
\newtcolorbox{resultframe}{unbreakable,colback=white,colframe=black!55,boxrule=0.45pt,arc=0pt,left=6pt,right=6pt,top=3pt,bottom=4pt}

\AddToHook{cmd/appendix/before}{\crefalias{section}{appendix}\crefalias{subsection}{appendix}}

\title{Emergent Spacetime from Bilocal Fields in AdS\textsubscript{3} and dS\textsubscript{3}}

\author[a]{Vatsal Garg,}
\author[a,b]{Euihun Joung,}
\author[c]{Kyung-Sun Lee,}
\author[d]{Nohhyun Myung}
\author[a,b,e]{and Junggi Yoon}

\affiliation[a]{Department of Physics, College of Science, Kyung Hee University,\\ 26 Kyungheedae-ro, Dongdaemun-gu, Seoul 02447, Republic of Korea}
\affiliation[b]{Research Institute for Basic Sciences, Kyung Hee University,\\ 26 Kyungheedae-ro, Dongdaemun-gu, Seoul 02447, Republic of Korea}
\affiliation[c]{School of Physics, Korea Institute for Advanced Study,\\ 85 Hoegiro, Dongdaemun-gu, Seoul 02455, Republic of Korea}
\affiliation[d]{Institute for Theoretical and Mathematical Physics,
Lomonosov Moscow State University,\\ Leninskie Gory, GSP-1, Moscow, 119991, Russia}
\affiliation[e]{International Research Institute for Quantum Materials, Kyung Hee University,\\ 26 Kyungheedae-ro, Dongdaemun-gu, Seoul 02447, Republic of Korea}

\emailAdd{vatsal\_garg@khu.ac.kr}
\emailAdd{euihun.joung@khu.ac.kr}
\emailAdd{kyungsun.cogito.lee@gmail.com}
\emailAdd{nokhen.men@math.msu.ru}
\emailAdd{junggi.yoon@khu.ac.kr}

\abstract{
In bilocal holography the higher-spin dual of a large-$N$ vector model is reconstructed from the boundary theory. Its fields are the bilocal collective field written in new variables, and its interactions, order by order in $1/N$, are the vertices of the collective action. To see how spacetime emerges, we determine for a two-dimensional boundary where the bulk field built from a given bilocal is located. Matching the conformal generators of a bilocal on a Lorentzian boundary with the isometries of AdS$_3$, we construct the change of variables that carries a wave packet of the bilocal field at two points to a wave packet of the bulk field at one point. For a scalar family the image of the bilocal with the charges of a local operator lies at the maximum of the exact bulk wavefunction. For free constituents the matching has two kinds of solutions. A pair of opposite chiralities goes to a null ray of a bulk scalar, and a pair of the same chirality to a chiral field of higher spin on the boundary, as expected in three dimensions, where such fields do not propagate. Off shell, a bilocal whose image has zero spin goes to the geodesic that ends on its two points, and proper length along it is a rapidity of the boundary momenta. The entanglement entropy of an interval is $c/6$ times the range of this rapidity, the holographic UV cutoff bounds its Lorentz factor, and the $i\pi c/6$ of the timelike entanglement entropy comes from its imaginary part. The bilocals in the domain of dependence of an interval fill its entanglement wedge, and their momenta decide which bulk states they reach. On a Euclidean boundary the matching with $SO(1,3)$ gives maps to dS$_3$ that send a pair of points at future infinity either to the bifurcation circle of a static-patch horizon, half of which gives the real part of the de Sitter pseudo entropy, or to the worldlines of the static-patch observers.
}

\begin{document}
\maketitle

\section{Introduction}
\label{sec: intro}

In most applications of holography the bulk theory and the conformal field theory are given separately, and the dictionary between them is inferred by comparing the two. Large-$N$ vector models are a case in which the bulk theory can be reconstructed from the boundary conformal field theory. Their singlet sector is described by the bilocal collective field, whose action has $N$ as an overall factor, so that $\frac 1N$ is the coupling of the collective theory~\cite{Jevicki:1979mb,Das:2003vw}. Bilocal holography rewrites this collective description as a theory on anti-de Sitter space by a change of variables from the bilocal field to bulk fields~\cite{Das:2003vw,deMelloKoch:2010wdf,deMelloKoch:2012vc,Das:2012dt,deMelloKoch:2014mos,deMelloKoch:2014vnt,Jevicki:2015sla,Jevicki:2015pza,deMelloKoch:2018ivk,Aharony:2020omh,deMelloKoch:2021cni,deMelloKoch:2023ngh,deMelloKoch:2024juz,deMelloKoch:2024nfj,deMelloKoch:2026csf}. The bulk fields are new variables of the collective theory. Their quadratic action is the quadratic collective action written in these variables, and their interactions, order by order in $\frac 1N$, are the vertices of the collective action carried along by the same change of variables. The bulk dual, a higher-spin theory as expected for vector models~\cite{Klebanov:2002ja,Sezgin:2002rt,Gaberdiel:2010pz}, is thus reconstructed from the boundary theory together with its interactions, and the $\frac 1N$ expansion of the collective theory becomes the expansion of its quantum fields about the AdS background.

The central feature of bilocal holography is therefore that the bulk theory itself, with its fields, action and interactions, is reconstructed from the boundary CFT through its collective description. This complements the reconstruction of local bulk operators from boundary operators~\cite{Hamilton:2005ju,Hamilton:2006az} and entanglement wedge reconstruction~\cite{Jafferis:2015del,Dong:2016eik}, which apply to general holographic theories and express the fields of the bulk dual through boundary operators. In a vector model the first of these also follows from the change of variables. At leading order in $\frac1N$ the part of the bulk field built from the conformal family of one primary operator is the representation of Hamilton, Kabat, Lifschytz and Lowe~(HKLL), a smearing of this operator over the boundary. The change of variables of the collective field gives in this way the HKLL representation of the higher-spin fields of every even spin in $\operatorname{AdS}_4$~\cite{deMelloKoch:2014vnt,deMelloKoch:2026csf}. Anti-de Sitter space enters through its isometry group, which is also the conformal group of the boundary. The new variables are chosen so that the conformal generators act on them as the isometries of AdS.

This change of variables was constructed explicitly in the canonical formulation of the collective theory~\cite{deMelloKoch:2010wdf,deMelloKoch:2014vnt}, and its covariant form was given in~\cite{deMelloKoch:2018ivk}. The map is one-to-one, and the collective vertices give the bulk Witten diagrams. For a two-dimensional boundary the map is a change of variables from the momenta of the two points to the momenta of $\operatorname{AdS}_3$ and an angle conjugate to the spin.

The bulk theory obtained from the collective field is gauge fixed. The collective field is an $O(N)$ singlet and contains only physical degrees of freedom, so the bulk fields built from it carry no gauge redundancy. In the canonical formulation they are the higher-spin fields in light-cone gauge at equal light-cone time~\cite{Metsaev:1999ui,deMelloKoch:2010wdf} and in a timelike gauge at equal time~\cite{deMelloKoch:2014vnt}, and their relation to covariant gauges was worked out in~\cite{deMelloKoch:2014mos}. In the gauge produced by the construction the background is AdS space, and the quantum fields of the $\frac1N$ expansion propagate on it, as in any perturbative treatment of gravity about a fixed background. The geodesics, lightcones and wedges of this paper are those of this background.

To read the reconstructed bulk theory as a theory in spacetime, one needs to know where in the bulk the field built from a given bilocal is located, and which bulk region is built from the bilocals of a boundary region. The change of variables of~\cite{deMelloKoch:2018ivk} is made in momentum space and does not show this directly. Through these questions the geometric statements of holography, about geodesics, entanglement wedges and horizons, enter a bulk theory reconstructed from the boundary. In this paper we answer them for a two-dimensional boundary.

In position space the change of variables is an integral transform, and for a wave packet it is dominated by the stationary point of its phase. A wave packet of the bilocal field concentrated near two boundary points, with definite momenta, is mapped to a wave packet of the bulk field concentrated near one bulk point, with a definite bulk momentum and spin. The relation between the two is a canonical transformation from the phase space of the bilocal to that of a spinning particle in $\operatorname{AdS}_3$. We call the bulk point the image of the bilocal and, for brevity, speak of a particle, which stands for the localized wave packet of the bulk field. Each statement about images is a statement about where the bulk field built from bilocals is concentrated. For a single scalar family the map of fields is known exactly, and for the state created by a local operator the image of the bilocal with the same conformal charges lies at the maximum of the exact bulk wavefunction.

We construct the maps from the conformal generators. A pair of points of a Lorentzian boundary has a causal diamond, and the momenta of the pair define a corner momentum at each of the other two corners of the diamond. The on-shell maps, constructed here from the generators of free constituents, describe the bilocals of the canonical formulation. A pair of opposite chiralities goes to a null ray, and the point of the ray at a given time has the form of the canonical maps in timelike~\cite{deMelloKoch:2014vnt} and light-cone~\cite{deMelloKoch:2010wdf} quantization. The covariant map is constructed here for a Lorentzian boundary. It is related to the momentum-space map of~\cite{deMelloKoch:2018ivk} by a canonical transformation that keeps every conformal charge, and with it a spacelike pair, whose bulk image has zero spin, goes to the geodesic that ends on it. On a Euclidean boundary the same matching, now with the conformal group $SO(1,3)$ of the plane, which is also the isometry group of $\operatorname{dS}_3$, gives real maps to $\operatorname{dS}_3$ directly. These maps are also continuations of two of the maps to $\operatorname{AdS}_3$. A bilocal construction of higher-spin de Sitter space in four dimensions was given in~\cite{Das:2012dt}.

The on-shell maps show how the bulk degrees of freedom are organized in three dimensions. A free constituent is left- or right-moving, and the bilocal field splits into components of the types (L,L), (R,R), (L,R) and (R,L). At a given time an on-shell bilocal has the phase space of two massless particles, which has two dimensions fewer than that of a spinning particle in the bulk, so the matching of the generators removes one pair of bulk variables. It has two kinds of solutions. For the types (L,R) and (R,L) the spin pair $(\theta,p_\theta)$ drops out. A component of these types is a local scalar operator at a corner of the diamond, its exact kernel is the mode expansion of a single bulk scalar field, and its image is a null geodesic that leaves this corner into the bulk (type (L,R)), or arrives at it (type (R,L)). For the types (L,L) and (R,R), which generate the conserved higher-spin currents, the radial pair drops out instead. Their image is a chiral field on the boundary whose spin is the weight of the pair, and they have no image in the interior. This is the content of the three-dimensional bulk theory, whose higher-spin gauge fields are described by a Chern--Simons theory without propagating degrees of freedom~\cite{Blencowe:1988gj,Campoleoni:2010zq,Henneaux:2010xg}, and whose propagating fields are scalars~\cite{Gaberdiel:2010pz}. Since the higher-spin sector does not propagate, geometric statements in such a theory might seem to have no meaning. The geodesics of this paper are where the wave packets of the propagating scalars are concentrated, on the gauge-fixed background of the construction.

Under the covariant map a pair whose bulk image has zero spin goes to a point of the geodesic that ends on it, set by the mean rapidity of its corner momenta, and proper length along the geodesic is measured by changes in this rapidity. Holographic entropies, which are proportional to the lengths of such geodesics, thus become ranges of a boundary rapidity. The entanglement entropy of an interval~\cite{Ryu:2006bv} is $\frac c6$ times the range of the rapidity, the holographic UV cutoff is a bound on the Lorentz factor of a corner momentum, and the imaginary part $\frac{i\pi c}{6}$ of the timelike entanglement entropy~\cite{Doi:2022iyj,Doi:2023zaf} comes from the imaginary part $\frac{i\pi}{2}$ of the rapidity of a timelike pair, counted once at each end. These entropies are fixed by conformal symmetry in any $\operatorname{CFT}_2$~\cite{Holzhey:1994we,Calabrese:2004eu}; in the reconstructed bulk theory they are lengths along which the images of bilocals move.

The real scalar images of bilocals supported in the domain of dependence of an interval fill its entanglement wedge, and every point of the wedge is reached. In the phase space of the bulk particle the statement is finer. A bulk state, a point of the wedge together with a velocity, is the image of a bilocal supported in the domain of dependence only if its velocity along the interval is small enough, and the scalar bulk states divide into those reached from the diamond of the interval, those reached from the diamond of its complement, and those reached from neither. In $\operatorname{dS}_3$ a pair of points at future infinity goes either to the bifurcation circle of a static-patch horizon, half of which gives the real part of the de Sitter pseudo entropy, or to the worldlines of the static-patch observers that end on the two points.

The maps use only the conformal group and do not depend on the state. In a companion paper~\cite{PaperII} we carry them to global $\operatorname{AdS}_3$, to conical defects and to BTZ black holes, where the horizon and the defect are images of bilocals at the fixed points of the identification, and to other patches of $\operatorname{dS}_3$. We also apply the map there to a local quench, in which the infalling particle of the momentum/complexity correspondence~\cite{Caputa:2024sux,Li:2025fqz} is the image of the bilocal that carries the conformal charges of the state.

Bulk geometry has been attached to pairs of boundary points before. In the light-front formulation of bilocal holography for $\operatorname{AdS}_4$~\cite{deMelloKoch:2021cni}, a bilocal at equal light-cone time, written in the momenta conjugate to the other light-cone coordinate, lies on the semicircle that ends on its two points, at an angle fixed by the ratio of its momenta. The bilocals in a strip then explore the region bounded by the Ryu--Takayanagi surface at every value of the other light-cone coordinate. This gave a microscopic account of entanglement wedge reconstruction, of quantum error correction and of the holography of information in bilocal holography~\cite{deMelloKoch:2021cni,deMelloKoch:2022sul}, and bulk locality has been used to fix the map~\cite{deMelloKoch:2024juz}. In kinematic space~\cite{Czech:2015qta,Czech:2016xec,deBoer:2016pqk} a pair of points corresponds to the geodesic that ends on it, and the OPE block of a scalar family is the bulk field integrated over that geodesic. Here the maps are written in all four coordinates of the bilocal. A bilocal with given momenta goes to a definite point of $\operatorname{AdS}_3$, with no coordinate left free, and the bilocals of a causal diamond fill the entanglement wedge, including its extent in time.

\Cref{sec:bilocalbulk} reviews the collective field and the map of fields, and compares the image with the exact bulk wavefunction of a scalar family. \Cref{sec:conv} introduces the two phase spaces, the causal diamond of a pair of points with its corners, and the momenta and rapidities at the corners, and \cref{tab:symbols} collects these symbols. \Cref{sec:bilocalmaps} recalls the three forms of a bilocal map, constructs the on-shell maps and the covariant map from the conformal generators, and derives where they place a bilocal. The maps of this paper are listed in \cref{tab:maps}, together with the equations that give each of them in terms of the boundary points and momenta. \Cref{sec:geodesics} shows that proper length along the geodesic is measured by the mean rapidity of the corner momenta and obtains from it the entanglement entropy, the holographic UV cutoff and the timelike entanglement entropy. \Cref{sec:bulkregions} shows that the bilocals supported in the domain of dependence of an interval fill its entanglement wedge and determines which bulk states they reach. \Cref{sec:dS} constructs the maps to $\operatorname{dS}_3$ from the generators of $SO(1,3)$ and relates their images to the de Sitter pseudo entropy. In \cref{sec:discussion} we discuss the questions that the dynamics of the collective theory has to answer, among them the entropy of two intervals, for which the free vector model differs from a holographic CFT, and whether the locality of the collective vertices selects one of the maps. The appendices contain the construction of the maps in chiral canonical variables (\cref{app:construction}), the other solutions of the matching (\cref{app:othersolutions}), the description of a bulk point by a M\"obius map of the boundary (\cref{app:mobius}), the derivation of the spinning particle from the embedding space (\cref{app:embeddingSpin}), the comparison with the quantum Casimir (\cref{app:quantumcorrection}), the images with spin (\cref{app:spinning}), the containment of the canonical image (\cref{app:containment}) and the bilocals that connect two intervals (\cref{app:connectedwedge}).

\section{Bilocal fields and bulk fields}
\label{sec:bilocalbulk}
This section summarizes the framework in which the maps of this paper arise, following references~\cite{deMelloKoch:2010wdf, deMelloKoch:2014vnt,deMelloKoch:2012vc,deMelloKoch:2018ivk}, and states what is computed within it. 

\subsection{Collective field}
We consider $N$ free scalar fields, $\phi_i(x)$ with $i = 1,\ldots, N$, in $d$ dimensions and restrict our analysis to the singlet sector of $O(N)$. The singlets are functions of the bilocal field
\begin{equation}
	\Phi(x_1, x_2) = \frac1N\sum_{i=1}^N \phi_i(x_1)\phi_i(x_2)\,,
\end{equation}
and changing variables from $\phi_i$ to $\Phi$ in the path integral gives
\begin{equation}
	Z = \int\mathcal D\Phi\;\mu(\Phi)e^{-NS_{\rm col}[\Phi]},\qquad S_{\rm col}[\Phi] = S[\Phi] - \frac12\Tr\log\Phi\,,
\end{equation}
where $S[\Phi]$ is the original action written in terms of $\Phi$ and the second term comes from the Jacobian. Since $N$ appears only as an overall factor, $\frac 1N$ is the coupling constant of the collective theory. The saddle point $\Phi_0(x_1, x_2)$ is the two-point function of $\phi$. If we write 
\begin{equation}
	\Phi = \Phi_0 + \frac{1}{\sqrt N}\eta\,,
\end{equation}
then the fluctuation $\eta(x_1, x_2)$ has a quadratic action whose kernel is the bilocal Laplacian, built from the wave operators of the two points, and vertices of order $N^{1 -\frac n2}$ for $n\geq 3$. Its propagator is 
\begin{equation}
	\Phi_0(x_1, x_3)\Phi_0(x_2, x_4) + \Phi_0(x_1, x_4)\Phi_0(x_2, x_3)\,.
\end{equation}
For fermions the construction is analogous, with spinor indices on the bilocal and Grassmann signs in the Wick contractions. 

The action above is the covariant, or Lagrangian, formulation of the collective theory. The bilocal field depends on two spacetime points, each with its own time, and is off shell. Its map to the bulk is a covariant map, first given in~\cite{deMelloKoch:2018ivk}, and the covariant map $\mathsf M$ of this paper belongs to this formulation. In the canonical, or Hamiltonian, formulation the two points are taken at a common time, the bilocal depends on the two spatial positions, and its dynamics is given by the collective Hamiltonian~\cite{Jevicki:1979mb}. The map is then a map of phase space at a fixed time, constructed in light-cone~\cite{deMelloKoch:2010wdf} and in timelike~\cite{deMelloKoch:2014vnt} quantization. At quadratic order the collective Hamiltonian has the spectrum of two free constituents on shell, so this formulation describes bilocals of on-shell constituents. We do not use the collective Hamiltonian, but we use the conformal generators of its constituents. At quadratic order these are the generators of free massless particles, and matching them with the generators of the bulk gives the on-shell maps of \cref{subsec:onshellAdS}. For a pair of a left- and a right-moving constituent the bilocal does not fix the bulk time, the equal-time gauge gives the form of the canonical maps, and the on-shell map is the limit of the covariant map for on-shell constituents. For a pair of constituents of the same chirality the covariant map has no regular limit, and the on-shell matching gives a map of a different kind.

\subsection{Map of fields}

The field $\eta(x_1, x_2)$ is a function of two spacetime points. In the path integral it is off shell, \emph{i.e.} it is not restricted to products of solutions of the free equation. For $d=2$, it depends on four variables $u_1^\pm, u_2^\pm$, with $u^\pm = t\pm x$, and its Fourier transform $\tilde \eta(k)$ on the four momenta $k = (k_{1\,+}, k_{2\,+}, k_{1\,-}, k_{2\,-})$. The bulk fields are the higher-spin fields on $\operatorname{AdS}_3$. A field of spin $s$ carries a polarization, and once the constraints of the higher-spin field are solved, the polarization is described by a single angle $\theta$ (\cref{app:embeddingSpin}). We collect the fields of all spins into one generating function,
\begin{equation}
	H(x^\pm, z, \theta) = \sum_{s\in\mathbb Z} e^{-is\theta}H_s(x^\pm, z)\,,
\end{equation}
whose Fourier mode in $\theta$ is the field of spin $s$. Here $x^\pm = T\pm X$ and $z$ are the Poincar\'e coordinates of $\operatorname{AdS}_3$, with time $T$, boundary coordinate $X$ and radial coordinate $z$, and the boundary is at $z=0$. The metric is given in \cref{eq:AdSmetric}. Like the bilocal field, $H$ depends on four variables. In~\cite{deMelloKoch:2018ivk} the space of $(x^\pm, z, \theta)$ is called the spinning $\operatorname{AdS}$ space and written $\operatorname{AdS}_3\times S^1$. The circle is the space of polarizations, not an extra dimension of spacetime. On shell a free constituent in two dimensions is left-moving (L) or right-moving (R), and the on-shell bilocals are of the types (L,L), (R,R), (L,R) and (R,L). Expanded about one of its points, a separated bilocal of the first two types generates the conserved higher-spin currents and their descendants. 

Let $\tilde H(p_\pm, p_z, \theta)$ be the Fourier transform of $H$ in the Poincar\'e coordinates at fixed $\theta$. In \cite{deMelloKoch:2018ivk} the bulk field is obtained from the bilocal field by a change of variables in momentum space. The bulk momenta and the spin angle are functions of the boundary momenta alone, 
\begin{equation}
	(p_\pm, p_z, \theta) = (p_{\pm}(k), p_z(k), \theta(k)),\qquad \tilde H(p_\pm, p_z, \theta) = \mathcal J^{-1}\tilde \eta (k)\,,\label{eq:momentummap}
\end{equation}
where 
\begin{equation}
	\mathcal J = \absv*{\pd{(p_+, p_-, p_z, \theta)}{(k_{1\,+}, k_{2\,+}, k_{1\,-}, k_{2\,-})}}
\end{equation}
is the Jacobian of the change of variables so that $\dx p_+ \dx p_- \dx p_z \dx \theta = \mathcal J\dxn[4]k$. We take the amplitudes to be densities with respect to these measures, unlike~\cite{deMelloKoch:2018ivk}, and then the Jacobian cancels in the measure
\begin{equation}
	\dx p_+\dx p_-\dx p_z\dx \theta \tilde H = \dxn[4]k \tilde \eta\,.
\end{equation}
The functions in \cref{eq:momentummap} are determined by the conformal group, up to the freedom described in \cref{subsec:matching}. The change of variables is chosen to match the classical conformal generators of the bilocal with
the isometry generators of $\operatorname{AdS}_3$,
including their spin contributions. With the normalization of the fluctuation used in \cite{deMelloKoch:2018ivk} the quadratic kernel of the collective action commutes with the conformal group and is a function of the two Casimir operators. In the bulk variables it becomes, for each spin, a product of the two Klein--Gordon operators on $\operatorname{AdS}_3$, one of which carries the physical pole.

The vertices of the collective action are carried along by the same change of variables and give the bulk interactions and the Witten diagrams order by order in $\frac{1}{N}$. In position space the change of variables is an integral transform, 
\begin{equation}
	\begin{gathered}
		H(x^\pm, z, \theta) = \int_{\mathcal U}\dxn[4]k\; \delta_{2\pi}(\theta- \theta(k)) e^{-i\sq*{p_+(k)x^+ + p_-(k)x^- + p_z(k)z}}\tilde\eta(k)\,,\\
		\tilde{\eta}(k) = \int \dxn[4]u\; e^{ik\cdot u} \eta(u_1, u_2)\,,
	\end{gathered}\label{eq:mapkernel}
\end{equation}
where $k\cdot u = \sum_{a=1}^2 (k_{a\,+}u^+_a + k_{a\,-}u^-_a)$. The signs of the exponents are those given in \cref{subsec:signs}, in which a mode of momentum $k$ is $e^{-ik\cdot u}$. The integral runs over a region $\mathcal U$ of real momenta on which the momentum-space map is real, regular and one to one, such as the sheet of positive momenta of the covariant map. We call such a region a regular chart. The function $\delta_{2\pi}(\theta) = \sum_{n\in \mathbb Z}\delta(\theta - 2\pi n)$ is the delta function on the circle.

The transformation \cref{eq:mapkernel} is motivated by
the Clebsch--Gordan decomposition of the tensor product
of the two constituent representations. Its irreducible
components are labelled by the weights $(h,\bar h)$,
corresponding to bulk fields of dimension $h+\bar h$
and spin $h-\bar h$. The canonical transformation
matches the classical conformal generators on the two
phase spaces. However, the momentum-space change of
variables alone does not provide an exact quantum
intertwiner, as discussed in \cref{app:quantumcorrection}. For a three-dimensional boundary the decomposition is the theorem of Flato and Fronsdal that the product of two singletons is the sum of the massless higher-spin representations~\cite{Flato:1978qz}, and the bilocal map as the solution of this Clebsch--Gordan problem was discussed in~\cite{deMelloKoch:2014vnt,deMelloKoch:2023ngh,deMelloKoch:2024juz,deMelloKoch:2026csf}. The kernel of Ref.~\cite{deMelloKoch:2018ivk} is a sum over conformal partial waves, which are the Clebsch--Gordan coefficients in position space. The canonical transformation below is the classical limit of this decomposition. The phase space of the bilocal, the product of the phase spaces of the two constituents, decomposes into the coadjoint orbits of weights $(h,\bar h)$, which are those of the spinning particle.

Now take a configuration of the bilocal field $\eta(u_1, u_2)$ that is a wave packet on the space of pairs of points. As a function of the four variables $u^\pm_1, u^\pm_2$ it is concentrated near a pair of points $(u_1, u_2)$, and its Fourier transform $\tilde\eta(k)$ is concentrated near the momenta $(k_1, k_2)$. We call it a bilocal wave packet. The integral \cref{eq:mapkernel} is then dominated by the stationary point of the phase, at fixed $\theta(k)$, which is imposed with a Lagrange multiplier $p_\theta$,
\begin{equation}
	u^\pm_a = \pd{}{k_{a\,\pm}}\sq*{p_+(k)x^+ + p_-(k)x^- + p_z(k)z - p_\theta\theta(k)}\,.\label{eq:statphase}
\end{equation}
These four equations when solved for $x^\pm, z$ and $p_\theta$ complete \cref{eq:momentummap} to a canonical transformation from the bilocal phase space $(u^\pm_a, k_{a\,\pm})$ to the phase space $(x^\pm, z, \theta, p_\pm, p_z, p_\theta)$ of a spinning particle in $\operatorname{AdS}_3$. The canonical transformation is the classical content of the kernel \cref{eq:mapkernel}, \emph{i.e.} a bilocal wave packet at $(u,k)$ produces a bulk wave packet at the image point, with the image momentum and spin. The particle is the semiclassical limit of the bulk field and for wave packets with momenta in $\mathcal U$, a statement about the image of a bilocal is a statement about where the transformation \cref{eq:mapkernel} concentrates. For a state whose momentum support lies outside every regular chart, the transformation is not defined and the image is used only for a classical bilocal  that carries the conformal charges of the state.

The semiclassical limit used here is not the large-$N$ limit. At leading order in $\frac1N$ the fluctuation $\eta$ is a free field, and \cref{eq:mapkernel} is a linear transform between free fields, which applies to every wavefunction with momentum support in $\mathcal U$. The expansion in $\frac1N$ organizes the interactions of these fields. The stationary-phase evaluation is an expansion in the inverse of the weights carried by the wave packet. A packet of weights $(h,\bar h)$ is concentrated near its image when the weights are large, and the corrections to the classical map are of relative order $\frac1h$. An example is the Casimir, whose classical value $h^2$ differs from the quantum value $h(h-1)$ at this order (\cref{app:quantumcorrection}).

The statements of this paper are made in this semiclassical limit. In one case they can be checked against an exact map of fields. For the part of the bilocal field in the conformal family of a single scalar primary operator, that is the primary and its descendants, the map is known in closed form, and in \cref{subsec:scalarfamilyexactmap} the classical image is compared with the exact bulk wavefunction. The momentum-space form \cref{eq:momentummap} is explicit, but the transform \cref{eq:mapkernel} is defined here only on a chart $\mathcal U$, and its position-space kernel has not been constructed. Extending it to all real momenta, including the sectors of signs of the momenta in which the square roots that appear in the map are imaginary, requires a prescription for gluing the sheets of the roots or a choice of contour. The momentum-space map of~\cite{deMelloKoch:2018ivk} is the exchanged map denoted by $\mathsf M_\sigma$ in \cref{eq:familyI}, and the covariant map $\mathsf M$ of this paper, under which a pair whose image has zero spin goes to the geodesic that ends on its two points, is its composition with the exchange $\sigma$ of the minus components of the two points. Both are canonical on their regular charts, and the stationary-phase interpretation applies to either. 

At leading order in $\frac 1N$, a singlet bilinear $O$ acting on the vacuum creates one quantum of $\eta$, with wavefunction,
\begin{equation}
	\Psi(x_1, x_2) = \braketv{0}{\eta(x_1,x_2)O}{0}\,.\label{eq:singlequantum}
\end{equation}
Its image under the transformation \cref{eq:mapkernel}, when its momentum support lies in $\mathcal U$, is the wavefunction of one particle of the bulk field. The two regimes should be distinguished. If $\Psi$ is concentrated in phase space, on a scale much smaller than the separation of the two points, the classical image describes it directly. Otherwise, as for the lightest operators of a free theory, what remains meaningful classically is the set of expectation values of the six conformal generators in the state. These define a point of a coadjoint orbit of $SL(2,\mathbb R)\times SL(2,\mathbb R)$, equivalently a timelike geodesic in the bulk, and a classical bilocal with the same six charges is a representative of the state rather than a picture of its wavefunction. In the companion paper~\cite{PaperII} we use the map in the second way, for the state created by a local operator. Its wavefunction \cref{eq:singlequantum} is an $SL(2,\mathbb R)$ coherent state, and the expectation values of the six charges are known exactly. 

In the classical phase space the two constituents of the bilocal are labelled. The field $\eta(x_1, x_2)$ of the bosonic model is symmetric in $x_1$ and $x_2$, so its wavefunctions are invariant under the exchange of those positions and their corresponding momenta. On the bilocal maps this exchange sends the image to the antipodal point $-X$ of the embedding space, which has $z \to -z$ in Poincar\'e coordinates, and reverses the sign of $p_\theta$. Here $p_\theta$, the momentum conjugate to $\theta$, is the spin with its sign, as in two-dimensional conformal field theory, so spins $s$ and $-s$ are related by parity.

\subsection{Exact map for a scalar family}\label{subsec:scalarfamilyexactmap}
For a single conformal family the map of fields is known exactly and the classical statements can be compared with it. The product of two constituents is a sum over the conformal families that appear in it, so the bilocal field is a sum of terms, one for each family. These terms are the OPE blocks of~\cite{Czech:2016xec}, and the space of pairs of points on which they live is also studied in~\cite{deBoer:2016pqk}. Consider the family of a scalar primary $O$ of dimension $\Delta$, with $h = \bar h = \frac{\Delta}{2}$. Its bulk dual is a scalar field on $\operatorname{AdS}_3$, which we denote by $\chi_\Delta$ to distinguish it from the field $H$ in \cref{eq:mapkernel}. With 
\begin{equation}
	O(u) = \int\dx k_+\dx k_-\; e^{-i\pts{k_+ u^+  + k_- u^-}}\tilde O(k_+, k_-)\,,
\end{equation}
where $k_\pm$ are the (boundary) momenta of the operator, the relation between $O$ and $\chi_\Delta$ is
\begin{equation}
	\chi_\Delta(x^\pm, z) = z\int_{k_+k_->0} \dx k_+\dx k_-\; (k_+ k_-)^{-\frac{\Delta - 1}{2}} J_{\Delta - 1}\pts*{2z\sqrt{k_+k_-}}e^{-i\pts{k_+ x^+ + k_- x^-}}\tilde O(k_+, k_-)\,,\label{eq:scalarfamilymap}
\end{equation}
where $J_{\Delta-1}$ is the Bessel function of the first kind, and for a state created from the vacuum only $k_\pm > 0$ contributes. The right-hand side (RHS) solves the Klein--Gordon equation of the Poincar\'e metric, 
\begin{equation}
	z^2 (\partial_z^2 - 4\partial_+\partial_-)\chi_\Delta - z\partial_z\chi_\Delta = \Delta(\Delta - 2)\chi_\Delta\,.\label{eq:PoincareKGscalar}
\end{equation}
The field $\chi_\Delta$ behaves as $z^\Delta\frac{O(u)}{\Gamma(\Delta)}$ at $u^\pm = x^\pm$ for $z\to 0$. It is the expansion of a normalizable bulk field in modes, as used in~\cite{Hamilton:2006az}. The relation to the plane waves of \cref{eq:mapkernel} is Poisson's integral for the Bessel function. For $\Delta>\frac{1}{2}$,
\begin{equation}
	\frac{zJ_{\Delta-1}\pts*{2z\sqrt{k_+k_-}}}{(k_+k_-)^{\frac{\Delta-1}{2}}} = \frac{z^\Delta}{\sqrt\pi\Gamma(\Delta-\frac12)}\int_0^\pi \dx \varphi\; \sin^{2\Delta-2}\varphi e^{-ip_z z}\,,\label{eq:poisson}
\end{equation}
where $p_z = -2\sqrt{k_+k_-}\cos\varphi$. The kernel of \cref{eq:scalarfamilymap} is thus $z^\Delta$ times a superposition of plane waves $e^{-i(p_+x^+ + p_-x^- + p_z z)}$ of \cref{eq:mapkernel}, with bulk momenta $p_\pm = k_\pm$ and $p_z$ parametrized by an angle $\varphi$ as in \cref{subsec:mapR}, integrated over the angle with weight $\sin^{2\Delta - 2}\varphi$. For $z\sqrt{k_+k_-}\gg 1$, the integral is dominated by its endpoints and gives two waves $e^{\pm2iz\sqrt{k_+k_-}}$ where $p^2_z = 4p_+p_-$ and the bulk momentum is null. The wave with $+$ sign moves into the bulk and is associated with the on-shell map of \cref{subsec:onshellAdS}, and the other one is its reflection. 

\begin{figure}[htbp]
	\centering
	\begin{minipage}[b]{.47\textwidth}\centering
		\begin{tikzpicture}[x=1.45cm,y=2.3cm]
			\draw[figaxis] (0,0)--(3.35,0) node[right,figlab]{$z$};
			\draw[figaxis] (0,0)--(0,1.22) node[above,figlab]{$\bigl(\absv{\braketv{0}{\chi_\Delta}{\psi}}/\Gamma(\Delta)\bigr)^{1/\Delta}$};
			\draw[figaux,dashed] (0,1)--(3.1,1); \node[figlabg,left] at (0,1) {$\frac{1}{2\epsilon}$};
			\draw[black!70,line width=.8pt] plot[domain=0.01:3.2,samples=120] (\x,{\x/sqrt((\x*\x+0.25)^2)});
			\draw[figT,line width=.8pt,dash pattern=on 4pt off 2pt] plot[domain=0.01:3.2,samples=120] (\x,{\x/sqrt((\x*\x-1+0.25)^2+4*0.25*1)});
			\draw[figB,line width=.8pt,dash pattern=on 1.5pt off 1.5pt] plot[domain=0.01:3.2,samples=120] (\x,{\x/sqrt((\x*\x-4+0.25)^2+4*0.25*4)});
			\node[figsample] at (0.5,1) {}; \node[figsample] at (1.1180,1) {}; \node[figsample] at (2.0616,1) {};
			\node[figlab,anchor=south] at (0.5,1.05) {$T=0$};
			\node[figlab,anchor=south,text=figT] at (1.118,1.05) {$T=1$};
			\node[figlab,anchor=south,text=figB] at (2.0616,1.05) {$T=2$};
		\end{tikzpicture}
		\figpanel{a}{the modulus on the line $X=x_0$}
	\end{minipage}\hfill
	\begin{minipage}[b]{.47\textwidth}\centering
		\begin{tikzpicture}[x=1.45cm,y=0.62cm]
			\draw[figaxis] (0,0)--(3.35,0) node[right,figlab]{$z$};
			\draw[figaxis] (0,-2.6)--(0,2.75) node[above,figlab]{$T$};
			\begin{scope}[x={(0cm,0.62cm)},y={(1.45cm,0cm)}]
				\draw[figO,line width=1pt] plot[domain=-2.4:2.4,samples=80] (\x,{sqrt(\x*\x+0.25)});
				\draw[figO,figflow,line width=1pt] (1.6,{sqrt(1.6*1.6+0.25)})--(1.75,{sqrt(1.75*1.75+0.25)});
			\end{scope}
			\node[figsample] at (0.5,0) {}; \node[figsample] at (1.1180,1) {}; \node[figsample] at (2.0616,2) {};
			\draw[figaux] (0.5,0)--(0.5,-0.12) node[below,figlabg]{$\epsilon$};
			\node[figlab,anchor=west,text=figO] at (1.85,-1.05) {$z=\sqrt{T^2+\epsilon^2}$};
		\end{tikzpicture}
		\figpanel{b}{the line of maxima}
	\end{minipage}
	\caption{The exact bulk wavefunction \cref{eq:quenchwave} of a scalar family in the state $e^{-\epsilon H}O(x_0)\ketv{0}$, for $\epsilon=\frac12$. (a) On the line $X=x_0$ the magnitude of the wavefunction is $\Gamma(\Delta)\,\bigl(z/\absv{z^2-(T-i\epsilon)^2}\bigr)^\Delta$. Its $\Delta$-th root, divided by $\Gamma(\Delta)^{1/\Delta}$, is drawn against the depth at the times $T=0,1,2$. At each time it peaks at $z=\sqrt{T^2+\epsilon^2}$ with the same height $\frac1{2\epsilon}$. (b) The line of maxima \cref{eq:quenchpeak} in the plane of $z$ and $T$ (orange), with the maxima of (a) as dots. It is the worldline of the image of the bilocal with the charges of the state.}
	\label{fig:scalarpeak}
\end{figure}
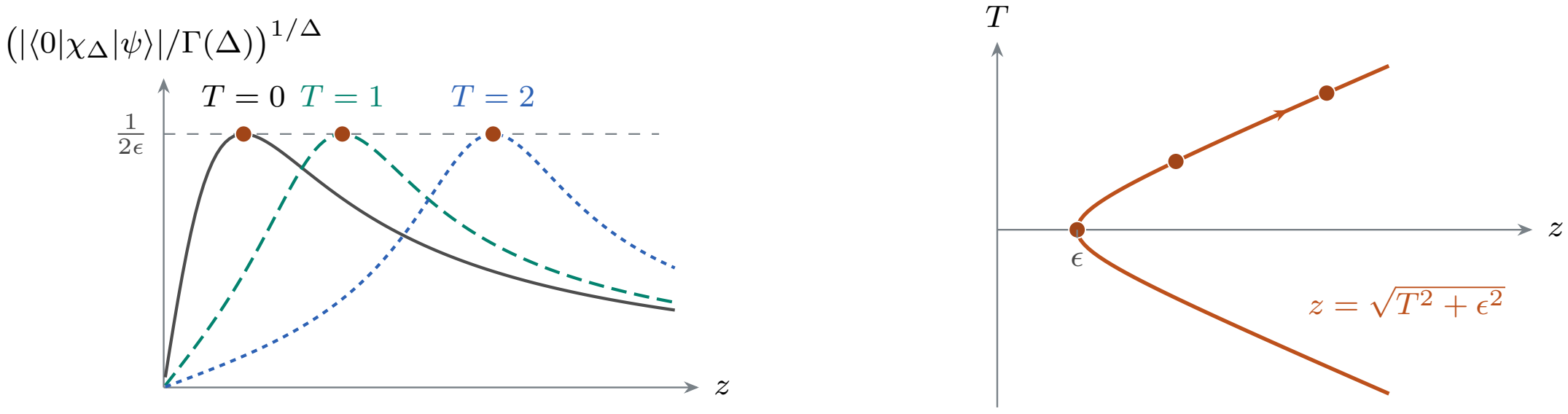

Let the family be excited by the operator itself in the state $\ketv \psi = e^{-\epsilon H}O(x_0)\ketv 0$ with $\epsilon > 0$. Here $H$ is the Hamiltonian of the boundary theory, not the bulk field of \cref{eq:mapkernel}, and $\epsilon$ is a smearing scale, which is unrelated to the cutoff $\epsilon$ of the later sections. At leading order in $\frac 1N$, this state contains one particle of the family and its wavefunction on the boundary is the matrix element, 
\begin{equation}
	\braketv{0}{O(u)}{\psi}\propto \sq*{(u^+ - u^+_0)(u^- - u^-_0)}^{-\Delta}\,,
\end{equation}
where $u^\pm_0 = \pm x_0 + i\epsilon$. We normalize $\ketv\psi$ so that the Fourier amplitude of the wavefunction is 
\begin{equation}
	(k_+k_-)^{\Delta-1}e^{i\pts{k_+u^+_0 + k_-u^-_0}}\,,\quad(k_{\pm}>0)\,.
\end{equation}
Then the wavefunction of the particle in the bulk is
\begin{equation}
	\braketv{0}{\chi_\Delta(x^\pm, z)}{\psi} = \Gamma(\Delta)\sq*{\frac{z}{z^2 - (x^+ - u^+_0)(x^- - u^-_0)}}^{\Delta}\,,\label{eq:quenchwave}
\end{equation}
which is the bulk-to-boundary propagator from the complex boundary point $u_0$. Its denominator obeys,
\begin{equation}
	\absv*{z^2 - (x^+ - u^+_0)(x^- - u^-_0)}^2 - 4\epsilon^2 z^2 = (z^2 + (X- x_0)^2 - T^2 - \epsilon^2)^2 + 4\epsilon^2(X-x_0)^2\geq 0\,,
\end{equation}
so at fixed $T$ the magnitude of the wavefunction \cref{eq:quenchwave} is largest at 
\begin{equation}
	X = x_0,\qquad z = \sqrt{T^2 + \epsilon^2}\,.\label{eq:quenchpeak}
\end{equation}
At $T=0$ the denominator is real, and the wavefunction depends only on the geodesic distance $\varrho$, on the slice $T=0$, between the point $(X,z)$ and the maximum $(x_0,\epsilon)$,
\begin{equation}
	\braketv{0}{\chi_\Delta}{\psi}\Big\rvert_{T=0} = \frac{\Gamma(\Delta)}{(2\epsilon)^{\Delta}}\operatorname{sech}^\Delta\varrho,\qquad \cosh\varrho = \frac{z^2 + \epsilon^2 + (X-x_0)^2}{2z\epsilon}\,.\label{eq:quenchwidth}
\end{equation}
For large $\Delta$ this is, near its maximum, a Gaussian of proper width $\Delta^{-\frac12}$ in units of the $\operatorname{AdS}$ radius. The width of the wave packet is set by the dimension of the operator and not by $N$. On the line $X = x_0$ the wavefunction is $\Gamma(\Delta)z^\Delta D^{-\Delta}$ with $D = z^2 - (T - i\epsilon)^2$, and at the maximum $D = 2\epsilon(\epsilon + iT)$. The gradient of the phase $-\Delta\arg D$ there, read with the signs of \cref{subsec:signs}, shows that near this point the phase varies as $e^{-i(ET + p_z z)}$ with 
\begin{equation}
	E = \frac{\Delta}{\epsilon},\qquad p_z = -\frac{ET}{\sqrt{T^2 + \epsilon^2}}\,,\label{eq:quenchmomentum}
\end{equation}
for every $\Delta$. These are the position and momentum of the image under the covariant map of the classical bilocal that carries the six charges of this state. The wavefunction of this state is not concentrated in phase space, so in the sense described after \cref{eq:singlequantum} this bilocal stands for the six charges of the state and is not a picture of its wavefunction. In this example it is more than a representative. At each time its image sits at the maximum of the exact bulk wavefunction, and its momentum is the local momentum of the wave (\cref{fig:scalarpeak}). \Cref{eq:scalarfamilymap} acts on the primary $O$ itself, so it does not need \cref{eq:mapkernel} to be defined on the bilocal wavefunction of the state. Integrated over the geodesic of a pair of boundary points, this wavefunction gives the OPE block of the pair (\cref{subsubsec:geomform}). 

The decomposition of a bilocal into families is explicit in momentum space. In one chirality, let the two constituents have weight $j$ and momenta $k_1, k_2 > 0$. A constituent of weight $j$ is represented on functions of its momentum by 
\begin{equation}
	L_{-1} = k,\qquad L_0 = -i(k\partial_k + 1-j),\qquad L_1 = -(k\partial_k^2 + (2-2j)\partial_k)\,,\label{eq:generatorsweightj}
\end{equation}
and the functions of $k_1, k_2$ annihilated by $L_1$ of the pair are 
\begin{equation}
	\Xi_n(k_1, k_2) = (k_1k_2)^{2j-1}(k_1 + k_2)^n C^{(2j-\frac12)}_n\pts*{\frac{k_1 - k_2}{k_1 + k_2}}\,,\quad n=0,1,2,\ldots, \label{eq:gegenbauer}
\end{equation}
where $C^{(\lambda)}_n$ are the Gegenbauer polynomials. At $j = \frac14$, we have $C_0^{(0)} = 1$ and for $n>0$,
\begin{equation}
    \lim_{\lambda\to 0} \frac{C_n^{(\lambda)}(x)}{\lambda} = \frac{2T_n(x)}{n}\,,
\end{equation}
where $T_n(x)$ is the Chebyshev polynomial of the first kind.  The function $\Xi_n$ has weight $2j+n$ and the component of a wavefunction in the family of weight $2j+n$ is $\Xi_n$ times a function of $k_1 + k_2$. Since 
\begin{equation}
	C^{(\lambda)}_n(-x) = (-1)^{n}C^{(\lambda)}_n(x)\,,
\end{equation}
the exchange of two momenta multiplies the component of weight $2j+n$ by $(-1)^n$.

These results concern one scalar family. For the full field the statements of this paper remain statements about images.

\section{Phase space and geometry of a bilocal}
\label{sec:conv}
A bilocal map is a canonical transformation from the phase space of a bilocal to that of a spinning particle in $\operatorname{AdS}_3$, and its properties are stated in terms of the causal diamond of the pair of points and of the momenta at the corners of this diamond. This section introduces these objects. \Cref{subsec:phasespaces} gives the two phase spaces and their conformal generators, which a map has to identify. \Cref{subsec:geometry} gives the diamond of a pair, its two geodesics and the entanglement wedge of an interval, where the images will lie. \Cref{subsec:signs} fixes the signs of the momenta and defines the momenta, masses and rapidities of the corners, in terms of which the position of an image is expressed. The symbols are collected in \cref{tab:symbols} at the end of the section.

\subsection{Phase spaces}\label{subsec:phasespaces}
The boundary is two-dimensional Minkowski space with lightcone coordinates $u^\pm = t\pm x$. A bilocal configuration is a pair of points $u_a = (u^+_a, u^-_a)$ with $a = 1,2$, and corresponding momenta $k_{a\,\pm}$. They satisfy the following relations,
\begin{equation}
	\sets{u^\pm_a, k_{b\,\pm}} = \delta_{ab}\,,
\end{equation}
with other brackets vanishing. We also define
\begin{equation}
	\Delta^\pm \equiv u^\pm_2 - u^\pm_1\,.
\end{equation}
The conformal generators of a bilocal are
\begin{equation}
	L_n = \sum_{a} k_{a\,+}\pts*{u_a^+}^{n+1},\qquad \bar L_n = \sum_{a} k_{a\,-}\pts*{u_a^-}^{n+1},\quad n = -1,0,1\,. \label{eq:bilocalconformalgen}
\end{equation}
They satisfy the algebra
\begin{equation}
	\sets{L_m, L_n} = (m-n)L_{m+n}\,.
\end{equation}
A generator $\mathcal G$ acts on $f$ such that $f \overset{\mathcal G}{\longrightarrow} f + \delta f$ where
\begin{equation}
	\delta f = \sets{f, \mathcal G}\,.
\end{equation}
Thus $L_{-1}$ translates $u^+$ in the positive direction.

The bulk is the Poincar\'e patch of $\operatorname{AdS}_3$ times the circle of spin angle, with coordinates $\pts{x^+, x^-, z, \theta}$ and corresponding momenta $\pts{p_+, p_-, p_z, p_\theta}$. We set the $\operatorname{AdS}$ radius to unity. With $x^\pm = T \pm X$, we have
\begin{equation}
	\dx s^2 = \frac{\dx z^2 - \dx x^+\dx x^-}{z^2} = \frac{-\dx T^2 + \dx X^2 + \dx z^2}{z^2}\,.\label{eq:AdSmetric}
\end{equation}
The embedding coordinates, with signature $(-,-,+,+)$ and $X\cdot X = -1$, are 
\begin{equation}
	(X^{-1}, X^0, X^1, X^2) = \frac{1}{2z}\pts*{1+ z^2 - x^+x^-, x^+ + x^-, x^+ - x^-, 1 - z^2 + x^+x^-}\,.\label{eq:PoincareAdS3embedding}
\end{equation}
The generators of the particle in the bulk are
\begin{equation}
	L_{-1} = p_+, \qquad L_0 = p_+x^+ + \frac12 zp_z, \qquad L_1 = p_+\pts{x^+}^2 + x^+zp_z + z^2 p_- + \frac{p^2_\theta + 2Wzp_\theta}{4p_+}\,,\label{eq:bulkconformalgen}
\end{equation}
where 
\begin{equation}
	W^2 \equiv 4p_+p_- - p^2_z\,.\label{eq:Wdef}
\end{equation}
We obtain $\bar L_n$ from $+\leftrightarrow -$ and $W\to -W$. Only $W^2$ is fixed by the momenta and the sign of $W$ is a part of the map. The formulae below also produce points with $z<0$. By \cref{eq:PoincareAdS3embedding} the point $(x^\pm, -z)$ is the antipodal point $-X$ of the embedding space, which lies outside the Poincar\'e patch. We call it the partner of $(x^\pm, z)$.

The quadratic Casimirs of the two realizations are $C_2 = L_{-1}L_1 - L_0^2$ and $\bar C_2 = \bar L_{-1}\bar L_1 - \bar L_0^2$. In the bulk, $C_2 = h^2$ and $\bar C_2 = \bar h^2$ with the weights,
\begin{equation}
	h = \frac12\pts*{Wz + p_\theta},\qquad \bar h = \frac12\pts*{Wz - p_\theta}\,.\label{eq:bulkweights}
\end{equation}
Matching these with values on the boundary gives
\begin{equation}
	h^2 = \frac14\pts*{Wz + p_\theta}^2 = k_{1\,+}k_{2\,+}\pts*{\Delta^+}^2,\qquad \bar h^2 = \frac14\pts*{Wz - p_\theta}^2 = k_{1\,-}k_{2\,-}\pts*{\Delta^-}^2\,.\label{eq:casimireigenvalues}
\end{equation}
The scalar sector corresponds to $p_\theta = 0$. A bilocal that a given map sends to $p_\theta = 0$ is called scalar for that map. The word refers to the spin of its bulk image and not to its constituents. The set of such bilocals is the scalar slice of the map, $p_\theta = 0$ is the scalar condition, and the bulk position of a scalar bilocal is its scalar image. The Liouville forms on both sides are 
\begin{align}
	\text{boundary}&:\;\; k_{1\,+}\dx u^+_1 + k_{2\,+}\dx u^+_2 + k_{1\,-}\dx u^-_1 + k_{2\,-}\dx u^-_2\,,\\
	\text{bulk}&:\;\; p_+\dx x^+ + p_-\dx x^- + p_z \dx z + p_\theta\dx \theta\,.
\end{align}
The maps are expressed in terms of roots of the momenta.  They are always roots of the individual momenta and are denoted by,
\begin{equation}
	\alpha = \sqrt{k_{1\,+}},\qquad \beta = \sqrt{k_{2\,+}},\qquad\gamma = \sqrt{k_{1\,-}},\qquad\delta = \sqrt{k_{2\,-}}\,.\label{eq:bdymomentaroots}
\end{equation}
For a negative momentum we take $\sqrt k = i\sqrt{\absv k}$, and we refer to this choice as the principal roots. A square root of a product of momenta, such as $\sqrt{k_{1\,+}k_{2\,+}}$, always stands for the product of their roots, here $\alpha\beta$, and not for the principal root of the product. The two differ by a sign when both momenta are negative. The momenta of a bilocal fall into sign sectors. We label a sector by the signs of $(k_{1\,+}, k_{1\,-}, k_{2\,+}, k_{2\,-})$ in this order, so that $(+--+)$ means $k_{1\,+}>0$, $k_{1\,-}<0$, $k_{2\,+}<0$ and $k_{2\,-}>0$.

\subsection{Geometry}\label{subsec:geometry}
\begin{figure}[htbp]
	\centering
	\begin{minipage}[b]{.44\textwidth}\centering
		\begin{tikzpicture}[scale=1.45]
			\draw[figaxis] (-1.55,0)--(1.6,0) node[right,figlab]{$x$};
			\draw[figaxis] (0,-1.45)--(0,1.55) node[above,figlab]{$t$};
			\fill[figshade] (-1,0)--(0,1)--(1,0)--(0,-1)--cycle;
			\draw[black!60] (-1,0)--(0,1)--(1,0)--(0,-1)--cycle;
			\draw[figG,dashed] (0,-1)--(0,1);
			\draw[very thick] (-1,0)--(1,0);
			\node[figpt] at (-1,0) {}; \node[figlab,below left] at (-1,0) {$u_1$};
			\node[figpt] at (1,0) {};  \node[figlab,below right] at (1,0) {$u_2$};
			\node[figcorner] at (0,1) {};  \node[figlab,above right] at (0,1) {$P$};
			\node[figcorner] at (0,-1) {}; \node[figlab,below right] at (0,-1) {$Q$};
			\draw[figaxis] (1.05,-1.25)--(1.4,-.9) node[right,figlab]{$u^+$};
			\draw[figaxis] (1.05,-1.25)--(.7,-.9) node[left,figlab]{$u^-$};
		\end{tikzpicture}
		\figpanel{a}{spacelike pair}
	\end{minipage}\hspace{.04\textwidth}%
	\begin{minipage}[b]{.44\textwidth}\centering
		\begin{tikzpicture}[scale=1.45]
			\draw[figaxis] (-1.55,0)--(1.6,0) node[right,figlab]{$x$};
			\draw[figaxis] (0,-1.45)--(0,1.55) node[above,figlab]{$t$};
			\fill[figshade] (-1,0)--(0,1)--(1,0)--(0,-1)--cycle;
			\draw[black!60] (-1,0)--(0,1)--(1,0)--(0,-1)--cycle;
			\draw[figG,dashed] (-1,0)--(1,0);
			\draw[very thick] (0,-1)--(0,1);
			\node[figpt] at (0,-1) {}; \node[figlab,below right] at (0,-1) {$u_1$};
			\node[figpt] at (0,1) {};  \node[figlab,above right] at (0,1) {$u_2$};
			\node[figcorner] at (1,0) {};  \node[figlab,below right] at (1,0) {$P$};
			\node[figcorner] at (-1,0) {}; \node[figlab,below left] at (-1,0) {$Q$};
			\draw[figaxis] (1.05,-1.25)--(1.4,-.9) node[right,figlab]{$u^+$};
			\draw[figaxis] (1.05,-1.25)--(.7,-.9) node[left,figlab]{$u^-$};
		\end{tikzpicture}
		\figpanel{b}{timelike pair}
	\end{minipage}
	\caption{The two points $u_1,u_2$ of a bilocal and the other two corners $P$, $Q$ of their causal diamond, \cref{eq:corners}. (a) For an equal-time pair $P$ and $Q$ are the future and the past tips, respectively. (b) For a pair at equal position they are the two spatial corners. The thick diagonal joins the points of the bilocal and the dashed one the corners. The geodesic $\Gamma(u_1,u_2)$ ends at the endpoints of the thick diagonal and $\Gamma(P,Q)$ at those of the dashed one, \cref{eq:Gammageodesic}.}
	\label{fig:diamond}
\end{figure}
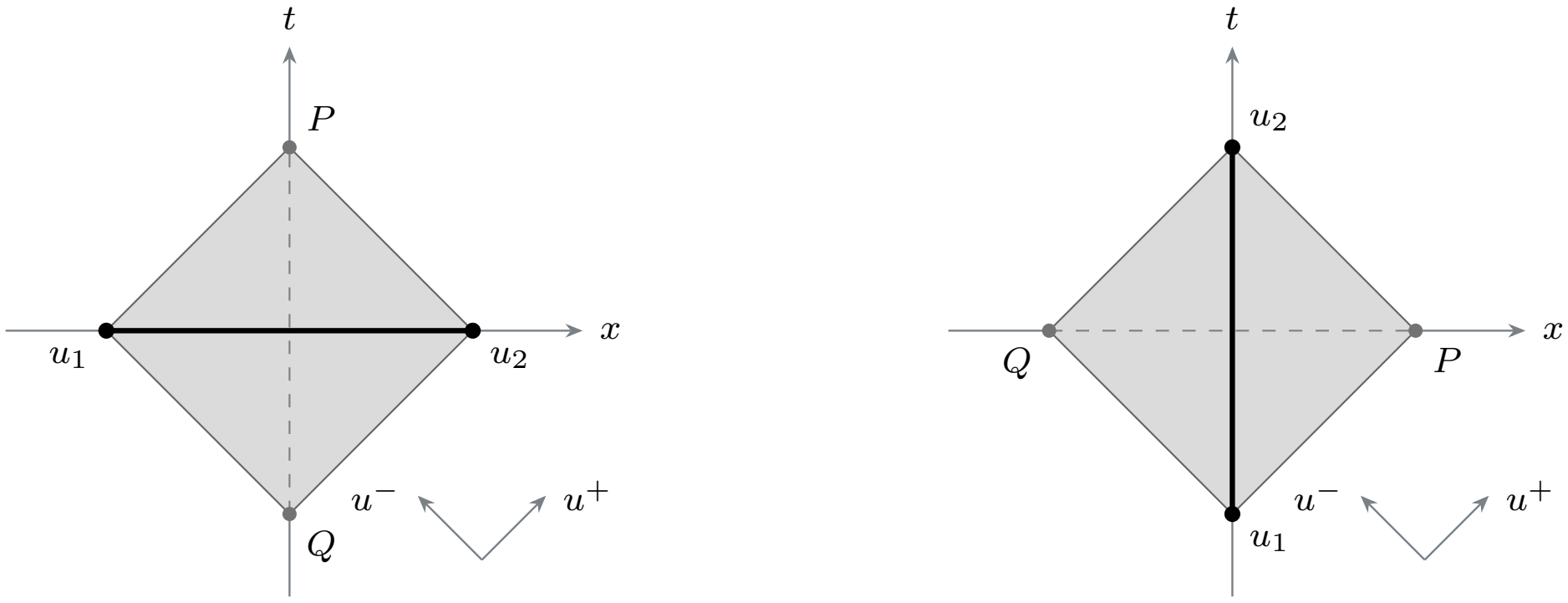

The causal diamond on the boundary is formed by the points $u_1, u_2$ and two other corners $P, Q$ defined such that
\begin{equation}
	P \equiv (u^+_2, u^-_1), \qquad Q \equiv (u^+_1, u^-_2)\,.\label{eq:corners}
\end{equation}
For an equal-time pair they are the future and the past tips respectively, and for a pair at equal positions they are spatial corners (\cref{fig:diamond}). In the embedding coordinates \cref{eq:PoincareAdS3embedding}, a boundary point $a$ is represented by the null vector
\begin{equation}
	U_a = \frac12\pts*{1 - a^+a^-, a^+ + a^-, a^+ - a^-, 1 + a^+a^-}\,,\label{eq:nullvec}
\end{equation}
and 
\begin{equation}
	X\cdot U_a = -\frac{z^2 - (x^+ - a^+)(x^- - a^-)}{2z}\,.
\end{equation}
For two boundary points $a, b$ we define the \emph{null-intersection geodesic},
\begin{equation}
	G(a,b) \equiv \sets*{X : X\cdot U_a = 0 = X\cdot U_b} = \sets*{z^2 = (x^+ - a^+)(x^- - a^-) = (x^+ - b^+)(x^- - b^-)}\,.\label{eq:nullgeodesic}
\end{equation}
It is the intersection of the hyperboloid with a two-plane through the origin of the embedding space, therefore a geodesic, albeit a complex one in general. This construction assumes that $a$ and $b$ are distinct and not null separated. For $a^+ = b^+$ but $a^- \neq b^-$, the conditions force $z= 0$ and there is no geodesic at nonzero depth. The points $u_1, u_2$ are null separated from $P$ and $Q$, so the plane of $U_{u_1}, U_{u_2}$ is orthogonal to the plane of $U_P, U_Q$ and hence $G(P,Q)$ describes a geodesic anchored at $u_1$ and $u_2$ whereas $G(u_1, u_2)$ describes one anchored at $P$ and $Q$. It should be noted that the arguments of $G$ are \emph{not} the endpoints of the geodesic but the other two corners of the causal diamond. To avoid confusion, we also write $\Gamma(a,b)$ for a geodesic that ends at boundary points $a, b$. This means, 
\begin{equation}
	\Gamma(u_1, u_2) = G(P,Q),\qquad \Gamma(P, Q) = G(u_1, u_2)\,.\label{eq:Gammageodesic}
\end{equation}
We use $\Gamma$ when we emphasize the endpoints, and $G$ instead when the defining property, null separation, is used.

We regulate the length by cutting the geodesic off at $z = \epsilon$ near each endpoint, where $\epsilon$ is the short-distance cutoff of the boundary theory. The regulated length of the geodesic anchored at $a$ and $b$ is given by
\begin{equation}
	\mathcal L_{ab} = \log\frac{d^2_{ab}}{\epsilon^2} + \mathcal O\pts*{\frac{\epsilon^2}{\absv{d^2_{ab}}}}\,,\label{eq:regulatedGeodesicLength}
\end{equation}
where $d^2_{ab} = -(a^+ - b^+)(a^- - b^-)$. Note that $d^2_{PQ} = -d^2_{u_1 u_2}$. With $G$ the three-dimensional Newton constant and $c$ the central charge of~\cite{Brown:1986nw}, the associated entropy is,
\begin{equation}
	S = \frac{\mathcal L}{4G} = \frac{c}{6}\mathcal L,\qquad c\equiv \frac{3}{2G}\,.\label{eq:entropyfromlengthAdS}
\end{equation}
Two configurations are used throughout, the equal-time pair $u_{1,2} = (t, x_c\mp R)$ and the pair at equal position $u_{1,2} = (t_c\mp R, x)$, where a point is written by its time and its position. We call them the two standard pairs. For the first, a spacelike pair with $d^2 = (2R)^2$, the entanglement entropy is
\begin{equation}
	S_{\rm EE} = \frac c3\log\frac{2R}{\epsilon}\,,
\end{equation}
and for the second, a timelike pair with $d^2 = -(2R)^2$, the timelike entanglement entropy~\cite{Doi:2022iyj,Doi:2023zaf} is
\begin{equation}
	S_{\rm TEE} = \frac{c}{3}\log\frac{2R}{\epsilon} \pm \frac{i\pi c}{6}\,.
\end{equation}
Both expressions hold up to terms that vanish as $\epsilon\to 0$. We write $L \equiv 2R$ for the spatial separation of the first pair and $T_0 = 2R$ for the duration of the second. The two diagonals of the causal diamond are exchanged by the canonical transformation 
\begin{equation}
	\sigma: \pts{u^-_1, k_{1\,-}} \leftrightarrow \pts{u^-_2, k_{2\,-}}\,.\label{eq:diagexchange}
\end{equation}
This commutes with the conformal generators because $\bar L_n$ are symmetric in the minus sector. In terms of the roots, $\sigma$ exchanges $\gamma$ and $\delta$ and sends $\Delta^- \to -\Delta^-$.

Let $A$ be a spacelike interval of the boundary. Its domain of dependence $D(A)$ is the set of boundary points $p$ such that every inextendible causal curve through $p$ meets $A$, \emph{i.e.} events at $p$ are fixed by initial data on $A$. For
\begin{equation}
	A = \sets*{T=t, \absv*{X-x_c}\leq R}\,,
\end{equation}
with endpoints $u_{1,2} = (t, x_c\mp R)$, $D(A)$ is the causal diamond
\begin{equation}
	D(A) = \sets*{\absv{T-t} + \absv*{X-x_c} \leq R} = \sets*{u^+_1 \leq u^+ \leq u^+_2}\times\sets*{u^-_2\leq u^-\leq u^-_1}\,.
\end{equation}
Its spatial corners are the endpoints $u_1, u_2$ and its tips are $P$ (future) and $Q$ (past) of \cref{eq:corners}. A timelike pair $(u_1, u_2)$ defines the same kind of diamond with the two diagonals exchanged, \emph{i.e.} $u_1, u_2$ are then the tips and $[Q, P]$ is the spatial diagonal. Either diagonal can define the diamond, which is why the geodesics $G(u_1, u_2)$ and $G(P, Q)$ appear throughout this work as a pair.  The kinematic space of a $\operatorname{CFT}_2$ is $\operatorname{dS}_2\times \operatorname{dS}_2$~\cite{Czech:2016xec, deBoer:2016pqk}. A point of it is an ordered pair $(u_1, u_2)$ of boundary points that are not null separated, with one factor for $(u^+_1, u^+_2)$ and the other for $(u^-_1, u^-_2)$. Reversing the order in either factor gives a different point, so one diamond corresponds to the four points $(u_1, u_2)$, $(u_2, u_1)$, $(P, Q)$ and $(Q, P)$. The bilocal phase space $(u^\pm_a, k_{a\,\pm})$ is the cotangent bundle of this space. We say that a bilocal is \emph{supported} in $D(A)$ when both of its constituents lie in $D(A)$.

There are three reasons why $D(A)$ rather than $A$ is the natural object. First, the operator algebra of $A$ is the algebra of $D(A)$, so the reduced density matrix and the entropy $S_A$ are properties of the diamond. Second, in a theory with chiral factorization, a left-moving field in $D(A)$ depends only on $u^+\in[u^+_1, u^+_2]$, and a right-moving one only on $u^-\in[u^-_2, u^-_1]$. Finally, in the vacuum the modular flow of $A$, the flow generated by the logarithm of its reduced density matrix, is geometric~\cite{Casini:2011kv}. Among the conformal transformations that preserve $D(A)$ and fix its corners, it is the one-parameter subgroup that acts near the endpoints of $A$ as a boost, with a rate $2\pi$, and it moves every point inside $D(A)$ towards the future.

\begin{figure}[htbp]
	\centering
	\begin{tikzpicture}[x={(2.9cm,0cm)},y={(1.2cm,0.92cm)},z={(0cm,2.9cm)}]
		\fill[figfloor] (-1.6,-1.35,0)--(1.6,-1.35,0)--(1.6,1.35,0)--(-1.6,1.35,0)--cycle;
		\fill[figshade] (-1,0,0)--(0,1,0)--(1,0,0)--(0,-1,0)--cycle;
		\draw[black!60] (-1,0,0)--(0,1,0)--(1,0,0)--(0,-1,0)--cycle;
		\foreach \p in {25,57.5,90,122.5,155}{
			\draw[figB,dash pattern=on 2.4pt off 1.5pt,line width=.55pt]
			(0,1,0)--({cos(\p)},0,{sin(\p)});
		}
		\foreach \p in {25,57.5,90,122.5,155}{
			\draw[figT,line width=.65pt] (0,-1,0)--({cos(\p)},0,{sin(\p)});
		}
		\draw[very thick] (-1,0,0)--(1,0,0);
		\draw[very thick,figO] plot[domain=0:180,samples=60] ({cos(\x)},0,{sin(\x)});
		\node[figpt] at (-1,0,0) {}; \node[figlab,left] at (-1,0,0) {$u_1$};
		\node[figpt] at (1,0,0) {};  \node[figlab,right] at (1,0,0) {$u_2$};
		\node[figcorner] at (0,1,0) {};  \node[figlab,anchor=north,inner sep=.65pt,yshift=-2pt] at (0,1,0) {$P$};
		\node[figcorner] at (0,-1,0) {}; \node[figlab,below] at (0,-1,0) {$Q$};
		\node[figlab,anchor=south,inner sep=1pt] at (0.68,0,0.025) {$A$};
		\draw[figaux] (-0.55,-0.25,0)--(-1.25,-0.95,0);
		\node[figlab,left] at (-1.25,-0.95,0) {$D(A)$};
		\node[figlab] at (-0.66,0,0.95) {RT};
		\draw[figaux] (0.55,-0.2,0.52)--(1.45,-0.6,0.85);
		\node[figlab,right] at (1.45,-0.6,0.85) {$\mathcal W_E(A)$};
		\draw[figaxis] (1.6,-1.35,0)--(1.95,-1.35,0) node[right,figlab]{$X$};
		\draw[figaxis] (1.6,1.35,0)--(1.6,1.75,0) node[above,figlab]{$T$};
		\draw[figaxis] (-1.6,-1.35,0)--(-1.6,-1.35,0.6) node[above,figlab]{$z$};
	\end{tikzpicture}
	\caption{The boundary and bulk regions of an interval $A$ with endpoints $u_1,u_2$. The boundary is drawn as the grey plane, with the interval $A$, its domain of dependence $D(A)$ (the shaded diamond) and the tips $P$ and $Q$. In the bulk are the RT geodesic (orange) and the entanglement wedge $\mathcal W_E(A)$ of \cref{eq:entanglementwedge}. The wedge is bounded by the future lightcone of $Q$ (teal generators) and the past lightcone of $P$ (blue generators), which meet along the RT geodesic.}
	\label{fig:wedge3d}
\end{figure}
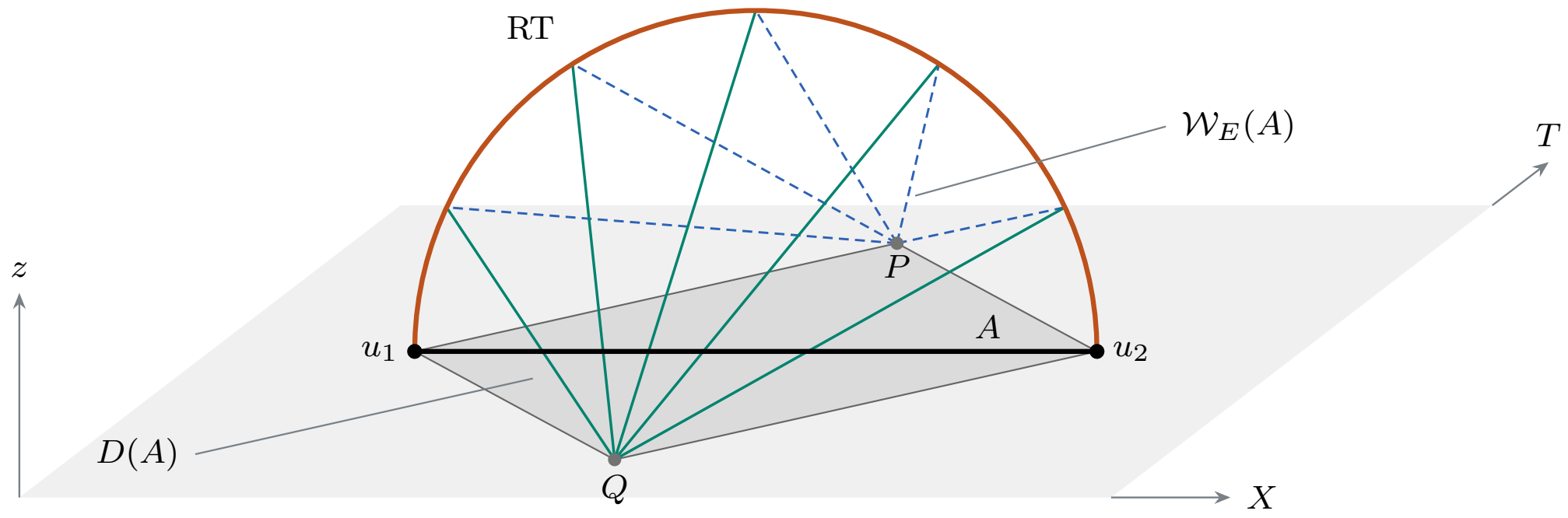

In the bulk two regions are associated with $A$. For a set $S$ in the bulk or on its boundary, let $J^+_{\rm bulk}[S]$ ($J^-_{\rm bulk}[S]$) be its causal future (past) in the bulk, the set of bulk points reached from $S$ by future (past) directed causal curves. The causal wedge~\cite{Hubeny:2012wa} is 
\begin{equation}
	\mathcal W_C(A) = J^+_{\rm bulk}[D(A)] \cap J^-_{\rm bulk}[D(A)] = J^+_{\rm bulk}(Q) \cap J^-_{\rm bulk}(P)\,,
\end{equation}
the set of bulk points that can both receive signals from and send signals to $D(A)$. The second equality holds because every point of $D(A)$ lies in the future of $Q$ and in the past of $P$. The edge of $\mathcal W_C(A)$, the intersection of the bulk future lightcone of $Q$ with the past lightcone of $P$, is the \emph{causal information surface}. The other one is the entanglement wedge~\cite{Czech:2012bh, Wall:2012uf, Headrick:2014cta}, the bulk domain of dependence of a region bounded by $A$ and the Ryu--Takayanagi (RT) (or Hubeny--Rangamani--Takayanagi (HRT)~\cite{Hubeny:2007xt}) surface. In general, the causal wedge is contained in the entanglement wedge. For a single interval in the vacuum of $\operatorname{AdS}_3$ and in planar \mbox{Ba\~nados--Teitelboim--Zanelli} (BTZ) black holes, the two coincide and are the region covered by the hyperbolic slicing of~\cite{Casini:2011kv}, also called the $\operatorname{AdS}$--Rindler wedge. For an equal-time interval in Poincar\'e $\operatorname{AdS}_3$, the RT geodesic is the semicircle
\begin{equation}
(T=t),\qquad	(X-x_c)^2 + z^2 = R^2\,,
\end{equation}
and 
\begin{equation}
	\mathcal W_E(A) = \mathcal W_C(A) = \sets*{\absv{T-t} + \sqrt{(X-x_c)^2 + z^2} \leq R}\,.\label{eq:entanglementwedge}
\end{equation}
The entanglement wedge is a region bounded by the future lightcone of $Q$ and the past lightcone of $P$, which meet along the RT geodesic (\cref{fig:wedge3d}). The two wedges coincide here because the boundary of the region is a Killing horizon of the bulk extension of the modular flow of $A$, and the RT geodesic is its bifurcation surface.  In \cref{sec:bulkregions} we shall discuss cases where these wedges are not equal.

\subsection{Momenta, energies and rapidities}\label{subsec:signs}
Since $u^\pm = t\pm x$, 
\begin{equation}
	k_+\dx u^+ + k_-\dx u^- = (k_+ + k_-)\dx t + (k_+ - k_-)\dx x\,.
\end{equation}
The momenta are defined with the sign for which the energies are positive.\footnote{Most of the literature uses the canonical momenta $\pd{S}{u^\mu}$. At the same boundary and bulk points these are $k^{\rm can}_{a\,\pm} = -k_{a\,\pm}$, and likewise $p_\pm$, $p_z$, $p_\theta$, $W$, the weights $h, \bar h$ and the generators $L_n$ change sign, while $\sets{\;,\;}_{\rm can} = -\sets{\;,\;}$. Each set of generators obeys $\sets{L_m, L_n} = (m-n)L_{m+n}$ with its own bracket. Since the sign is reversed on both phase spaces, a map that is canonical and carries the bilocal generators to the bulk ones in one convention does so in the other. In the canonical convention the energy of a point is $-(k^{\rm can}_+ + k^{\rm can}_-)$ and the physical sheet is $k^{\rm can}_{a\,\pm} < 0$, where the roots are imaginary.} For a particle with action $S$, this is
\begin{equation}
	k_\mu = -\pd{S}{u^\mu}\,,
\end{equation}
and for a field it is the convention in which a positive frequency wave is $e^{-ik\cdot u}$, where 
\begin{equation}
	k_\pm = i\pd{}{u^\pm}\,.
\end{equation}
The energy carried by a boundary point is therefore 
\begin{equation}
	E = k_+ + k_-\,,\label{eq:energybdy}
\end{equation}
and its momentum in the direction of increasing $x$ is $\mathsf{p} = k_- - k_+$. Equivalently, 
\begin{equation}
	k_\pm = \frac{E\mp \mathsf p}{2}\,.
\end{equation}
Both components are nonnegative for future-directed causal momentum, including a chiral constituent with one vanishing component. In the bulk, since $x^\pm = T\pm X$,
\begin{equation}
	p_+ \dx x^+ + p_-\dx x^- + p_z \dx z = (p_+ + p_-)\dx T - (p_- - p_+)\dx X + p_z\dx z\,.
\end{equation}
So the energy of the bulk particle is $p_+ + p_-$, its momentum in the direction of increasing $X$ is $p_- - p_+$, and its momentum into the bulk is $-p_z$. The rule $k_\pm = i\pd{}{u^\pm}$ applies to the spin pair as well, $\hat p_\theta = i\partial_\theta$, so the component of the bulk field with spin $p_\theta = s = h - \bar h$ is the Fourier mode $e^{-is\theta}$. In this convention the flow of a function $F$ on phase space for a unit time acts on wavefunctions as $e^{i\hat F}$. A future-directed bulk particle has $p_\pm>0$, and we take its bilocal preimage in the \emph{physical} sector $(++++)$ of \cref{subsec:phasespaces}, in which all four momenta $k_{a\,\pm}$ are positive, so that each constituent has positive energy and all roots of \cref{eq:bdymomentaroots} are real.

Reversing all four momenta exchanges the sectors $(++++)$ and $(----)$. On these two sheets it keeps the position and the spin angle of the image and reverses the bulk momentum, and in the sectors of mixed sign it conjugates the image (\cref{app:reversal}).

Unless stated otherwise we work in the physical sector. On that sheet, for the map $\mathsf M$ and a spacelike pair labelled such that $\Delta^+ > 0 > \Delta^-$, one has $W > 0$ and $z> 0$, so the product $Wz = h + \bar h$ is positive. In other sectors $Wz$ can be negative, and we distinguish the signed product $Wz$ from
\begin{equation}
	m \equiv \absv{Wz}\,.\label{eq:massWz}
\end{equation}
The quantity $m$ plays the role of the mass of the classical particle, equal to the conformal dimension $\Delta$. For a quantum scalar field, the mass $m_{\rm KG}$ in the wave equation obeys the relation $m^2_{\rm KG} = \Delta(\Delta - 2)$, and the two agree at large $\Delta$.

The momentum components conjugate to the lightcone coordinates of the corner $Q = (u^+_1, u^-_2)$ are $k_{1\,+}$ and $k_{2\,-}$, and those of $P = (u^+_2, u^-_1)$ are $k_{2\,+}$ and $k_{1\,-}$. This motivates the definition of tuples, 
\begin{equation}
	K_{P} = \pts{k_{2\,+}, k_{1\,-}}, \qquad K_{Q} = (k_{1\,+}, k_{2\,-})\,,\label{eq:cornermomenta}
\end{equation}
which we call \emph{corner momenta}. We emphasize that these are not the momenta of particles located at the corners but the momenta of the two points after the exchange \cref{eq:diagexchange}. A two-vector $K = (K_+, K_-)$ is called timelike if $K_+K_->0$ and spacelike if $K_+K_-<0$. For timelike $K$ we define the mass, 
\begin{equation}
	m_K\equiv 2\sqrt{\absv{K_+K_-}}\,,\label{eq:massfrommomentum}
\end{equation}
the energy,
\begin{equation}
	E_K\equiv \absv*{K_+ + K_-}\,,\label{eq:energyfrommomentum}
\end{equation}
the rapidity
\begin{equation}
	y_K \equiv \frac12\log\frac{K_+}{K_-}\,,\label{eq:rapidity}
\end{equation}
and the Lorentz factor
\begin{equation}
	\Gamma_K = \cosh y_K = \frac{E_K}{m_K}\,.\label{eq:LorentzGamma}
\end{equation}
It follows that
\begin{equation}
	\absv*{K_{\pm}} = \frac12 m_K e^{\pm y_K},\qquad \absv*{K_+ - K_-} = m_K\absv*{\sinh y_K}\,,
\end{equation}
and under a boundary boost of rapidity $b$, $u^\pm \to e^{\pm b}u^\pm$, the momentum components scale as $K_{\pm} \to e^{\mp b}K_{\pm}$ and $y_K \to y_K - b$. We also need the following symbols,
\begin{equation}
	e^{y} \equiv \frac\delta\alpha,\qquad \sigma_{\rm mod} \equiv \frac12\log\frac{E_Q}{E_P}\,.\label{eq:cornerrapidityQ}
\end{equation}
For timelike $K_Q$, the variable $y$ is real and equals $-y_Q$. Under the boost considered above, it transforms as $y \to y+b$. The coordinate $\sigma_{\rm mod}$ is not boost invariant either. Both these quantities are defined in a given boundary frame.  For spacelike $K_Q$, the roots defined in \cref{eq:bdymomentaroots} give
\begin{equation}
	\Im y = \begin{cases}
		\frac\pi 2,\qquad &(k_{1\,+}> 0 > k_{2\,-})\,,\\
		-\frac\pi 2,\qquad &(k_{2\,-}> 0 > k_{1\,+})\,.
	\end{cases}\label{eq:imaginaryY}
\end{equation}
The rapidities of the two corners are related when the two weights have equal squares, $h^2 = \bar h^2$. By \cref{eq:casimireigenvalues} this is the condition
\begin{equation}
	k_{1\,+}k_{2\,+}(\Delta^+)^2 = k_{1\,-}k_{2\,-}(\Delta^-)^2
\end{equation}
on the bilocal data alone, with no reference to a map. Every map has $p_\theta = 0$ on its scalar slice, so by \cref{eq:casimireigenvalues} the condition holds there. For non-null separation and timelike corners, $\absv*{k_{1\,+}k_{2\,+}} = \frac14 m_Pm_Q\,e^{y_P+y_Q}$ and $\absv*{k_{1\,-}k_{2\,-}} = \frac14 m_Pm_Q\,e^{-(y_P+y_Q)}$, so that
\begin{equation}
	y_P + y_Q = \log\absv*{\frac{\Delta^-}{\Delta^+}}\,,\qquad m_P m_Q = \frac{4\absv*{h}^2}{\absv*{\Delta^+\Delta^-}}\,.
\end{equation}
Of the four corner variables, the sum of the rapidities is thus fixed by the positions and the product of the masses by the weight. The other two combinations, the difference of the rapidities and the ratio of the masses, are the variables $\bar y$ and $\varsigma$ of \cref{eq:meanrapidity,eq:geomformscalar}, which locate the scalar image and fix its velocity. Since $y = -y_Q$, the first relation reads $y_P = y - \log\absv*{\frac{\Delta^+}{\Delta^-}}$. The two corners therefore have opposite rapidities, $y_P=-y_Q=y$, only for a pair at equal time or at equal position, where $\absv{\Delta^+} = \absv{\Delta^-}$. For other pairs $y_P$ and $-y_Q$ differ by twice the rapidity of the frame in which the pair is at equal time or at equal position. For an equal-time pair of half-length $R$, with $K_P$ and $K_Q$ timelike,
\begin{equation}
	m_Pm_Q = 4\absv*{k_{1\,+}k_{2\,+}} = \frac{\absv{h}^2}{R^2}\,.\label{eq:cornermassesequation}
\end{equation}
Since every bulk position is unchanged under a common rescaling of the four momenta, the overall scale of the momenta is fixed by the weight alone.

The conformal transformations that fix $u_1$ and $u_2$ also fix $P$ and $Q$. They are a M\"obius map of $u^+$ with fixed points $u^+_1, u^+_2$ and one of $u^-$ with fixed points $u^-_1, u^-_2$. The M\"obius map has derivatives at its two fixed points which are reciprocals of one another. We may parametrize them as
\begin{equation}
	e^\lambda\Big\rvert_{u^+_1},\quad e^{-\lambda}\Big\rvert_{u^+_2};\qquad  e^\mu\Big\rvert_{u^-_1},\quad e^{-\mu}\Big\rvert_{u^-_2}\,.
\end{equation}
We list the transformations under this M\"obius map,
\begin{equation}
	\begin{gathered}
		K_{Q}\to \pts{e^{-\lambda}k_{1\,+}, e^\mu k_{2\,-}},\qquad K_P \to \pts{e^\lambda k_{2\,+}, e^{-\mu}k_{1\,-}}\,,\\
		y \to y + \frac{\lambda + \mu}{2},\qquad m_P \to e^{\frac{\lambda-\mu}{2}}m_P, \qquad  m_Q \to e^{\frac{\mu-\lambda}{2}} m_Q\,.
	\end{gathered}\label{eq:stabilizer}
\end{equation}
The stabilizer is a two-parameter abelian group. We list two of its one-parameter subgroups,
\begin{equation}
	\begin{aligned}
		\lambda = \mu&:\quad y \to y + \lambda;\qquad m_P, m_Q\;\;\text{invariant},\\
		\lambda = -\mu&:\quad y\;\;\text{invariant};\qquad m_P \to e^\lambda m_P,\quad m_Q \to e^{-\lambda}m_Q \,.
	\end{aligned}\label{eq:1psubgroups}
\end{equation}
The first acts on the corner momenta as a boost. It shifts the rapidity, and in the bulk it translates the scalar image along $G(P,Q)$, with details in \cref{subsec:lengthRT}. The second acts on them as a dilatation. For an equal-time pair it is the modular flow of the interval, with $\lambda > 0$ future directed, and in the bulk it leaves every point of $G(P,Q)$ fixed. So $y$ is the coordinate translated along the scalar image, and $\sigma_{\rm mod}$ is the coordinate on which the modular flow acts by translation. The product $m_Pm_Q$ is invariant under both subgroups.

\begin{table}[t]
	\centering
	\small
	\renewcommand{\arraystretch}{1.25}
	\begin{tabular}{@{}>{\raggedright\arraybackslash}p{0.27\textwidth}>{\raggedright\arraybackslash}p{0.45\textwidth}>{\raggedright\arraybackslash}p{0.22\textwidth}@{}}
		\toprule
		symbol & meaning & defined in\\
		\midrule
		$u^\pm_a = t_a\pm x_a$, $k_{a\,\pm}$ & the two points of the bilocal, $a = 1,2$, and their momenta & \cref{subsec:phasespaces}\\
		$\Delta^\pm = u^\pm_2 - u^\pm_1$ & separations of the two points & \cref{subsec:phasespaces}\\
		$L_n$, $\bar L_n$ & conformal generators, $n = -1, 0, 1$ & \cref{eq:bilocalconformalgen}\\
		$\alpha,\beta,\gamma,\delta$ & roots $\sqrt{k_{1\,+}},\sqrt{k_{2\,+}},\sqrt{k_{1\,-}},\sqrt{k_{2\,-}}$ & \cref{eq:bdymomentaroots}\\
		$P$, $Q$ & the other two corners of the diamond of $u_1, u_2$ & \cref{eq:corners}\\
		$\sigma$ & exchange of the minus components of the two points & \cref{eq:diagexchange}\\
		$D(A)$ & domain of dependence of an interval $A$ & \cref{subsec:geometry}\\
		$K_P$, $K_Q$ & corner momenta & \cref{eq:cornermomenta}\\
		$m_K$, $E_K$, $y_K$, $\Gamma_K$ & mass, energy, rapidity and Lorentz factor of a corner momentum & \cref{eq:massfrommomentum,eq:energyfrommomentum,eq:rapidity,eq:LorentzGamma}\\
		$y$ & corner rapidity, $e^y = \frac\delta\alpha$ & \cref{eq:cornerrapidityQ}\\
		$\bar y$ & mean corner rapidity, the proper position of the scalar image on its geodesic & \cref{eq:meanrapidity,eq:generalpair}\\
		$\varsigma$, $\sigma_{\rm mod}$ & rapidity of the velocity of the scalar image, and its value for an equal-time pair & \cref{eq:geomformscalar,eq:cornerrapidityQ}\\
		\midrule
		$x^\pm = T\pm X$, $z$ & Poincar\'e coordinates of $\operatorname{AdS}_3$ & \cref{eq:AdSmetric}\\
		$p_\pm$, $p_z$ & bulk momenta & \cref{subsec:phasespaces}\\
		$\theta$, $p_\theta$ & spin angle and spin & \cref{subsec:phasespaces}\\
		$W$ & $W^2 = 4p_+p_- - p_z^2$ & \cref{eq:Wdef}\\
		$h$, $\bar h$ & weights, $h = \frac12(Wz+p_\theta)$, $\bar h = \frac12(Wz - p_\theta)$ & \cref{eq:bulkweights}\\
		$m = \absv{Wz}$ & mass of the bulk particle & \cref{eq:massWz}\\
		$\Gamma(a,b)$, $G(a,b)$ & geodesic that ends at $a$ and $b$, geodesic null separated from $a$ and $b$ & \cref{eq:nullgeodesic,eq:Gammageodesic}\\
		$\mathcal W_C(A)$, $\mathcal W_E(A)$ & causal wedge and entanglement wedge & \cref{subsec:geometry}\\
		$\epsilon$ & short-distance cutoff, imposed at $z = \epsilon$ & \cref{eq:regulatedGeodesicLength}\\
		\bottomrule
	\end{tabular}
	\caption{Symbols used throughout the paper. The upper part refers to the bilocal and its diamond, the lower part to the bulk. The maps are listed in \cref{tab:maps}.}
	\label{tab:symbols}
\end{table}

\section{Bilocal maps}
\label{sec:bilocalmaps}
In \cref{sec:bilocalbulk} the bulk field was obtained from the bilocal field by the transform \cref{eq:mapkernel}, whose classical content is a canonical transformation. This section constructs the functions that enter it for $\operatorname{AdS}_3$ and determines where they place a bilocal. We first recall the three forms in which the rest of the paper uses a bilocal map.

A bilocal map is a change of variables of the collective field. At the level of fields it is the transform \cref{eq:mapkernel}, which builds the bulk field $H$ of all spins from the bilocal field $\eta$, and in momentum space it is the map \cref{eq:momentummap} from the four momenta $(k_{1\,\pm}, k_{2\,\pm})$ of the two points to the three bulk momenta and the spin angle. In phase space, a wave packet of the bilocal field at the points $u_1, u_2$ with momenta $k$ is carried to a wave packet of the bulk field at a point $(x^\pm, z)$ with momenta $(p_\pm, p_z)$ and spin $p_\theta$. The position and the spin follow from the stationary-phase condition \cref{eq:statphase}, and together with the momentum-space map they form a canonical transformation
\begin{equation}
	(u^\pm_a, k_{a\,\pm})\;\longmapsto\;(x^\pm, z, \theta\,;\, p_\pm, p_z, p_\theta)\,.
\end{equation}
We call $(x^\pm, z)$ the image of the bilocal. The map is constructed by requiring that it carry the six conformal generators of the bilocal to the six isometry generators of $\operatorname{AdS}_3$ acting on a spinning particle.

This requirement leaves room for more than one map, for two reasons. The generators of a bilocal of free constituents differ from those of an off-shell bilocal, and even off shell the matching determines the map only up to discrete choices and the flow of a function of the weights. \Cref{subsec:matching} solves the matching and explains this freedom, \cref{subsec:onshellAdS,subsec:mapR} give the maps explicitly, and \cref{subsec:mapstructure,subsec:images} derive where they place a bilocal. \Cref{tab:maps} lists all the maps of this paper together with the equations that give them.

\begin{table}[t]
	\centering
	\small
	\renewcommand{\arraystretch}{1.25}
	\begin{tabular}{@{}>{\raggedright\arraybackslash}p{0.2\textwidth}>{\raggedright\arraybackslash}p{0.2\textwidth}>{\raggedright\arraybackslash}p{0.36\textwidth}>{\raggedright\arraybackslash}p{0.15\textwidth}@{}}
		\toprule
		map & bilocals & scalar image of a pair & formulae\\
		\midrule
		on-shell map $\mathsf M_{\rm on}$ & free, types (L,R) and (R,L) & null ray that leaves the corner $Q$, or arrives at $P$ & \cref{eq:onshellAdS}\\
		higher-spin map $\mathsf M_{\rm hs}$ & free, types (L,L) and (R,R) & none in the interior, a chiral field of spin $h$ (or $-\bar h$ for (R,R)) on the boundary & \cref{eq:higherspinmap}\\
		covariant map $\mathsf M$ & off shell, Lorentzian & $\Gamma(u_1, u_2)$, real for spacelike pairs & \cref{eq:mapRmom,eq:mapRpos}\\
		primed map $\mathsf M'$ & off shell, Lorentzian & $\Gamma(u_1, u_2)$, real for timelike pairs & \cref{tab:othermaps}\\
		exchanged map $\mathsf M_\sigma$ & off shell, Lorentzian & $\Gamma(P, Q)$, real for timelike pairs & \cref{tab:othermaps}\\
		$\mathsf M'_\sigma$ & off shell, Lorentzian & $\Gamma(P, Q)$, real for spacelike pairs & \cref{tab:othermaps}\\
		horizon map $\mathsf M_{\rm hor}$ & off shell, Euclidean & bifurcation circle $\Gamma(P,Q)$ of a static patch of $\operatorname{dS}_3$ & \cref{eq:dScommon,eq:mapD}\\
		observer map $\mathsf M_{\rm obs}$ & off shell, Euclidean & observer worldlines $\Gamma(w_1, w_2)$ of $\operatorname{dS}_3$ & \cref{eq:dScommon,eq:mapDperp}\\
		\bottomrule
	\end{tabular}
	\caption{The maps of this paper. The first six go to $\operatorname{AdS}_3$ and the last two to $\operatorname{dS}_3$. For the off-shell maps the third column gives the curve on which the image of a fixed pair of points lies when its spin vanishes, and the section of it that is real for momenta of a common sign. For the on-shell maps it gives the image of one bilocal.}
	\label{tab:maps}
\end{table}

\subsection{Matching generators}\label{subsec:matching}
A bilocal map sends $(u^\pm_a, k_{a\,\pm})$ to $(x^\pm, z, \theta, p_\pm, p_z, p_\theta)$, and we require that it carry the six conformal generators of the bilocal \cref{eq:bilocalconformalgen} to those of the particle \cref{eq:bulkconformalgen}. These are six conditions on eight bulk variables, so the generators fix the map only up to choices that we point out as they arise. We solve them in the following order.

The generators $L_{-1}$ and $\bar L_{-1}$ give the bulk momenta along the boundary,
\begin{equation}
	p_\pm = k_{1\,\pm} + k_{2\,\pm}\,.
\end{equation}
Once $L_{-1}$ and $L_0$ agree, $L_1 = \frac{C_2 + L_0^2}{L_{-1}}$ agrees if and only if the Casimir $C_2$ does, and the same holds for $\bar L_1$. We therefore match the Casimirs instead. By \cref{eq:bulkweights,eq:casimireigenvalues}, $h^2 = (\Delta^+\alpha\beta)^2$ and $\bar h^2 = (\Delta^-\gamma\delta)^2$ with the roots \cref{eq:bdymomentaroots}, so that
\begin{equation}
	Wz + p_\theta = 2\varepsilon_+\Delta^+\alpha\beta,\qquad Wz - p_\theta = 2\varepsilon_-\Delta^-\gamma\delta\,,
\end{equation}
where the signs $\varepsilon_\pm = \pm 1$ are not fixed by the Casimirs. The sum and the difference of the two equations give $Wz$ and $p_\theta$. To separate $W$ from $z$ we need $p_z$, which the generators do not fix, since it enters $L_0$ and $\bar L_0$ only in $p_\pm x^\pm + \frac12 zp_z$ and the Casimirs only through $W^2 = 4p_+p_- - p_z^2$ of \cref{eq:Wdef}. With $p_+ = \alpha^2 + \beta^2$ and $p_- = \gamma^2+\delta^2$, the identity
\begin{equation}
	(\alpha^2+\beta^2)(\gamma^2+\delta^2) = (\alpha\gamma\mp\beta\delta)^2 + (\alpha\delta\pm\beta\gamma)^2
\end{equation}
writes $p_+p_-$ as a sum of two squares of polynomials in the roots. We take $p_z$ and $W$ to be twice these two polynomials, so that neither involves the square root of a polynomial. The covariant map $\mathsf M$ corresponds to
\begin{equation}
	p_z = -2(\alpha\delta - \beta\gamma),\qquad W = 2(\alpha\gamma + \beta\delta)\,,\qquad \varepsilon_+ = -\varepsilon_- = 1\,,
\end{equation}
and $z$ then follows from $Wz$. The generators $L_0$ and $\bar L_0$ are linear in $x^+$ and $x^-$ and give
\begin{equation}
	x^\pm = \frac{k_{1\,\pm}u^\pm_1 + k_{2\,\pm}u^\pm_2 - \frac12 zp_z}{p_\pm}\,.
\end{equation}
The angle $\theta$ does not appear in any generator. It is fixed up to a constant by requiring the map to be canonical, that is, $\theta$ is conjugate to $p_\theta$ and commutes with $x^\pm$ and $z$.

The choices made along the way are the signs $\varepsilon_\pm$, the branches of the roots and which of the two squares is $p_z^2$, and different choices give the other maps of this section. \Cref{app:construction} derives all of them from canonical variables in which the bilocal and the particle have generators of the same form, and shows that they are canonical.

The matching does not fix the map completely, and the freedom that remains has a simple form. If a map carries the bilocal generators to the bulk ones, so does its composition with any canonical transformation of the bilocal phase space that leaves the six generators unchanged. Such a transformation is the flow of a function that Poisson-commutes with all six generators. On a simply connected region of phase space on which the six generators are independent functions, these are the functions $F(h, \bar h)$ of the two weights, which are the square roots of the Casimirs (\cref{app:construction}). The meaning in the bulk is direct. The six generators fix the worldline of the particle, the flow of $h + \bar h = Wz$ moves the image along it, and the flow of $h - \bar h = p_\theta$ rotates the spin angle $\theta$. For the bulk field this freedom is the redefinition
\begin{equation}
	\tilde H \to e^{iF(C_2, \bar C_2)}\tilde H
\end{equation}
by a function of the two Casimir operators, which commutes with $SO(2,2)$. Conformal symmetry alone therefore does not decide where on its worldline the image of a given bilocal lies.

A kinematical requirement removes most of this freedom for scalar bilocals. In \cref{subsubsec:casimirflow} we show that, as the momenta of a fixed pair of points vary, its scalar image traces a curve only if it lies on the geodesic that ends on the two points or on the geodesic through the other two corners $P, Q$ of their diamond, up to the antipodal map. Away from the scalar slice $F$ remains free.

Among the representatives used below, each of the two geodesics is reached by two maps, which differ in the lift of the roots. We use the four representatives listed in \cref{tab:othermaps} and denote them by $\mathsf M$, $\mathsf M'$, $\mathsf M_\sigma$ and $\mathsf M'_\sigma$. Here $\mathsf M$ is the covariant map of \cref{subsec:mapR}, the primed map $\mathsf M'$ is $\mathsf M$ with the root $\gamma$ reversed, and a subscript $\sigma$ denotes the composition with the exchange \cref{eq:diagexchange}, so that $\mathsf M_\sigma = \mathsf M\circ\sigma$ and $\mathsf M'_\sigma = \mathsf M'\circ\sigma$. We call $\mathsf M_\sigma$ the exchanged map. It is the map of~\cite{deMelloKoch:2018ivk}. For $\mathsf M$ and $\mathsf M'$ the scalar image of a pair ends at its two points, and for $\mathsf M_\sigma$ and $\mathsf M'_\sigma$ at the other two corners $P, Q$. The two kinds are related by a quarter period of the flow of $h + \bar h$. When the four momenta have a common sign, $\mathsf M$ and $\mathsf M'$ are real at every spin. For scalars, $\mathsf M$ gives the real section anchored at the endpoints of a spacelike pair, whereas $\mathsf M'$ has real sections for timelike pairs, so reality alone does not select $\mathsf M$.

The next two subsections give the on-shell maps and the covariant map explicitly. For on-shell bilocals the boundary field has fewer variables than the bulk field, and the image is a null ray of a bulk scalar or a chiral field on the boundary rather than a point. Off shell the image is a point.

\subsection{The on-shell maps}\label{subsec:onshellAdS}

For a massless field in two dimensions an on-shell constituent is chiral. A left-mover (L) has $k_- = 0$ and depends only on $u^+$, and a right-mover (R) has $k_+ = 0$ and depends only on $u^-$. For a bilocal of type (L,R), whose first constituent is left-moving and whose second is right-moving, the two constraints
\begin{equation}
	k_{1\,-} = 0,\qquad k_{2\,+} = 0\,,
\end{equation}
are first class and generate shifts of $u^-_1$ and $u^+_2$, and the reduced phase space is $(u^+_1, k_{1\,+}, u^-_2, k_{2\,-})$. For the type (L,L) the constraints are $k_{1\,-} = k_{2\,-} = 0$ and the reduced phase space is $(u^+_1, k_{1\,+}, u^+_2, k_{2\,+})$. On these phase spaces the generators \cref{eq:bilocalconformalgen} become
\begin{equation}
	\begin{aligned}
		\text{(L,R)}\qquad &L_n = k_{1\,+}\pts*{u^+_1}^{n+1}, &\bar L_n &= k_{2\,-}\pts*{u^-_2}^{n+1}\,,\\
		\text{(L,L)}\qquad &L_n = k_{1\,+}\pts*{u^+_1}^{n+1} + k_{2\,+}\pts*{u^+_2}^{n+1}, \qquad &\bar L_n &= 0\,,
	\end{aligned}\label{eq:onshellgenerators}
\end{equation}
which are the generators of the canonical formulation, in which each constituent is a massless particle with one position and one momentum at a given time.

In this form the counting is simple. At a given time an on-shell bilocal has the four-dimensional phase space of two massless particles, while a spinning particle in the bulk has the six-dimensional phase space of $(X, z, \theta)$ and their momenta. A map from the first to the second removes one pair of bulk variables, and the Casimirs decide which. By \cref{eq:casimireigenvalues} the weights of the two types are
\begin{equation}
	\text{(L,R)}\qquad h = \bar h = 0\,,\qquad\qquad \text{(L,L)}\qquad h^2 = k_{1\,+}k_{2\,+}\pts*{\Delta^+}^2\,,\quad \bar h = 0\,,\label{eq:onshellweights}
\end{equation}
to be compared with $h = \frac12(Wz + p_\theta)$ and $\bar h = \frac12(Wz - p_\theta)$ in the bulk.

For the type (L,R) both weights vanish, so $p_\theta = 0$ and $Wz = 0$. The spin pair $(\theta, p_\theta)$ drops out, and at nonzero depth $W = 0$, so that the bulk momentum is null and the image is a massless scalar particle. The generators $L_{-1}$ and $\bar L_{-1}$ give $p_+ = k_{1\,+}$ and $p_- = k_{2\,-}$, the condition $W = 0$ gives $p^2_z = 4k_{1\,+}k_{2\,-}$, and $L_0$ and $\bar L_0$ give $x^\pm$. The remaining generators $L_1$ and $\bar L_1$ then agree for every value of $z$, which is the coordinate along a null ray. We take $k_{1\,+}k_{2\,-} > 0$, so that $p_z$ is real,\footnote{The case of opposite signs is discussed in \cref{subsec:complexrapidity}.} and the branch $p_z = -2\sqrt{k_{1\,+}k_{2\,-}}$, on which the particle moves into the bulk for positive momenta. This gives the on-shell map $\mathsf M_{\rm on}$ below.

For the type (L,L) the weight $\bar h$ vanishes and $h$ does not, so $p_\theta = Wz = h$. The generators $\bar L_n$ vanish, which requires $p_- = 0$ and $zp_z = 0$, and then $W^2 = -p_z^2$. With the generators \cref{eq:bulkconformalgen} of the Poincar\'e chart this is reached only as a limit, $z\to\infty$ at fixed $Wz = h$ and $x^\pm$ with $z^2p_z \to 0$, so that $p_-$, $p_z$ and $zp_z$ vanish, in which
\begin{equation}
	L_{-1} = p_+,\qquad L_0 = p_+x^+,\qquad L_1 = p_+\pts*{x^+}^2 + \frac{p^2_\theta}{p_+},\qquad \bar L_n = 0\,.\label{eq:chiralgenerators}
\end{equation}
The radial pair $(z, p_z)$ drops out, together with $(x^-, p_-)$. The remaining variables $(x^+, p_+, \theta, p_\theta)$, with the generators \cref{eq:chiralgenerators}, are those of a chiral field of weight $h = p_\theta$ on the boundary, the classical counterpart of a conserved current of spin $h$ and its descendants. Matching \cref{eq:chiralgenerators} with \cref{eq:onshellgenerators} gives the higher-spin map $\mathsf M_{\rm hs}$ below. It is the change to the chiral canonical variables of \cref{eq:Achiral}, which are canonical.

\begin{resultframe}
For a bilocal of type (L,R) with $k_{1\,+}k_{2\,-}>0$, the \emph{on-shell map} $\mathsf M_{\rm on}$ sends $(u^+_1, k_{1\,+};\, u^-_2, k_{2\,-})$ to a massless scalar,
\begin{equation}
	\begin{gathered}
		p_+=k_{1\,+},\qquad p_-=k_{2\,-},\qquad p_z=-2\sqrt{k_{1\,+}k_{2\,-}},\qquad p_\theta = 0\,,\\
		x^+ = u^+_1 + \sqrt{\frac{k_{2\,-}}{k_{1\,+}}}\;\zeta,\qquad x^-=u^-_2 + \sqrt{\frac{k_{1\,+}}{k_{2\,-}}}\;\zeta,\qquad z=\zeta\,,
	\end{gathered}
	\label{eq:onshellAdS}
\end{equation}
where $\zeta$ is free. The image is the null ray that leaves the corner $Q = (u^+_1, u^-_2)$ into the bulk. For the type (R,L), with $k_{1\,+} = k_{2\,-} = 0$, the same matching, on the branch $p_z > 0$ for positive momenta, gives
\begin{equation}
	\begin{gathered}
		p_+=k_{2\,+},\qquad p_-=k_{1\,-},\qquad p_z=2\sqrt{k_{2\,+}k_{1\,-}},\qquad p_\theta = 0\,,\\
		x^+ = u^+_2 - \sqrt{\frac{k_{1\,-}}{k_{2\,+}}}\;\zeta,\qquad x^-=u^-_1 - \sqrt{\frac{k_{2\,+}}{k_{1\,-}}}\;\zeta,\qquad z=\zeta\,,
	\end{gathered}
\end{equation}
the null ray that arrives at the corner $P = (u^+_2, u^-_1)$.

For a bilocal of type (L,L), the \emph{higher-spin map} $\mathsf M_{\rm hs}$ sends $(u^+_1, k_{1\,+};\, u^+_2, k_{2\,+})$ to a chiral field on the boundary, with no radial coordinate,
\begin{equation}
	\begin{gathered}
		p_+ = k_{1\,+} + k_{2\,+},\qquad x^+ = \frac{k_{1\,+}u^+_1 + k_{2\,+}u^+_2}{k_{1\,+} + k_{2\,+}}\,,\\
		p_\theta = \pts*{u^+_2 - u^+_1}\sqrt{k_{1\,+}k_{2\,+}},\qquad \theta = -2\tan^{-1}\sqrt{\frac{k_{2\,+}}{k_{1\,+}}}\,.
	\end{gathered}\label{eq:higherspinmap}
\end{equation}
Its spin $p_\theta$ is the weight $h$ of the pair. For the type (R,R) the same map in the minus sector, up to a constant in $\theta$, with $p_\theta = \pts*{u^-_2 - u^-_1}\sqrt{k_{1\,-}k_{2\,-}}$ and $\theta = 2\tan^{-1}\sqrt{\frac{k_{1\,-}}{k_{2\,-}}}$, gives a chiral field of spin $-\bar h$.
\end{resultframe}

The on-shell map is canonical. With $e^y = \frac{\delta}{\alpha}$ as in \cref{eq:cornerrapidityQ}, \cref{eq:onshellAdS} reads $x^+ = u^+_1 + e^y\zeta$ and $x^- = u^-_2 + e^{-y}\zeta$, and it satisfies
\begin{equation}
	p_+\dx x^+ + p_- \dx x^- + p_z\dx z = k_{1\,+}\dx u^+_1 + k_{2\,-}\dx u^-_2\,.
\end{equation}
On substituting \cref{eq:onshellAdS}, we see that the coefficients of $\dx \zeta$ and $\dx y$ vanish,
\begin{equation}
	k_{1\,+}e^y + k_{2\,-}e^{-y} - 2\alpha\delta = 0,\qquad \zeta\pts*{k_{1\,+}e^y - k_{2\,-}e^{-y}} = 0\,,
\end{equation}
as $k_{1\,+}e^y = k_{2\,-}e^{-y} = \alpha\delta$. The map is therefore canonical from the reduced bilocal phase space to the reduced phase space of a massless bulk particle, onto the branch $p_z = -2\alpha\delta$ with $\zeta$ as the coordinate along the gauge orbit. The image is that of a null geodesic that leaves the boundary at the corner $Q$ in the direction set by the rapidity $y$. For a non-null pair the condition of null separation from $P$ gives
\begin{equation}
	\zeta = -\frac{\Delta^+\Delta^-\alpha\delta}{\Delta^+ k_{1\,+} - \Delta^-k_{2\,-}}\,.
\end{equation}
Thus, the depth is finite if
\begin{equation}
	\Delta^+ k_{1\,+} \neq \Delta^- k_{2\,-}\,.\label{eq:onshellconditionnull}
\end{equation}
Unless the above inequality holds, the ray has no finite point on $\Gamma(u_1, u_2)$. On the physical sheet $k_{a\,\pm} > 0$ the (R,L) particle has $p_z > 0$ and arrives at $P$, while the (L,R) particle has $p_z < 0$ and leaves $Q$ into the bulk. A bilocal of type (L,R) with $k_{1\,+}k_{2\,-}> 0$ has $K_P = 0$ and a timelike $K_Q$, with
\begin{equation}
	p_+ = k_{1\,+},\qquad p_- = k_{2\,-}, \qquad \absv{p_z} = m_Q\,.
\end{equation}
The bulk momentum is null even though the two-dimensional corner momentum is massive. Its mass appears as the radial component.

For the type (L,R) the on-shell map is also the limit of the covariant map $\mathsf M$ of \cref{subsec:mapR} at $k_{1\,-}, k_{2\,+} \to 0$. In that limit the depth $z$ of the covariant map depends only on the ratio of the two vanishing roots, which plays the role of $\zeta$. With roots \cref{eq:bdymomentaroots}, the ratio $\frac{\beta}{\gamma}$ is either a positive real number or purely imaginary. In particular the scalar condition gives
\begin{equation}
	\frac\beta\gamma = -\frac{\Delta^-\delta}{\Delta^+\alpha}\,.
\end{equation}
For the type (L,L) the covariant map has no regular limit. There $W\to 0$ while $Wz$ tends to $h$, so that $z\to\pm\infty$ and the image leaves the Poincar\'e chart, in agreement with the absence of a radial coordinate in \cref{eq:chiralgenerators}.

For fields, the (L,R) component of the bilocal of a free field is a local scalar operator at the corner $Q$. For a scalar of dimension $\Delta$ the exact bulk kernel is the Bessel function of \cref{eq:scalarfamilymap}. At depths large compared with its wavelength, $z\alpha\delta\gg 1$, it reduces, up to a power of $z$, to the two waves $e^{\pm2i\alpha\delta z}$. The one with $+$ sign is the plane wave $e^{-ip_z z}$ of \cref{eq:onshellAdS}, which moves into the bulk, and the second is its reflection. The on-shell map therefore describes the exact kernel in the semiclassical limit.\footnote{For $\Delta = 1$, the state $e^{-\epsilon H}O(x_0)\ketv 0$ of \cref{subsec:scalarfamilyexactmap} can be created by an (L,R) bilocal of free Dirac fermions, the product of a left-moving and a right-moving fermion with weights $(\frac12, 0)$ and $(0,\frac12)$ respectively. On shell it is a local operator at $Q$. The bilocal wavefunction \cref{eq:singlequantum} of this fermion bilocal is supported on $k_{1\,-} = k_{2\,+} = 0$, where $W = 0$ and the covariant map is not regular, so \cref{eq:mapkernel} is not defined on it, and \cref{eq:scalarfamilymap} acts on the projected primary instead. For free bosons, the lowest scalar (L,R) bilocal $\partial_+\phi\partial_-\phi$ has $\Delta=2$.}

The higher-spin map has the same meaning for the components of types (L,L) and (R,R). In one chirality the bilocal of two constituents of weight $j$ decomposes into the families of the conserved currents, and by \cref{eq:gegenbauer} the component of weight $2j+n$ is $(k_{1\,+}k_{2\,+})^{2j-1}$ times a function of $p_+ = k_{1\,+} + k_{2\,+}$ times a polynomial of degree $n$ in $\frac{k_{1\,+} - k_{2\,+}}{k_{1\,+} + k_{2\,+}}$. By \cref{eq:higherspinmap} this ratio is $\cos\theta$. At large $n$ the Gegenbauer polynomial $C^{(\lambda)}_n(\cos\theta)$ oscillates as $\cos\pts*{(n+\lambda)\absv{\theta} - \frac{\lambda\pi}{2}}$, up to a factor that varies slowly with $\theta$, and $n+\lambda = h - \frac12$ for $\lambda = 2j - \frac12$ and $h = 2j+n$. The family of weight $h$ is therefore carried by the Fourier modes of $\theta$ with frequency $h$, up to corrections of relative order $\frac1h$, as is the bulk field of spin $p_\theta = h$. The higher-spin map is the classical limit of the projection of a chiral bilocal onto the conserved currents, with $\theta$ the angle conjugate to their spin. 

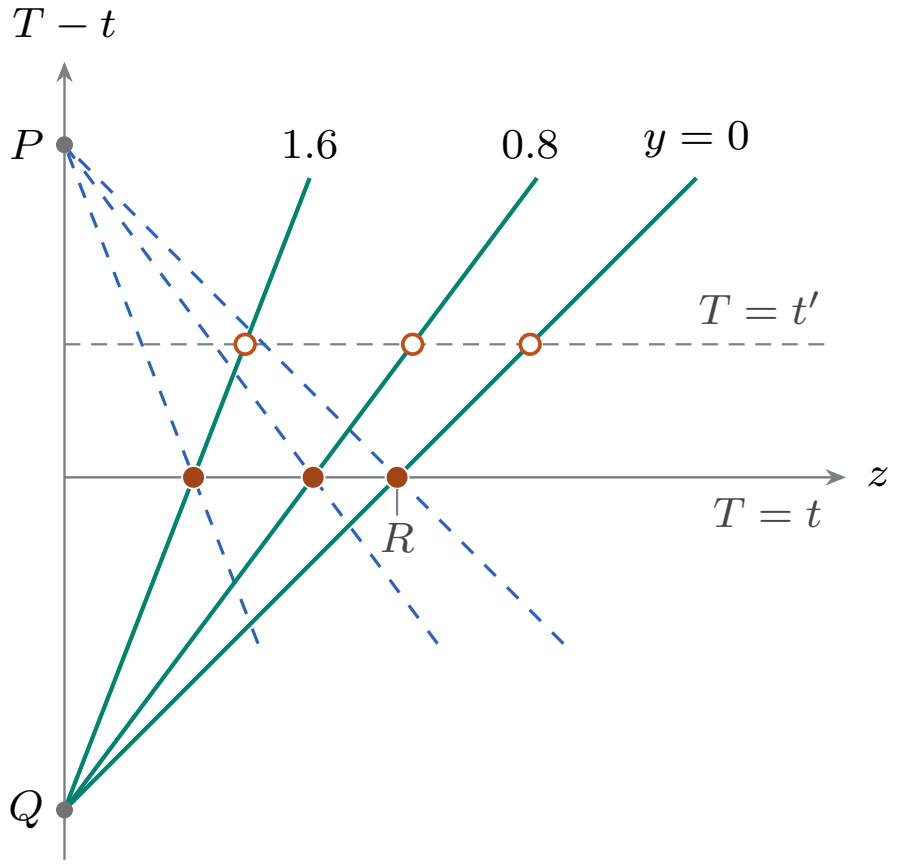
\begin{figure}[htbp]
	\centering
	\begin{tikzpicture}[scale=2.2]
		\draw[figaxis] (0,-1.15)--(0,1.25) node[above,figlab]{$T-t$};
		\draw[figaxis] (0,0)--(2.35,0) node[right,figlab]{$z$};
		\draw[figaux,densely dashed] (0,0.4)--(2.3,0.4);
		\node[figlabg,above left] at (2.34,0.4) {$T=t'$};
		\node[figlabg,below left] at (2.34,0) {$T=t$};
		\foreach \y in {0,0.8,1.6}{
			\draw[figB,dashed,line width=.6pt] ({1.5/cosh(\y)},{1-1.5})--(0,1);
		}
		\foreach \y in {0,0.8,1.6}{
			\draw[figT,line width=.8pt] (0,-1)--({1.9/cosh(\y)},{-1+1.9});
		}
		\foreach \y in {0,0.8,1.6}{
			\node[figsample] at ({1/cosh(\y)},0) {};
			\node[circle,draw=figO,fill=white,line width=.7pt,inner sep=0pt,minimum size=3.7pt] at ({1.4/cosh(\y)},0.4) {};
		}
		\node[figcorner] at (0,-1) {}; \node[figlab,left] at (0,-1) {$Q$};
		\node[figcorner] at (0,1) {};  \node[figlab,left] at (0,1) {$P$};
		\draw[figaux] (1,-0.035)--(1,-0.115);
		\node[figlabg,anchor=north,inner sep=.9pt] at (1,-0.12) {$R$};
		\node[figlab,above] at (1.9,0.9) {$y=0$};
		\node[figlab,above] at ({1.9/cosh(0.8)-0.02},0.9) {$0.8$};
		\node[figlab,above] at ({1.9/cosh(1.6)},0.9) {$1.6$};
	\end{tikzpicture}
	\caption{The on-shell map for an equal-time pair, projected on the $(z,T)$ plane. A bilocal of type (L,R) is a null ray that leaves the past tip $Q$ into the bulk (teal), \cref{eq:onshellAdS}, and a bilocal of type (R,L) is a null ray that arrives at the future tip $P$ (blue, dashed). These are the generators of the two lightcones in \cref{fig:wedge3d}. The rays are drawn for the values $y=0$, $0.8$ and $1.6$ of the rapidity of \cref{eq:cornerrapidityQ}; the rays with $y$ and $-y$ have the same projection. One ray is one bilocal followed in time. The equal-time gauge $T=t$ cuts the rays at the time $t$ of the pair (filled dots). These are different bilocals at the same time, and as $y$ varies they form the RT geodesic. A later slice $T=t'$ cuts the rays from $Q$ at the open dots, on the RT geodesic of the larger interval whose past tip is $Q$.}
	\label{fig:onshell}
\end{figure}

Choosing a slice of the null ray turns \cref{eq:onshellAdS} into a map to points (\cref{fig:onshell}). Let 
\begin{equation}
	x_1 = u^+_1 - t,\qquad x_2 = t - u^-_2\,,
\end{equation}
be the positions of the left-mover and the right-mover at time $t$ respectively. The equal-time gauge $T = t$ gives
\begin{equation}
	X = \frac{k_{1\,+}x_1 + k_{2\,-}x_2}{k_{1\,+} + k_{2\,-}},\qquad z = \frac{(x_2 - x_1)\alpha\delta}{k_{1\,+} + k_{2\,-}}\,,\label{eq:equaltimegaugeAdS}
\end{equation}
which has the form of the canonical maps in light-cone~\cite{deMelloKoch:2010wdf} and timelike~\cite{deMelloKoch:2014vnt} quantization. Now for a pair with coordinates $\pts{t_{c}\mp R, x}$, the equal-position gauge $X = x$ gives
\begin{equation}
	T = t_c + R\frac{k_{2\,-} + k_{1\,+}}{k_{2\,-} - k_{1\,+}},\qquad z = \frac{2R\alpha\delta}{k_{2\,-} - k_{1\,+}}\,.\label{eq:equalposgaugeAdS}
\end{equation}
When the depth has a negative sign, the point is the partner $z \to -z$. At $k_{2\,-} = k_{1\,+}$ the gauge has no finite solution. More details on the derivation of the two gauges can be found in \cref{app:onshellgauges}.

\subsection{The covariant map}\label{subsec:mapR}
Off shell the four momenta of the bilocal are independent, and the matching of \cref{subsec:matching} gives a map to points. We denote this \emph{covariant map} for a Lorentzian boundary by $\mathsf M$.

\begin{resultframe}
The covariant map sends a bilocal with points $u_1, u_2$ and momenta $k_{a\,\pm}$ to a spinning particle in $\operatorname{AdS}_3$. In momentum space,
\begin{equation}
	\begin{gathered}
		p_\pm = k_{1\,\pm} + k_{2\,\pm}\,,\qquad p_z = 2\pts*{\sqrt{k_{2\,+}k_{1\,-}} - \sqrt{k_{1\,+}k_{2\,-}}}\,,\\
		\theta = \tan^{-1}\sqrt{\frac{k_{1\,-}}{k_{2\,-}}} - \tan^{-1}\sqrt{\frac{k_{2\,+}}{k_{1\,+}}}\,,
	\end{gathered}\label{eq:mapRmom}
\end{equation}
and the position and the spin are
\begin{equation}
	\begin{gathered}
		z = \frac{\Delta^+\sqrt{k_{1\,+}k_{2\,+}} - \Delta^-\sqrt{k_{1\,-}k_{2\,-}}}{W}\,,\qquad x^\pm = \frac{k_{1\,\pm}u^\pm_1 + k_{2\,\pm}u^\pm_2 - \frac12 zp_z}{p_\pm}\,,\\
		p_\theta = \Delta^+\sqrt{k_{1\,+}k_{2\,+}} + \Delta^-\sqrt{k_{1\,-}k_{2\,-}}\,,
	\end{gathered}\label{eq:mapRpos}
\end{equation}
with $\Delta^\pm = u^\pm_2 - u^\pm_1$ and $W = 2\pts*{\sqrt{k_{1\,+}k_{1\,-}} + \sqrt{k_{2\,+}k_{2\,-}}}$. A square root of a product (or a quotient) of momenta stands for the product (or the quotient) of the roots \cref{eq:bdymomentaroots}. When the four momenta have a common sign every quantity is real. At $p_\theta = 0$ the image lies on the geodesic $\Gamma(u_1, u_2)$ that ends on the two points, at the proper position $\bar y$ of \cref{eq:generalpair}, and for an equal-time pair this geodesic is the RT geodesic.
\end{resultframe}

In terms of the roots \cref{eq:bdymomentaroots} the covariant map reads
\begin{equation}
	\begin{gathered}
		p_z=2(\beta\gamma-\alpha\delta),\quad W=2(\alpha\gamma+\beta\delta),\quad
		p_\theta=\Delta^+\alpha\beta+\Delta^-\gamma\delta,\quad
		z=\frac{\Delta^+\alpha\beta-\Delta^-\gamma\delta}{W},\\
		x^\pm=\frac{k_{1\,\pm}u_1^\pm+k_{2\,\pm}u_2^\pm-\tfrac12zp_z}{p_\pm},\qquad
		\theta=\tan^{-1}\frac\gamma\delta-\tan^{-1}\frac\beta\alpha ,
	\end{gathered}\label{eq:mapR}
\end{equation}
and $W$ obeys \cref{eq:Wdef}. 
At $p_\theta = 0$, the regular image is a point on the geodesic anchored at the two boundary points. Its position along that geodesic depends on the momenta. When all the four momenta have a common sign, the coordinates are real and the bulk momentum at nonzero depth is timelike, \emph{i.e.} $g^{\mu\nu}p_\mu p_\nu = -z^2 W^2 < 0$. In other sectors the roots are taken factor by factor, as in the convention fixed earlier. It is more convenient to write the map in terms of two angles $b_{\pm}$. They are defined as,
\begin{equation}
	\tan b_+ = \frac{\beta}{\alpha},\qquad \tan b_- = \frac\gamma\delta\,.\label{eq:bAngles}
\end{equation}
Also define $\varphi\equiv b_+ + b_-$. For positive momenta, $b_{\pm} \in (0, \frac\pi2)$. With $\sqrt{p_+p_-}\equiv \sqrt{p_+}\sqrt{p_-}$ and the rule defined after \cref{eq:bdymomentaroots}, we have
\begin{equation}
	p_z = -2\sqrt{p_+p_-}\cos\varphi,\qquad W = 2\sqrt{p_+p_-}\sin\varphi,\qquad \theta = b_- - b_+\,.\label{eq:angleparametrization}
\end{equation} 
And the momentum-space map is inverted as 
\begin{equation}
	k_{1\,+} = p_+\cos^2 b_+,\qquad k_{2\,+} = p_+\sin^2 b_+, \qquad k_{1\,-} = p_-\sin^2 b_-,\qquad k_{2\,-} = p_-\cos^2 b_-\,,\label{eq:inversemomentummap}
\end{equation}
where $b_{\pm} = \frac12\pts{\varphi \mp \theta}$. The inverse coordinate map is 
\begin{equation}
	\begin{gathered}
		\Delta^+= \frac{Wz + p_\theta}{p_+\sin2b_+},\qquad \Delta^-=-\frac{Wz - p_\theta}{p_-\sin2b_-},\qquad
		\mathcal X^\pm\equiv x^\pm - z\cos\varphi\sqrt{\frac{p_\mp}{p_\pm}}\,,\\
		u^+_1 = \mathcal X^+ - \Delta^+\sin^2 b_+,\qquad u^+_2= \mathcal X^+ + \Delta^+\cos^2 b_+\,,\\
		u^-_1 = \mathcal X^- - \Delta^-\cos^2 b_-,\qquad u^-_2= \mathcal X^- + \Delta^-\sin^2 b_-\,,
	\end{gathered}
	\label{eq:inversecoordmap}
\end{equation}
where 
\begin{equation}
	\mathcal X^\pm = \frac{k_{1\,\pm} u^\pm_1 + k_{2\,\pm}u^\pm_2}{p_\pm}\,.
\end{equation}
On the sheet of positive momenta, the image of the momentum-space map is the region $\absv{\theta} < \min\pts{\varphi, \pi-\varphi}$. The inverse maps \cref{eq:inversemomentummap,eq:inversecoordmap} invert the covariant map in that region. Other values of $(\varphi, \theta)$ belong to other branches of the roots. On a smooth branch with $\alpha\beta\gamma\delta \neq 0$ and $p_+p_-W \neq 0$, the covariant map is canonical and carries the six bilocal generators to bulk generators,
\begin{equation}
	u^+_1\dx k_{1\,+} + u^+_2\dx k_{2\,+} +u^-_1\dx k_{1\,-} +u^-_2\dx k_{2\,-} = x^+\dx p_+ + x^-\dx p_- + z\dx p_z - p_\theta\dx \theta\,.\label{eq:LiouvilleOneFormMapR}
\end{equation}
This identification is equivalent to the agreement of the two Liouville forms, from which \cref{app:construction} derives the map. The map includes all spins through $(\theta, p_\theta)$. When the four momenta have a common sign, every quantity is real. This is the only sector in which the whole image is real for generic data.  In sectors $(+--+)$ and $(-++-)$ the quantities $x^\pm, z, p_\pm$
and $p_z$ are real for all data while $W$ and $p_\theta$ become imaginary.  In the remaining sectors a scalar image can still have real $x^\pm$. On a chart where the momentum-space map is real and invertible the flat measures are related by its Jacobian,\footnote{The relation between the momentum-space bilocal $\tilde \eta$ and the momentum-space bulk field $\tilde H$ depends on their normalization. Amplitudes that are densities with respect to these measures obey $\tilde \eta = \mathcal J\tilde H$, scalar amplitudes obey $\tilde \eta = \tilde H$ and half-densities obey $\tilde \eta = \sqrt{\mathcal J}\tilde H$. Ref.~\cite{deMelloKoch:2018ivk} identifies the field values and keeps the Jacobian in the measure of the interaction. In all cases this is a change of variables in the collective field, not an exact operator intertwiner of the free $O(N)$ model.}
\begin{equation}
	\dx p_+ \dx p_- \dx p_z \dx \theta = \mathcal J\dx k_{1\,+}\dx k_{2\,+}\dx k_{1\,-}\dx k_{2\,-}\,,
\end{equation}
where 
\begin{equation}
	\mathcal J = \absv*{\frac{\partial\pts{p_+,p_-,p_z,\theta}}{\partial\pts{k_{1\,+},k_{2\,+},k_{1\,-},k_{2\,-}}}} = \frac{\absv W}{2\absv{\alpha\beta\gamma\delta}}\,.\label{eq:mapRJacobian}
\end{equation}
The momentum-space map of~\cite{deMelloKoch:2018ivk} is not $\mathsf M$ but its composition with the exchange $\sigma$ of \cref{eq:diagexchange}. It is the exchanged map $\mathsf M_\sigma\equiv\mathsf M\circ\sigma$ of \cref{subsec:matching},
\begin{equation}
	\begin{gathered}
		p_z = 2\pts*{\beta\delta - \alpha\gamma},\qquad W = 2\pts*{\alpha\delta + \beta\gamma},\qquad p_\theta = \Delta^+\alpha\beta - \Delta^-\gamma\delta,\qquad z = \frac{\Delta^+\alpha\beta + \Delta^-\gamma\delta}{W}\,,\\
		x^\pm = \frac{k_{1\,\pm}u^\pm_1 + k_{2\,\pm}u^\pm_2 - \frac12 zp_z}{p_\pm},\qquad \theta = \tan^{-1}\frac\delta\gamma - \tan^{-1}\frac\beta\alpha\,.
	\end{gathered}\label{eq:familyI}
\end{equation}
The coordinate formulae follow from the canonical one-form. The exchange is real for a Lorentzian boundary, where $u^+$ and $u^-$ are independent real coordinates. It is included in $\mathsf M = \mathsf M_\sigma\circ\sigma$ so that the scalar image of a bilocal is a point of the geodesic anchored at the two original boundary points themselves, \emph{i.e.} $\Gamma(u_1, u_2)$, and so that the on-shell limit exists.

The other two real representatives are the primed map $\mathsf M'$, which is $\mathsf M$ with $\gamma\to-\gamma$, and $\mathsf M'_\sigma = \mathsf M'\circ\sigma$. The four maps share
\begin{equation}
	p_\pm=k_{1\,\pm}+k_{2\,\pm}\,,\qquad p_z=-2C\,,\qquad x^\pm=\frac{k_{1\,\pm}u^\pm_1+k_{2\,\pm}u^\pm_2+zC}{p_\pm}\,,\label{eq:othercommon}
\end{equation}
and differ in $z$, $C$, $p_\theta$ and $\theta$, as listed in \cref{tab:othermaps}. In each row of the table $W$ is the denominator of $z$, and $W^2 + 4C^2 = 4p_+p_-$. At $p_\theta = 0$ the images of $\mathsf M$ and $\mathsf M'$ lie on $\Gamma(u_1, u_2)$ and those of $\mathsf M_\sigma$ and $\mathsf M'_\sigma$ on $\Gamma(P,Q)$. Their images are described in \cref{app:othersolutions}.

\begin{table}[t]
	\centering
	\small
	\renewcommand{\arraystretch}{2.1}
	\begin{tabular}{@{}lllll@{}}
		\toprule
		map & $z$ & $C$ & $p_\theta$ & $\theta$\\
		\midrule
		$\mathsf M$ & $\dfrac{\Delta^+\alpha\beta-\Delta^-\gamma\delta}{2(\alpha\gamma+\beta\delta)}$ & $\alpha\delta-\beta\gamma$ & $\Delta^+\alpha\beta+\Delta^-\gamma\delta$ & $\tan^{-1}\dfrac\gamma\delta-\tan^{-1}\dfrac\beta\alpha$\\
		$\mathsf M'$ & $\dfrac{\Delta^+\alpha\beta+\Delta^-\gamma\delta}{2(\beta\delta-\alpha\gamma)}$ & $\alpha\delta+\beta\gamma$ & $\Delta^+\alpha\beta-\Delta^-\gamma\delta$ & $-\tan^{-1}\dfrac\gamma\delta-\tan^{-1}\dfrac\beta\alpha$\\
		$\mathsf M_\sigma$ & $\dfrac{\Delta^+\alpha\beta+\Delta^-\gamma\delta}{2(\alpha\delta+\beta\gamma)}$ & $\alpha\gamma-\beta\delta$ & $\Delta^+\alpha\beta-\Delta^-\gamma\delta$ & $\tan^{-1}\dfrac\delta\gamma-\tan^{-1}\dfrac\beta\alpha$\\
		$\mathsf M'_\sigma$ & $\dfrac{\Delta^+\alpha\beta-\Delta^-\gamma\delta}{2(\beta\gamma-\alpha\delta)}$ & $\alpha\gamma+\beta\delta$ & $\Delta^+\alpha\beta+\Delta^-\gamma\delta$ & $-\tan^{-1}\dfrac\delta\gamma-\tan^{-1}\dfrac\beta\alpha$\\
		\bottomrule
	\end{tabular}
	\caption{Four real representatives of the solutions of the matching, with a timelike bulk momentum, in terms of the roots $\alpha,\beta,\gamma,\delta$ of $k_{1\,+},k_{2\,+},k_{1\,-},k_{2\,-}$ and the separations $\Delta^\pm = u^\pm_2 - u^\pm_1$. All four have the momenta and positions \cref{eq:othercommon}.}
	\label{tab:othermaps}
\end{table}

\subsection{Structure of the maps}\label{subsec:mapstructure}
This subsection derives the properties of the covariant map that the rest of the paper uses. At nonzero depth the scalar image of a bilocal with endpoints $u_1, u_2$ is null separated from both corners $P, Q$, so it lies on the geodesic $\Gamma(u_1,u_2)$ where the two lightcones intersect, and its position along the geodesic is the mean corner rapidity (\cref{subsubsec:nullintersection}). Its velocity is normal to the geodesic, with a second rapidity (\cref{subsubsec:geomform}). The flows of the weights move the image along its worldline and relate the four maps of \cref{tab:othermaps} (\cref{subsubsec:casimirflow}). The description of a bulk point by a M\"obius map of the boundary is given in \cref{app:mobius}, and images with spin are treated in \cref{app:spinning}. 

\subsubsection{Null intersection and the scalar image}\label{subsubsec:nullintersection}
We assume that the boundary pair is not null separated, \emph{i.e.} $\Delta^+\Delta^- \neq 0$.  Recall that for the covariant map \cref{eq:mapR}, 
\begin{equation}
	p_\pm = k_{1\,\pm} + k_{2\,\pm},\qquad W = 2(\alpha\gamma + \beta\delta),\qquad  p_z = 2(\beta\gamma - \alpha\delta), \qquad p_\theta = \Delta^+\alpha\beta + \Delta^-\gamma\delta\,.
\end{equation}
We work on the chart $p_+p_-W\neq 0$ and define 
\begin{equation}
	f = \frac{\beta\delta}{\alpha\gamma + \beta\delta}\,.
\end{equation}
The canonical position at arbitrary spin obeys,
\begin{equation}
	\begin{gathered}
		x^\pm = u^\pm_1 + f\Delta^\pm \pm \frac{p_\theta p_z}{2Wp_\pm} = u^\pm_2 - (1-f)\Delta^\pm \pm \frac{p_\theta p_z}{2Wp_\pm},\\ 
		z^2 = -\Delta^+\Delta^-f(1-f) + \frac{p^2_\theta}{W^2}\,.
	\end{gathered}\label{eq:allspincanonicalfactors}
\end{equation}
On the scalar slice $p_\theta = 0$, they give 
\begin{equation}
	x^\pm - u^\pm_1 = f\Delta^\pm,\qquad x^\pm - u^\pm_2 = -(1-f)\Delta^\pm,\qquad z =  \frac{\Delta^+\alpha\beta}{\alpha\gamma + \beta\delta}\,.\label{eq:scalarcanonicalfactors}
\end{equation}
And hence,
\begin{equation}
	(x^+ - u^+_1)(x^- - u^-_2) = (x^+ - u^+_2)(x^- - u^-_1) = -\Delta^+\Delta^-f(1-f) = z^2\,.\label{eq:nullconditions}
\end{equation}
At $z\neq 0$, they are precisely the null conditions used to define $G(P, Q) = \Gamma(u_1, u_2) $. The identities also include boundary limits at $z = 0$. At nonzero spin the two null conditions fail in general. Inserting \cref{eq:allspincanonicalfactors} gives for all spins,
\begin{equation}
	\begin{aligned}
		z^2 - (x^+ - u^+_2)(x^- - u^-_1) &= \frac{p_\theta}{W^2}\sq*{p_\theta\pts*{1 + \frac{p^2_z}{4p_+p_-}} - p_z\pts*{\frac{\Delta^+\alpha\gamma}{p_-} + \frac{\Delta^-\beta\delta}{p_+}}}\,,\\
		z^2 - (x^+ - u^+_1)(x^- - u^-_2) &= \frac{p_\theta}{W^2}\sq*{p_\theta\pts*{1 + \frac{p^2_z}{4p_+p_-}} + p_z\pts*{\frac{\Delta^+\beta\delta}{p_-} + \frac{\Delta^-\alpha\gamma}{p_+}}}\,.
	\end{aligned}
\end{equation}
Near the scalar slice, the residuals of the null conditions are set by terms in $p_\theta p_z$. Setting $\Delta^-\gamma\delta = -\Delta^+ \alpha\beta$ in the coefficients of $p_\theta$ gives
\begin{equation}
	\begin{aligned}
		z^2 - (x^+ - u^+_2)(x^- - u^-_1) &= \frac{\alpha}{\gamma}\frac{p_\theta p_z\Delta^+(\beta\delta - \alpha\gamma)}{2Wp_+p_-} + \mathcal O(p^2_\theta)\,,\\
		z^2 - (x^+ - u^+_1)(x^- - u^-_2) &= \frac{\beta}{\delta}\frac{p_\theta p_z\Delta^+(\beta\delta - \alpha\gamma)}{2Wp_+p_-} + \mathcal O(p^2_\theta)\,.
	\end{aligned}
\end{equation}
The residual is therefore of first order in $p_\theta$ except for the cases when $p_z = 0$ or $\alpha\gamma = \beta\delta$. At $p_z = 0$, both left-hand sides are equal to $\frac{p^2_\theta}{W^2}$ exactly.

Exchanging the two minus legs via \cref{eq:diagexchange} takes the covariant map to $\mathsf M_\sigma$ \cref{eq:familyI}, and the corners $P$ and $Q$ to the points $u_2$ and $u_1$. We may perform the same steps for $\mathsf M_\sigma$ and obtain that the scalar image of $\mathsf M_\sigma$ is null separated from $u_1$ and $u_2$ and lies on $G(u_1, u_2) = \Gamma(P, Q)$. 

A sign sector contains scalar data precisely when 
\begin{equation}
	\sgn(\Delta^+)\frac{\alpha\beta}{\absv{\alpha\beta}} = -\sgn(\Delta^-)\frac{\gamma\delta}{\absv{\gamma\delta}}\,.\label{eq:existence}
\end{equation}
Indeed, the signs fix the phases, and the magnitudes can then be chosen to satisfy $\Delta^-\gamma\delta = -\Delta^+ \alpha\beta$. On the scalar slice, 
\begin{equation}
	\frac{f}{(1-f)} = -\pts*{\frac{\Delta^-}{\Delta^+}}\frac{k_{2\,-}}{k_{1\,+}}
\end{equation}
is real and therefore $x^\pm$ are real. The depth obeys 
\begin{equation}
	z \in\begin{cases}
		\mathbb R,\quad &(k_{1\,+}k_{2\,-} > 0),\\
		i\mathbb R,\quad &(k_{1\,+}k_{2\,-} < 0).
	\end{cases}\label{eq:reality}
\end{equation}
Thus the phase condition decides existence, and the causal character of either corner momentum decides reality. 

For a spacelike pair with $\Delta^+ > 0 > \Delta^-$ and positive momenta, use \cref{eq:cornerrapidityQ} and $e^{y_P} = \frac{\beta}{\gamma}$. The momenta fix the mean corner rapidity, 
\begin{equation}
	\bar y = \frac12(y+y_P), \qquad e^{2\bar y} = \frac{\beta\delta}{\alpha\gamma}, \qquad y - y_P = \log\frac{\Delta^+}{-\Delta^-}\,.\label{eq:meanrapidity}
\end{equation}
We write $\Delta^\pm = \pm 2R_0e^{\pm b}$ for the rest-frame interpretation,
\begin{equation}
	R_0 = \frac{1}{2}\sqrt{-\Delta^+\Delta^-},\qquad b = y - \bar y\,.\label{eq:yhat-frame}
\end{equation}
\Cref{eq:scalarcanonicalfactors} now parametrizes the geodesic by signed proper distance from its point of maximal depth, 
\begin{equation}
	x^\pm = \frac12\pts*{u^\pm_1 + u^\pm_2} + \frac12\Delta^\pm\tanh \bar y,\qquad z = R_0\operatorname{sech} \bar y,\qquad \dx s = \absv*{\dx \bar y}\,.\label{eq:generalpair}
\end{equation}
The proper length follows directly from \cref{eq:AdSmetric}. We continue this parametrization to timelike pairs in \cref{subsec:complexrapidity}.

\subsubsection{Geometric form of the scalar map}\label{subsubsec:geomform}
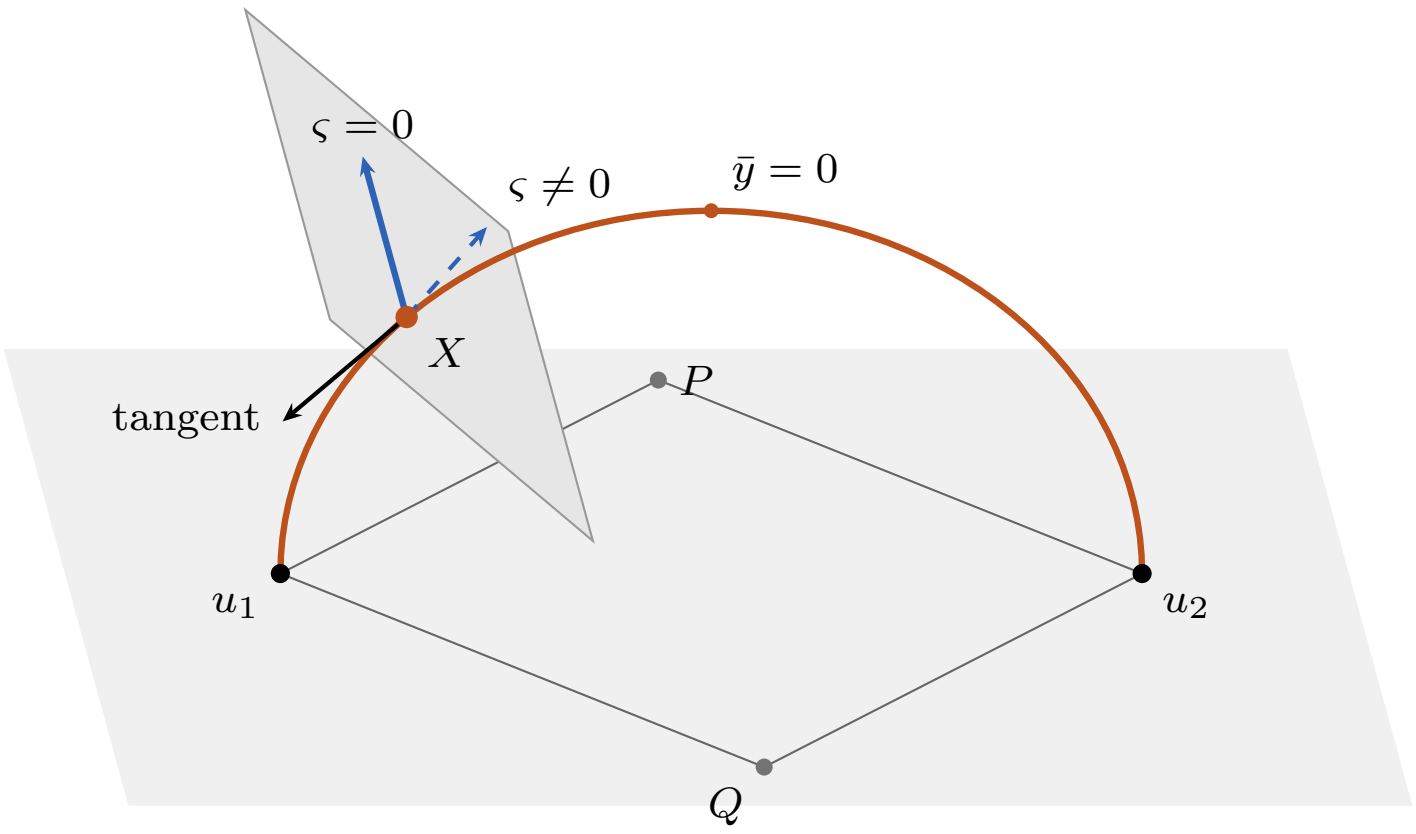
\begin{figure}[htbp]
	\centering
	\begin{tikzpicture}[x={(2.85cm,0cm)},y={(-.35cm,1.28cm)},z={(0cm,2.4cm)}]
		\fill[figfloor] (-1.5,-1.2,0)--(1.48,-1.2,0)--(1.48,1.16,0)--(-1.5,1.16,0)--cycle;
		\draw[black!60] (-1,0,0)--(0,1,0)--(1,0,0)--(0,-1,0)--cycle;
		\fill[black!10] (-.94,-.45,.94)--(-.33,-.45,.33)--(-.33,1.15,.33)--(-.94,1.15,.94)--cycle;
		\draw[black!40] (-.94,-.45,.94)--(-.33,-.45,.33)--(-.33,1.15,.33)--(-.94,1.15,.94)--cycle;
		\draw[very thick,figO] plot[domain=0:180,samples=64] ({cos(\x)},0,{sin(\x)});
		\draw[figflow,thick] (-.707,0,.707)--(-.995,0,.419) node[anchor=east,figlab]{tangent};
		\draw[figflow,very thick,figB] (-.707,0,.707)--(-.707,.83,.707)
		node[anchor=south,inner sep=2pt,figlab] {$\varsigma=0$};
		\draw[figflow,thick,dashed,figB] (-.707,0,.707)--(-.390,1.06,.390)
		node[anchor=south west,figlab] {$\varsigma\ne0$};
		\node[figdot,minimum size=4.2pt] at (-.707,0,.707) {};
		\node[anchor=north west,figlab] at (-.707,0,.707) {$X$};
		\node[figdot,minimum size=2.8pt] at (0,0,1) {};
		\node[above right,figlab] at (0,0,1) {$\bar y=0$};
		\node[figpt] at (-1,0,0) {}; \node[figlab,below left] at (-1,0,0) {$u_1$};
		\node[figpt] at (1,0,0) {};  \node[figlab,below right] at (1,0,0) {$u_2$};
		\node[figcorner] at (0,1,0) {};  \node[figlab,right] at (0,1,0) {$P$};
		\node[figcorner] at (0,-1,0) {}; \node[figlab,below left] at (0,-1,0) {$Q$};
	\end{tikzpicture}
	\caption{The scalar image of an equal-time pair in the form \cref{eq:geomformscalar}. The point $X$ lies on the geodesic anchored at $u_1,u_2$ (orange), at signed proper distance $\bar y$ from its top. The black arrow is the tangent of the geodesic at $X$, in the direction of decreasing $\bar y$. The blue arrows in the shaded normal plane show the velocity $V$ of the particle at two values of $\varsigma$, with $X$ fixed.}
	\label{fig:geomform}
\end{figure}

For a spacelike pair on the positive-energy scalar sheet, the position and velocity belong to orthogonal embedding planes. Let $U_a$ denote the boundary null vector normalized as in \cref{eq:nullvec} for which 
\begin{equation}
	U_a \cdot U_b = \frac{(a^+ - b^+)(a^- - b^-)}{2}\,.
\end{equation}
With $\operatorname{AdS}$ radius set to one, the embedding point $X$ and the future-directed unit tangent $V$ to the particle worldline are
\begin{equation}
		X = \frac{e^{-\bar y}U_{u_1} + e^{\bar y} U_{u_2}}{\sqrt{-\Delta^+\Delta^-}}, \qquad V = \frac{e^{-\varsigma}U_P - e^{\varsigma}U_Q}{\sqrt{-\Delta^+\Delta^-}}\,,\label{eq:geomformscalar}
\end{equation}
where 
\begin{equation}
	e^{2\varsigma} = \frac{\alpha\delta}{\beta\gamma} = \frac{m_Q}{m_P}\,,
\end{equation}
and $m_P, m_Q$ are the corner masses \cref{eq:massfrommomentum}. The signed weights $h$ and $\bar h$ coincide on the scalar slice and $m = \absv{Wz} = 2\absv h$. The first expression in \cref{eq:geomformscalar} is the embedding of \cref{eq:generalpair}. Each corner vector is orthogonal to both endpoint vectors and $U_P\cdot U_Q = -U_{u_1}\cdot U_{u_2}$. It follows that 
\begin{equation}
	X\cdot X = V\cdot V = -1,\qquad X\cdot V = 0\,.
\end{equation}
The particle sits at proper position $\bar y$ on the spacelike geodesic and crosses it orthogonally with rapidity $\varsigma$ in the normal plane (\cref{fig:geomform}). For an equal-time pair $\varsigma$ is the variable $\sigma_{\rm mod}$ of \cref{eq:cornerrapidityQ}. In the positive-energy convention with $x^\mu = (x^\pm, z)$,
\begin{equation}
	V^A = \pd{X^A}{x^\mu}V^\mu,\qquad V^\mu = -\frac{1}{m}g^{\mu\nu}p_\nu\,,
\end{equation}
where $A$ is the embedding space index. Reversing all four momenta keeps $X$ fixed and reverses the vector $-\frac1m g^{\mu\nu}p_\nu$. The future-directed tangent in \cref{eq:geomformscalar} is the same on both of the common-sign sheets and equals $\frac1m g^{\mu\nu}p_\nu$ on the reversed one. A real position alone does not ensure a timelike worldline. On the mixed scalar sheets with imaginary $W$ and real $z$, the bulk momentum is spacelike. 

The scalar family of \cref{subsec:scalarfamilyexactmap} gives this geometric form a meaning for fields. Its wavefunction \cref{eq:quenchwave} can be integrated along the geodesic that ends on a spacelike pair of boundary points. With $\dx s$ the element of proper length along $\Gamma(u_1, u_2)$,
\begin{equation}
	\int\limits_{\mathrlap{\Gamma(u_1, u_2)}}\dx s\;\sq*{\frac{z}{z^2 - (x^+ - u^+_0)(x^- - u^-_0)}}^{\Delta} = \frac{\Gamma(\frac{\Delta}{2})^2}{2\Gamma(\Delta)}\sq*{{\frac{-\Delta^+\Delta^-}{(u^+_1-u^+_0)(u^-_1 - u^-_0)(u^+_2 - u^+_0)(u^-_2 - u^-_0)}}}^{\frac\Delta 2}\,,\label{eq:geodesicintegral}
\end{equation}
where the $\Gamma$ on the RHS denotes the Gamma function. Up to a constant, the RHS is the three-point function of $O(u_0)$ with two operators of equal dimension at $u_1$ and $u_2$, divided by the two-point function of these two operators. It is therefore the matrix element, between the vacuum and the state, of the contribution of the family of $O$ to the product of the two operators. \Cref{eq:geodesicintegral} is then the matrix element of the statement that this contribution, the OPE block, is the bulk field integrated over $\Gamma(u_1, u_2)$, with the constant of~\cite{Czech:2016xec}. Integrals of bulk fields over geodesics also underlie the geodesic Witten diagrams of~\cite{Hijano:2015zsa}. In the collective theory, we can interpret the equation to mean that the component of $\eta(u_1 ,u_2)$ in a scalar family is the bulk field of that family integrated over the geodesic of the pair. The two conditions of \cref{eq:geomformscalar}, that $X$ lies on the geodesic of the pair and that the momentum is normal to it, are those of the classical limit of this integral.

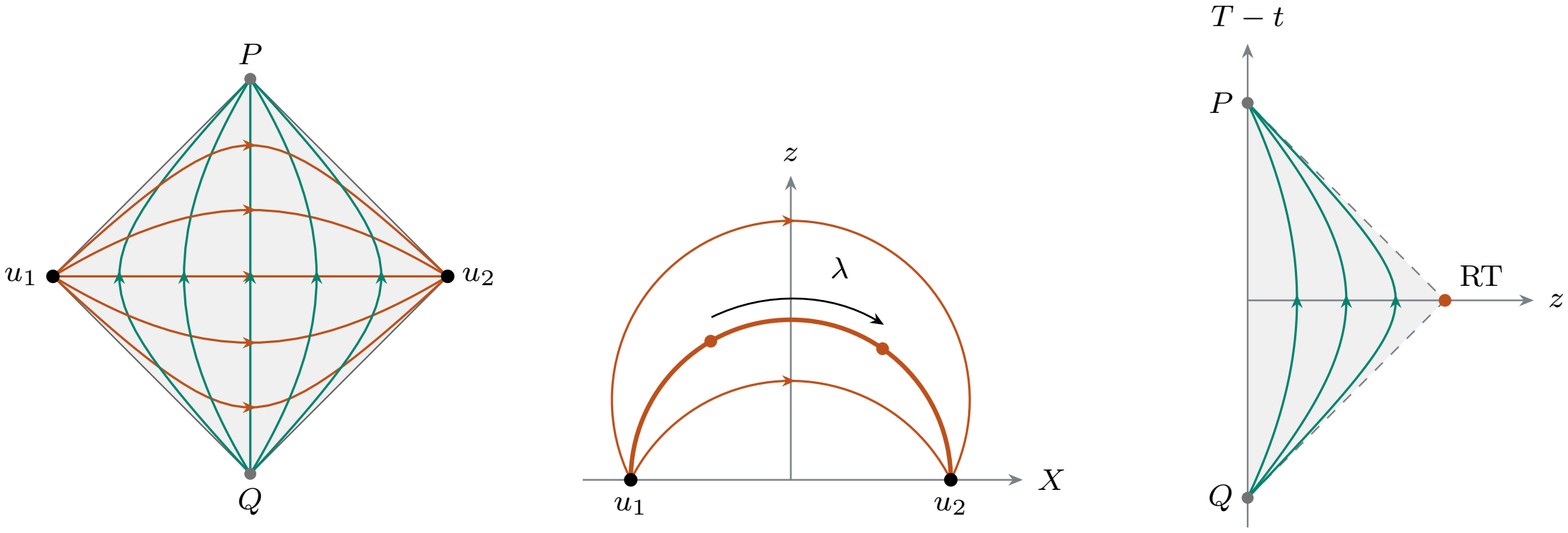
\begin{figure}[htbp]
	\centering
	\begin{minipage}[b]{.33\textwidth}\centering
		\begin{tikzpicture}[scale=1.85]
			\fill[figfloor] (-1,0)--(0,1)--(1,0)--(0,-1)--cycle;
			\draw[black!60] (-1,0)--(0,1)--(1,0)--(0,-1)--cycle;
			\foreach \c in {-0.8,-0.35,0.35,0.8}{
				\draw[figO,line width=.6pt] plot[domain=-3.2:3.2,samples=60] ({(tanh(\x+\c)+tanh(\x-\c))/2},{(tanh(\x+\c)-tanh(\x-\c))/2});
				\draw[figT,line width=.6pt] plot[domain=-3.2:3.2,samples=60] ({(tanh(\c+\x)+tanh(\c-\x))/2},{(tanh(\c+\x)-tanh(\c-\x))/2});
			}
			\draw[figO,line width=.6pt] (-1,0)--(1,0);
			\draw[figT,line width=.6pt] (0,-1)--(0,1);
			\foreach \c in {-0.8,-0.35,0,0.35,0.8}{
				\draw[figO,figflow,line width=.6pt] ({-0.02},{tanh(\c)})--({0.03},{tanh(\c)});
				\draw[figT,figflow,line width=.6pt] ({tanh(\c)},{-0.02})--({tanh(\c)},{0.03});
			}
			\node[figpt] at (-1,0) {}; \node[figlab,left] at (-1,0) {$u_1$};
			\node[figpt] at (1,0) {};  \node[figlab,right] at (1,0) {$u_2$};
			\node[figcorner] at (0,1) {};  \node[figlab,above] at (0,1) {$P$};
			\node[figcorner] at (0,-1) {}; \node[figlab,below] at (0,-1) {$Q$};
		\end{tikzpicture}
		\figpanel{a}{boundary}
	\end{minipage}\hfill
	\begin{minipage}[b]{.33\textwidth}\centering
		\begin{tikzpicture}[scale=1.5]
			\draw[figaxis] (-1.3,0)--(1.45,0) node[right,figlab]{$X$};
			\draw[figaxis] (0,0)--(0,1.9) node[above,figlab]{$z$};
			\draw[figO,line width=.6pt] (1,0) arc ({atan(0.5)}:{180-atan(0.5)}:{sqrt(1.25)});
			\draw[figO,line width=.6pt] (1,0) arc ({-atan(0.5)}:{180+atan(0.5)}:{sqrt(1.25)});
			\draw[very thick,figO] (1,0) arc (0:180:1);
			\draw[figO,figflow,line width=.6pt] (-0.02,0.618)--(0.03,0.618);
			\draw[figO,figflow,line width=.6pt] (-0.02,1.618)--(0.03,1.618);
			\node[figdot] (a) at (120:1) {};
			\node[figdot] (b) at (55:1) {};
			\draw[figflow,line width=.5pt] (116:1.13) arc (116:59:1.13);
			\node[figlab] at (77:1.36) {$\lambda$};
			\node[figpt] at (-1,0) {}; \node[figlab,below] at (-1,-0.02) {$u_1$};
			\node[figpt] at (1,0) {};  \node[figlab,below] at (1,-0.02) {$u_2$};
		\end{tikzpicture}
		\figpanel{b}{the slice $T=t$}
	\end{minipage}\hfill
	\begin{minipage}[b]{.3\textwidth}\centering
		\begin{tikzpicture}[scale=1.85]
			\fill[figfloor] (0,-1)--(1,0)--(0,1)--cycle;
			\draw[figaxis] (0,0)--(1.45,0) node[right,figlab]{$z$};
			\draw[figaxis] (0,-1.15)--(0,1.3) node[above,figlab]{$T-t$};
			\draw[figaux,dashed] (0,-1)--(1,0)--(0,1);
			\foreach \z in {0.25,0.5,0.75}{
				\draw[figT,line width=.6pt] plot[domain=-1:1,samples=61] ({(1+\z*\z)/(2*\z)-sqrt(\x*\x+((1+\z*\z)/(2*\z))^2-1)},{\x});
				\draw[figT,figflow,line width=.6pt] (\z,-0.02)--(\z,0.03);
			}
			\node[figdot] at (1,0) {};
			\node[figlab,above right] at (1,0) {RT};
			\node[figcorner] at (0,1) {};  \node[figlab,left] at (0,1) {$P$};
			\node[figcorner] at (0,-1) {}; \node[figlab,left] at (0,-1) {$Q$};
		\end{tikzpicture}
		\figpanel{c}{the plane $X=x_c$}
	\end{minipage}
	\caption{The two one-parameter subgroups \cref{eq:1psubgroups} of the stabilizer of an equal-time pair. (a) On the boundary both fix $u_1$, $u_2$, $P$ and $Q$. The orbits of the subgroup $\lambda=\mu$ run from $u_1$ to $u_2$ (orange), and those of the modular flow, $\lambda=-\mu$, from $Q$ to $P$ (teal). (b) In the bulk the subgroup $\lambda=\mu$ translates the scalar image along the geodesic anchored at the pair, by the proper distance $\lambda$; its other orbits on the slice are the arcs through $u_1$ and $u_2$. (c) The modular flow fixes every point of that geodesic. In the plane $X=x_c$, which the geodesic crosses at its top (dot), the flow is a boost about that point. Its orbits run from $Q$ to $P$ inside the entanglement wedge (grey).}
	\label{fig:stabilizer}
\end{figure}

The stabilizer of the pair acts separately on the two rapidities (\cref{fig:stabilizer}). In the notation of \cref{eq:stabilizer}, $\lambda = \mu$ translates $\bar y$ by $\lambda$ along the geodesic. Modular flow $\lambda = -\mu$ fixes $X$ and sends $\varsigma \to \varsigma - \lambda$. Conversely, fixing the reduced state $(X, V, m)$ leaves one free choice, the direction of a spacelike geodesic through $X$ orthogonal to $V$. The flow of $p_\theta$ rotates this direction. Within the chart, the two endpoints of each such geodesic give a bilocal preimage with the corresponding momenta. 

\subsubsection{Casimir flows and the choice of map}\label{subsubsec:casimirflow}
This subsection shows how the four maps of \cref{tab:othermaps} are related by the flows of the weights and by the exchange $\sigma$, and that the requirement that the scalar image of a fixed pair be a curve leaves only the geodesics $\Gamma(u_1,u_2)$ and $\Gamma(P,Q)$.

The flow of $F(h,\bar h)$ is the flow of $h$ for the time $\pd{F}{h}$ together with the flow of $\bar h$ for the time $\pd{F}{\bar h}$, and the two act on different chirality sectors. In the plus sector, the flow of $h = \Delta^+\alpha\beta$ for a time $t$ keeps $L_{-1}$ and the weighted mean position $\frac{L_0}{L_{-1}}$ fixed, moves the two boundary points along the $u^+$ line, and rotates their roots by the angle $\frac t2$,
\begin{equation}
	\alpha \to \alpha \cos \frac t2 + \beta\sin\frac t2,\qquad \beta \to \beta \cos \frac t2 - \alpha \sin \frac t2\,.\label{eq:rootrotation}
\end{equation}
For $k_{1\,+}k_{2\,+} > 0$ the orbit is closed, and after time $\pi$ the two points have exchanged places. The minus sector works in the same way with the flow of $\bar h = -\Delta^-\gamma\delta$. The exchange \cref{eq:diagexchange} preserves all six conformal charges. For $k_{1\,-}k_{2\,-}> 0$ it is the time-$\pi$ flow of the signed weight $\bar h = -\Delta^-\gamma\delta$ on the projected boundary phase space. The root rotation \cref{eq:rootrotation} lifts this flow to $(\gamma, \delta) \to (-\delta, \gamma)$. Exchanging the endpoints and then taking principal roots gives $(\delta, \gamma)$. The two operations agree on the endpoint coordinates and momenta. The Hamiltonian lift preserves $\bar h$, whereas the principal root exchange reverses it. Composing the covariant map with the first operation gives $\mathsf M'_\sigma$ and composing it with the second gives $\mathsf M_\sigma$. 

Three operations on bilocals discussed so far resemble each other, and we keep them apart here. On the covariant map \cref{eq:mapR} with positive roots,
\begin{enumerate}[(i)]
	\item the exchange of both labelled points, $(u_1, k_1)\leftrightarrow (u_2, k_2)$ fixes $x^\pm$ and $W$ and reverses $(z, p_z, \theta, p_\theta)$,
	\item the reversal of both minus roots $(\gamma, \delta) \to (-\gamma, -\delta)$ fixes $x^\pm$, $p_\theta$ and $\theta$ and reverses $z, p_z, W$,
	\item the exchange of the minus components along \cref{eq:diagexchange} changes which components are paired and gives $\mathsf M_\sigma$ with principal roots and $\mathsf M'_\sigma$ with the Hamiltonian lift, as just described.
\end{enumerate}
The first two send the image to the same antipodal point, with opposite spin in (i) and with the same spin in (ii). We call (i) the label exchange, (ii) the root reversal and (iii) the (diagonal) exchange. 

In the bulk $\bar h = \frac{Wz - p_\theta}{2}$. On the real massive scalar sheet the $Wz$ flow advances proper time along the worldline, with orientation fixed by the sheet, and the $p_\theta$ flow shifts the spin angle. The elapsed proper time for the exchange is $\frac\pi 2$. A unit timelike geodesic has 
\begin{equation}
	X(\tau) = X(0)\cos \tau + V(0)\sin \tau\,.
\end{equation}
Thus the scalar images of $\mathsf M'_\sigma$ and of $\mathsf M$ on the same oriented worldline satisfy
\begin{equation}
	X_{\mathsf M} = \pm V_{\mathsf M'_\sigma},\qquad V_{\mathsf M} = \mp X_{\mathsf M'_\sigma}\,.
\end{equation}
The image of $\mathsf M$ lies in the endpoint plane of \cref{eq:geomformscalar}, while the image of $\mathsf M'_\sigma$, a quarter period later, lies in the corner plane. More generally, at fixed discrete choices and on a simply connected regular chart, the continuous freedom in the matching is a flow generated by $F(h, \bar h)$. On the physical scalar sheet, with the orientation fixed above, the image under the map with a given $F$ is 
\begin{equation}
	X_F = X\cos \tau + V \sin \tau\,,\label{eq:XF}
\end{equation}
where 
\begin{equation}
	\tau = \frac12\pts*{\pd{F}{h} + \pd{F}{\bar h}}\bigg\rvert_{h = \bar h}\,.
\end{equation}
The tuple $(X, V)$ is the image \cref{eq:geomformscalar} under the covariant map and the proper time $\tau$ depends on the bilocal only through its mass $m = 2h$. Fix the pair and vary the momenta at fixed $m$. By \cref{eq:geomformscalar}, $X$ moves along $\Gamma(u_1, u_2)$ with $\bar y$ and $V$ along $\Gamma(P, Q)$ with $\varsigma$, independently and in complementary planes, so $X_F$ sweeps a surface unless $\sin2\tau = 0$. By continuity in $m$, on a connected, regular, real common-sign scalar chart, the image of a fixed pair with vanishing spin is a curve only for 
\begin{equation}
	\tau \in \sets*{0, \frac\pi2, \pi, \frac{3\pi}{2}}\mod{2\pi}\,,\label{eq:tauvalues}
\end{equation}
and the curve is a geodesic, $\Gamma(u_1, u_2)$ for $\tau = 0, \pi$ and $\Gamma(P, Q)$ for $\tau = \frac\pi 2, \frac{3\pi}{2}$. The values $\tau$ and $\tau+\pi$ differ by the antipodal map $z \to -z$ on the Poincar\'e patch. \Cref{eq:tauvalues} selects the scalar positions only. Moreover, it selects two geodesics and not a finite set of maps. 

\begin{figure}[htbp]
	\centering
	\begin{tikzpicture}[x=1cm,y=1cm,
		mapbox/.style={draw,rounded corners=2pt,minimum width=2.0cm,minimum height=1.05cm,align=center,inner sep=2pt,font=\small},
		lab/.style={figlab,fill=white,inner sep=1.5pt}]
		\node[mapbox,draw=figO,fill=figO!5,line width=.85pt] (A) at (0,2.5) {$\mathsf M$\\[-1pt]{\scriptsize $\Gamma(u_1,u_2)$}};
		\node[mapbox,draw=figT,fill=figT!5,line width=.85pt] (I) at (3.7,2.5) {$\mathsf M_\sigma$\\[-1pt]{\scriptsize $\Gamma(P,Q)$}};
		\node[mapbox,draw=figT,fill=figT!5,line width=.85pt] (II) at (0,0) {$\mathsf M'_\sigma$\\[-1pt]{\scriptsize $\Gamma(P,Q)$}};
		\node[mapbox,draw=figO,fill=figO!5,line width=.85pt] (Ap) at (3.7,0) {$\mathsf M'$\\[-1pt]{\scriptsize $\Gamma(u_1,u_2)$}};
		\draw[{Stealth[length=4pt]}-{Stealth[length=4pt]}] (A)--(I) node[midway,lab] {$\sigma$};
		\draw[{Stealth[length=4pt]}-{Stealth[length=4pt]}] (II)--(Ap) node[midway,lab] {$\sigma$};
		\draw[{Stealth[length=4pt]}-{Stealth[length=4pt]}] (A)--(II) node[midway,lab] {quarter turn};
		\draw[{Stealth[length=4pt]}-{Stealth[length=4pt]}] (I)--(Ap) node[midway,lab] {quarter turn};
		\node[figlab,anchor=east] (S) at (-1.6,2.5) {$\mathsf M_{\rm on}$};
		\draw[figaux,-{Stealth[length=3.5pt]},dashed] (A)--(S);
	\end{tikzpicture}
	\caption{The four maps to $\operatorname{AdS}_3$, each with the geodesic on which the scalar image of a pair lies, when that image exists. Either lift of the exchange \cref{eq:diagexchange}, $\sigma$, or a quarter turn of the Casimir flow, changes the anchors from the two points (orange) to the other two corners (teal). The dashed arrow indicates that the on-shell map $\mathsf M_{\rm on}$ is the limit of $\mathsf M$ for constituents of opposite chirality.}
	\label{fig:maps}
\end{figure}
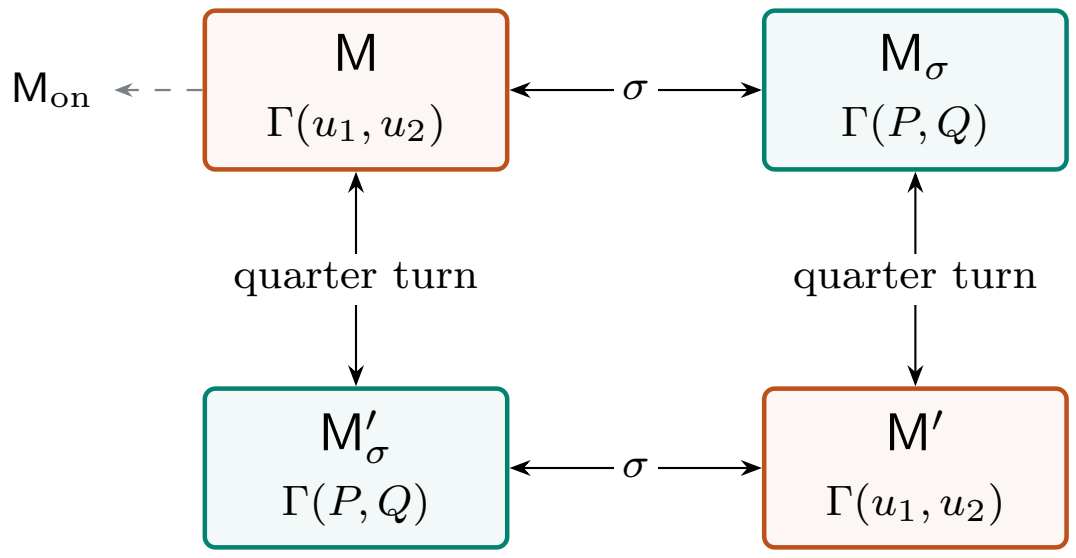

The maps of \cref{tab:othermaps} are four representatives of these choices, one for each anchor and each of the two lifts of the roots, together with their partners under $z \to -z$. The maps $\mathsf M$ and $\mathsf M'$ are anchored at the points, and $\mathsf M_\sigma$ and $\mathsf M'_\sigma$ at the corners (\cref{fig:maps}). For a spacelike pair, $\Delta^+ > 0 > \Delta^-$, with positive momenta, $\mathsf M$ has a real scalar image that ends on the pair, and $\mathsf M'_\sigma$ has a real scalar image on $\Gamma(P, Q)$. The map $\mathsf M'$ has $p_\theta = \Delta^+\alpha\beta - \Delta^-\gamma\delta > 0$ there and so no scalar image. Its real scalar sections belong to timelike pairs, although $\mathsf M'$ itself is real at every spin on the regular common-sign sheet. The map $\mathsf M_\sigma$ shares the same $p_\theta$ and thus has no scalar image of the pair either. Among these representatives the real, endpoint-anchored scalar image of a spacelike pair with positive momenta thus selects $\mathsf M$, and for an equal-time pair the image is the RT geodesic.

At the quantum level the exchange acts on wavefunctions by a sign. For two constituents of weight $j$ in the minus sector, the component of weight $\bar h = 2j+n$ is $\Xi_n$ of \cref{eq:gegenbauer} in the minus momenta times a function of $(k_{1\,-} + k_{2\,-})$, and the exchange multiplies it by
\begin{equation}
	(-1)^n = e^{i\pi(\bar h - 2j)}\,.
\end{equation}
In the convention of \cref{subsec:signs}, in which the flow of $F$ for unit time acts on wavefunctions as $e^{i\hat F}$, this is the quantum form of the statement that $\sigma$ is the time-$\pi$ flow of $\bar h$, \emph{i.e.} on the family of weight $\bar h$ that flow is the phase $e^{i\pi\bar h}$ up to a constant. Two maps that differ by the exchange, such as $\mathsf M$ and $\mathsf M_\sigma$, give bulk fields that differ by this sign on each family of operators. The exchange $\sigma$ acts on minus components only. The exchange of both labelled points interchanges both chiralities.

\subsection{Images of a fixed pair of points}\label{subsec:images}
We now fix the two boundary points and let the momenta vary over the sign sectors. For the on-shell map and the covariant map this section gives the bulk curve on which the scalar images lie, the real or complex section of it that each sector reaches, and the part of the entanglement entropy (EE) or the timelike entanglement entropy (TEE) that the regulated length reproduces. The scalar image of a fixed bilocal lies on one complex geodesic. For $\mathsf M$, and for the on-shell map in a gauge, it is $\Gamma(u_1, u_2)$, anchored at $u_1$ and $u_2$.

The momenta decide which real or complex sections are reached. Without a gauge choice, the image  of the on-shell map is the null ray from one corner, whose finite intersection with $\Gamma(u_1, u_2)$ exists under the condition \cref{eq:onshellconditionnull}. For the covariant map the statement holds on the regular part of the scalar slice, \emph{i.e.} $p_+p_-W \neq 0$, and it is the null-intersection identity \cref{eq:nullconditions} with the explicit position \cref{eq:scalarcanonicalfactors}. The length of a curve is its regulated length at leading order in $\epsilon$, with the cutoff imposed on the radial coordinate of the section in question, and a length reproduces an entropy $S$ when $S = \frac{\mathcal L}{4G}$ at that order. For the on-shell map, we first fix the slice. For the covariant map, we first impose $p_\theta = 0$ and then use the sign of the corner product to identify the real or imaginary depth in $\operatorname{AdS}$.

\subsubsection{On-shell map}
On shell we take $k_{1\,+}$ and $k_{2\,-}$ such that they are real and share a sign, so that everything is real. For opposite signs, $K_Q$ is spacelike and the gauge-fixed point lies on the sections with imaginary $z$ found for the covariant map. Without a gauge choice the image is the null ray of \cref{eq:onshellAdS} with at most one finite point on $\Gamma(u_1, u_2)$. Once the gauge is fixed, the bulk point moves along a curve as the ratio of the two momenta varies. For $k_{1\,+}, k_{2\,-}> 0$, the two standard pairs give us real curves. For an equal-time pair $(t, x_c \mp R)$ in the gauge $T = t$, we have the image
\begin{equation}
	(X - x_c)^2 + z^2 = R^2\,,\label{eq:RTgeodesicimage}
\end{equation}
and for an equal-position pair $(t_c\mp R, x)$ in the gauge $X = x$,
\begin{equation}
	(T-t_c)^2 - z^2 = R^2\,.\label{eq:realTEEimage}
\end{equation}
At leading order in $\epsilon$, both have the regulated length $2\log(\frac{2R}{\epsilon})$. The first is the RT geodesic and gives all of $S_{\rm EE}$, and the second gives the real part of $S_{\rm TEE}$. On the second curve, the branch from $u_1$ has $z<0$ and should be read as an image on the partner sheet $z\to -z$. Furthermore, the image consists of the two real spacelike branches of the TEE extremal curve~\cite{Doi:2022iyj, Doi:2023zaf}, which run from $u_1$ and $u_2$ to the Poincar\'e horizon. In~\cite{Doi:2022iyj, Doi:2023zaf} the imaginary part $\frac{i\pi c}{6}$ comes from a timelike geodesic that joins the two branches. In Poincar\'e coordinates it is $z^2 - (T - t_c)^2 = R^2$~\cite{Shalamzari:2026dgq}, which meets the branches on the Poincar\'e horizon, and the on-shell map does not produce it. In contrast, the RT geodesic is obtained in full. The two spacelike branches are the fixed points of the subgroup $\lambda=-\mu$ of the stabilizer, \cref{eq:1psubgroups}, the flow used in~\cite{Fareghbal:2020dtq,Wen:2024yny}, and the timelike geodesic is the fixed set of a bulk Killing flow that does not fix $u_1$ and $u_2$~\cite{Shalamzari:2026dgq}. In the Rindler frame of the interval, a rotating BTZ black hole, the branches lie on the inner horizon and the timelike geodesic runs between the inner and outer horizons~\cite{Wen:2024yny,Shalamzari:2026icf}.

\subsubsection{Covariant map}\label{subsubsec:imagesR}
\begin{figure}[htbp]
	\centering
	\begin{minipage}[b]{.49\textwidth}\centering
		\begin{tikzpicture}[x={(1.58cm,0cm)},y={(0.58cm,0.44cm)},z={(0cm,1.58cm)}]
			\fill[figfloor] (-1.6,-1.5,0)--(1.6,-1.5,0)--(1.6,1.5,0)--(-1.6,1.5,0)--cycle;
			\draw[black!60] (-1,0,0)--(0,1,0)--(1,0,0)--(0,-1,0)--cycle;
			\draw[figaxis] (1.6,-1.5,0)--(1.9,-1.5,0) node[right,figlab]{$X$};
			\draw[figaxis] (1.6,1.5,0)--(1.6,1.9,0) node[above,figlab]{$T$};
			\draw[figaxis] (-1.6,-1.5,0)--(-1.6,-1.5,0.5) node[above,figlab]{$z$};
			\draw[very thick,figO] plot[domain=0:180,samples=60] ({cos(\x)},0,{sin(\x)});
			\draw[thick,figO,figimag] plot[domain=1:1.5,samples=30] ({\x},0,{-sqrt(\x*\x-1)});
			\draw[thick,figO,figimag] plot[domain=1:1.5,samples=30] ({-\x},0,{-sqrt(\x*\x-1)});
			\node[figpt] at (-1,0,0) {}; \node[figlab,below left] at (-1,0,0) {$u_1$};
			\node[figpt] at (1,0,0) {};  \node[figlab,below right] at (1,0,0) {$u_2$};
			\node[figcorner] at (0,1,0) {};  \node[figlab,right] at (0,1,0) {$P$};
			\node[figcorner] at (0,-1,0) {}; \node[figlab,below] at (0,-1,0) {$Q$};
			\node[figlab] at (0,0,1.17) {$z$ real};
			\node[figlab,left] at (1.38,0,-1.05) {$z=i\tilde z$};
			\path (0,0,-1.20); 
		\end{tikzpicture}
		\figpanel{a}{equal-time pair}
	\end{minipage}\hfill
	\begin{minipage}[b]{.49\textwidth}\centering
		\begin{tikzpicture}[x={(1.58cm,0cm)},y={(0.58cm,0.44cm)},z={(0cm,1.58cm)}]
			\fill[figfloor] (-1.6,-1.5,0)--(1.6,-1.5,0)--(1.6,1.5,0)--(-1.6,1.5,0)--cycle;
			\draw[black!60] (-1,0,0)--(0,1,0)--(1,0,0)--(0,-1,0)--cycle;
			\draw[thick,figO,figimag] plot[domain=0:180,samples=60] (0,{cos(\x)},{-sin(\x)});
			\draw[thick,figT] plot[domain=0:1.1,samples=40] (0,{cosh(\x)},{sinh(\x)});
			\draw[thick,figT] plot[domain=0:1.1,samples=40] (0,{-cosh(\x)},{sinh(\x)});
			\node[figpt] at (0,-1,0) {}; \node[figlab,below right] at (0,-1,0) {$u_1$};
			\node[figpt] at (0,1,0) {};  \node[figlab,above left,inner sep=1.5pt] at (0,1,0) {$u_2$};
			\node[figcorner] at (1,0,0) {};  \node[figlab,below right] at (1,0,0) {$P$};
			\node[figcorner] at (-1,0,0) {}; \node[figlab,below left] at (-1,0,0) {$Q$};
			\node[figlab,right] at (0.12,0,-1.02) {$z=i\tilde z$};
			\node[figlab,right] at (0,1.67,1.3) {$z$ real};
			\path (0,0,-1.20); 
		\end{tikzpicture}
		\figpanel{b}{equal-position pair}
	\end{minipage}
	\caption{The images of the two standard pairs for $R=1$. The grey plane is the boundary; real depth is drawn upwards, and a section with imaginary depth, $z=i\tilde z$, is drawn downwards, by $\absv{\tilde z}$, and dashed. (a) For an equal-time pair, \cref{eq:mapRimagesequaltime}, the scalar image of the covariant map is the RT geodesic in the sectors $(++++)$, $(----)$, $(+--+)$ and $(-++-)$ (solid), and its continuation outside the interval in $(++--)$ and $(--++)$ (dashed). (b) For a pair at equal position, \cref{eq:mapRimagesequalposition}, the scalar image of the covariant map is the section that joins $u_1$ and $u_2$, in the sectors $(-+-+)$ and $(+-+-)$ (dashed). The real branches \cref{eq:realTEEimage} of the same complex geodesic (teal) are reached by the on-shell map, the branch from $u_1$ on the partner sheet $z\to-z$.}
	\label{fig:images}
\end{figure}
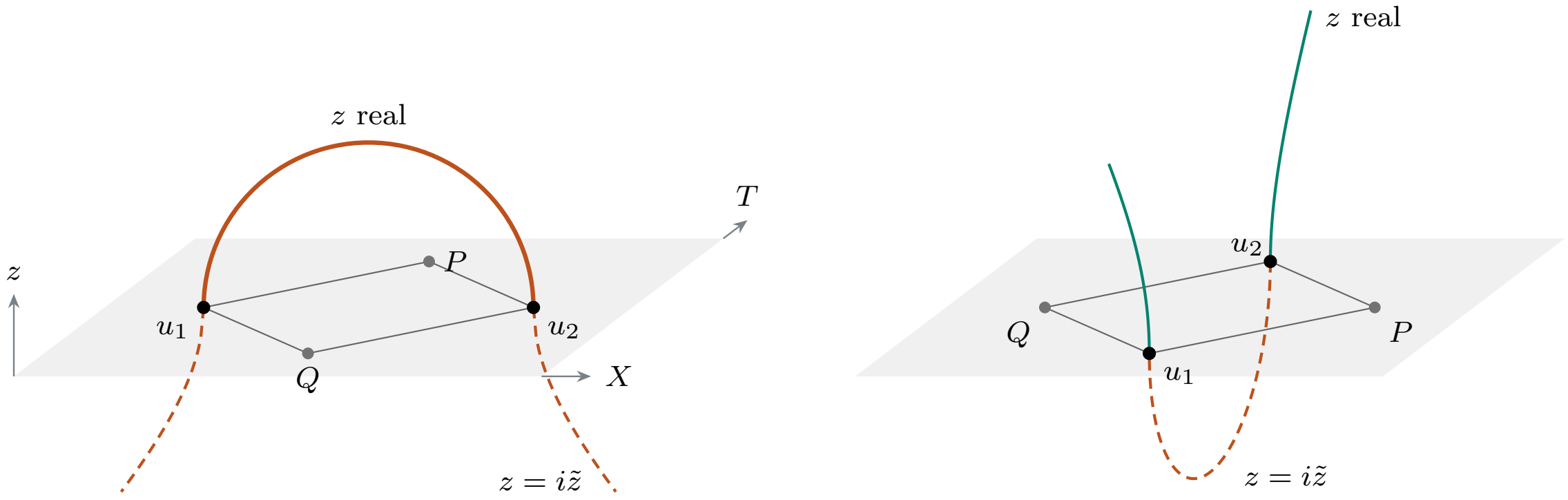

We take $k_{a\,\pm}$ to be real, and the relevant combinations are the corner momenta \cref{eq:cornermomenta}. By the existence condition \cref{eq:existence}, a sign sector contains scalar points only if the phases of $\alpha\beta$ and $\gamma\delta$ match the signs of $\Delta^\pm$. By the reality condition \cref{eq:reality}, at such a point $T$ and $X$ are real and $z$ is real for $k_{1\,+}k_{2\,-}>0$ and imaginary for $k_{1\,+}k_{2\,-}<0$. For the two standard pairs we list the scalar images below, and sectors not listed have no scalar image (\cref{fig:images}). 

For an equal-time pair,
\begin{equation}
	\begin{aligned}
		(++++),\;(----),\;(+--+),\;(-++-)&: z\in \mathbb R,\; &T=t,\;\; &(X-x_c)^2 + z^2 = R^2\,,\\
		(++--),\;(--++)&: z\in i\mathbb R,\; &T=t,\;\; &(X-x_c)^2 - \tilde z^2 = R^2\,,
	\end{aligned}\label{eq:mapRimagesequaltime}
\end{equation}
and for an equal-position pair,
\begin{equation}
	(-+-+),\;(+-+-): z\in i\mathbb R,\quad X=x,\quad (T-t_c)^2 + \tilde z^2 = R^2\,,\label{eq:mapRimagesequalposition}
\end{equation}
where $z = i\tilde z$ when $z$ is imaginary above. 

For the sectors where $z$ is real above, the image lies on real Lorentzian $\operatorname{AdS}_3$ and is the RT geodesic. Its length gives the whole entanglement entropy. In $(++++)$ and $(----)$ the weights are real. In $(+--+)$ and $(-++-)$, $W$ is imaginary and the bulk momentum is spacelike. By \cref{eq:casimireigenvalues} $h^2 = k_{1\,+}k_{2\,+}(\Delta^+)^2 < 0$ there, so the weights are imaginary and the image is an analytic continuation, not the image of a unitary primary. For sectors where $z$ is imaginary, the image lies on its complexification. In the case of an equal-time pair with $z$ imaginary, the image lies outside the interval, $\absv*{X - x_c} > R$. The weights are imaginary. At leading order its length, regulated at $\absv{\tilde z} = \epsilon$, is $2\log(\frac{2R}{\epsilon})$ but it is not a part of $S_{\rm EE}$. For the equal-position pair the off-shell image is the section with imaginary $z$ that joins $u_1$ and $u_2$, with $\Im z > 0$ in $(-+-+)$ and $\Im z < 0$ in $(+-+-)$. Its corner momenta are spacelike but $k_{1\,+}k_{2\,+}> 0$, so the weights are real. Its induced metric and its length are given by,
\begin{equation}
	\dx s^2 = \frac{\dx \tilde z^2 + \dx T^2}{\tilde z^2},\qquad \mathcal L = 2\operatorname{arccosh}\frac{R}{\epsilon}\simeq 2\log\frac{2R}{\epsilon}\,,
\end{equation}
where the cutoff is $\absv{\tilde z} = \epsilon$. If we implement the physically relevant cutoff $z = +\epsilon$ and $\Im z \gtrless 0$, 
\begin{equation}
	\mathcal L = 2\operatorname{arcsinh}\frac{R}{\epsilon} \pm i\pi \simeq 2\log\frac{2R}{\epsilon}\pm i\pi\,.\label{eq:TEELength}
\end{equation}
Here the curve is continued at both ends to the real branches of the same complex geodesic, where the cutoff $z = +\epsilon$ is imposed. With the cutoff on $z$, the section therefore gives, at leading order in $\epsilon$, the full timelike entanglement entropy,
\begin{equation}
	S = \frac c3\log\frac{2R}{\epsilon}\pm \frac{i\pi c}{6}\,,\label{eq:TEEFull}
\end{equation}
with the positive imaginary term for $(-+-+)$ and the negative imaginary term for $(+-+-)$. Note that we label the point with larger time $2$. This assignment to sectors holds with principal roots. The interpretation of the $i\pi$ term as a range of rapidity can be found in \cref{subsec:complexrapidity} and the ordering of the two operators that selects the sign is in \cref{subsec:signipi}. The real TEE branches are not scalar images of the covariant map. They are rather reached by the on-shell map in the equal-position gauge \cref{eq:equalposgaugeAdS}. Off shell they are the scalar images of $\mathsf M'$ with the sign of $z$ of the on-shell map. 

More generally, for either pair the eight sectors in which the two corner momenta are both timelike or both spacelike are divided between $\mathsf M$ and $\mathsf M'$. The covariant map has no scalar point in those sectors which are not listed in \cref{eq:mapRimagesequaltime,eq:mapRimagesequalposition}. There $h^2 = \bar h^2$ holds only on the second branch $\Delta^+\alpha\beta = \Delta^-\gamma\delta$ which is equivalent to the usual branch with just one root reversed, and the scalar points are those of $\mathsf M'$. In the remaining eight sectors where one corner momentum is timelike and the other spacelike, neither of the maps has a scalar point. $\mathsf M$ and $\mathsf M'$ are the two lifts of the roots for the pairing $M_X(u^-_1) = u^+_2$ \cref{eq:MobiusConditions} and $\mathsf M_\sigma$ and $\mathsf M'_\sigma$ are the two lifts for the pairing $M_X(u^-_a) = u^+_a$.

We summarize the properties of the covariant map that the rest of the paper uses. Fix two boundary points $u_1, u_2$ that are not null separated, and let the momenta vary on the scalar slice of $\mathsf M$. The scalar image then lies on the geodesic $\Gamma(u_1, u_2)$ that ends on the two points, at the signed proper distance $\bar y$ from its point of maximal depth, where $\bar y$ is the mean corner rapidity, \cref{eq:meanrapidity,eq:generalpair}. Its velocity is normal to the geodesic and has rapidity $\varsigma$ in the normal plane, \cref{eq:geomformscalar}. The two subgroups \cref{eq:1psubgroups} of the stabilizer of the pair move $\bar y$ and $\varsigma$ independently, and the modular flow moves only $\varsigma$. The sign sector of the momenta decides which section of the complex geodesic is reached, \cref{eq:mapRimagesequaltime,eq:mapRimagesequalposition}. For an equal-time pair the physical sector gives the RT geodesic, and for a pair at equal position the sectors $(+-+-)$ and $(-+-+)$ give the section that carries the timelike entanglement entropy.

\section{Rapidity, geodesic length, and the UV cutoff}
\label{sec:geodesics}
When the two points of a bilocal are held fixed and its momenta vary, the scalar image moves along the geodesic of \cref{subsubsec:nullintersection}. The proper distance it moves is the change of the mean corner rapidity $\bar y$ \cref{eq:meanrapidity}, which for an equal-time pair is the corner rapidity $y$ \cref{eq:cornerrapidityQ}. Holographic entropies are proportional to the lengths of such geodesics, so in the bilocal variables they become ranges of corner rapidity. In this way we read off the logarithmic term of the entanglement entropy, the imaginary part $\frac{i\pi c}{6}$ of the timelike entanglement entropy and its sign, and the form that the holographic UV cutoff takes on the CFT momenta. The properties of the covariant map that we use are summarized at the end of \cref{subsec:images}.

\subsection{Length along the RT geodesic}\label{subsec:lengthRT}
Take an equal-time pair $u_{1,2}=(t,x_c\mp R)$ with positive momenta, so that $\Delta^+=-\Delta^-=2R$. Then $y_P=y$ and $\bar y=y$ by \cref{eq:meanrapidity}, and \cref{eq:generalpair} becomes
\begin{equation}
	T=t,\qquad X-x_c=R\tanh y,\qquad z=R\operatorname{sech}y\,.\label{eq:RTrapidity}
\end{equation}
With principal roots the same holds in the $(----), (+--+)$ and $(-++-)$ sectors of \cref{eq:mapRimagesequaltime}, where both corner momenta are timelike and $y$ is real. The on-shell map in the equal-time gauge \cref{eq:equaltimegaugeAdS} gives the same curve, with
\begin{equation}
	e^{2y}=\frac{k_{2\,-}}{k_{1\,+}}\,.\label{eq:definingrapidity}
\end{equation} 
The point $y=0$ is the top of the RT geodesic and $y\to\pm\infty$ are its endpoints. On the slice $T=t$,
\begin{equation}
	\dx s^2=\frac{\dx X^2+\dx z^2}{z^2}=\dx y^2\,,\label{eq:dsdy}
\end{equation}
so proper length along the RT geodesic \cite{Ryu:2006bv} is corner rapidity. By \cref{eq:entropyfromlengthAdS} a segment of the geodesic between the points $y_1$ and $y_2$, with $\Delta y = \absv{y_2 - y_1}$, carries
\begin{equation}
	S=\frac c6\,\Delta y\,,
\end{equation}
that is $\frac c6$ per unit of corner rapidity. The equality of length and rapidity comes from the stabilizer of the pair, \cref{eq:1psubgroups} and \cref{fig:stabilizer}. Its subgroup $\lambda=\mu$ boosts the corner momenta, which shifts $y$ by $\lambda$, and in the bulk it translates the image along the geodesic by the same proper distance. The modular flow leaves both unchanged. For a general spacelike pair the same holds with the mean corner rapidity $\bar y$ instead of $y$. In the construction of \cite{Casini:2011kv} the RT geodesic is the horizon of a hyperbolic black hole at temperature $\frac{1}{2\pi}$ in units of its curvature radius, and $\frac c6$ is its entropy per unit length.

\begin{figure}[htbp]
	\centering
	\begin{tikzpicture}[scale=1.6]
		\draw[thick,figB!45] (-1.9,0) arc (180:0:0.7);
		\draw[thick,figB!45] (-3.0,0) arc (180:0:1.6);
		\draw[figaux] (-3.35,0)--(4.3,0);
		\draw[line width=2pt] (-1.2,0)--(1.2,0);
		\node[figlab] at (0,-0.21) {$A$};
		\node[figlabg] at (-2.5,-0.17) {$A'$};
		\node[figlabg] at (2.0,-0.17) {$A'$};
		\draw[very thick,figO] (1.2,0) arc (0:180:1.2);
		\node[figlab] at (0.20,1.34) {$G_A$};
		\draw[thick,figT] (0.1,0) arc (0:180:0.5);
		\node[figlab,fill=white,inner sep=.9pt] at (-0.4,0.2) {both in $A$};
		\draw[thick,black!45] (3.9,0) arc (0:180:0.5);
		\node[figlab] at (3.4,0.2) {both in $A'$};
		\draw[thick,figB] (2.6,0) arc (0:180:1.0);
		\node[figpt,minimum size=3pt] at (0.6,0) {}; \node[figlab,below] at (0.6,-0.02) {$u$};
		\node[figpt,minimum size=3pt] at (2.6,0) {}; \node[figlab,below] at (2.6,-0.02) {$v$};
		\fill (0.9375,0.7491) circle (1.1pt);
		\draw (0.9375,0.7491) ++(-51.4:0.26) arc (-51.4:41.5:0.26);
		\node[figlab] at (1.33,0.72) {$\vartheta$};
		\node[figlab] at (1.75,1.12) {straddling};
	\end{tikzpicture}
	\caption{Pairs of points on the time slice of an interval $A$ with complement $A'$, drawn with their geodesics. A pair with both points in $A$ has its geodesic inside the RT geodesic $G_A$ (orange), and a pair with both points in $A'$ has it outside. The geodesic of a pair that straddles an endpoint of $A$, with one point $u$ in $A$ and the other $v$ in $A'$, crosses $G_A$ once, at an angle $\vartheta$ (blue, with two more such pairs in pale blue).}
	\label{fig:classes}
\end{figure}
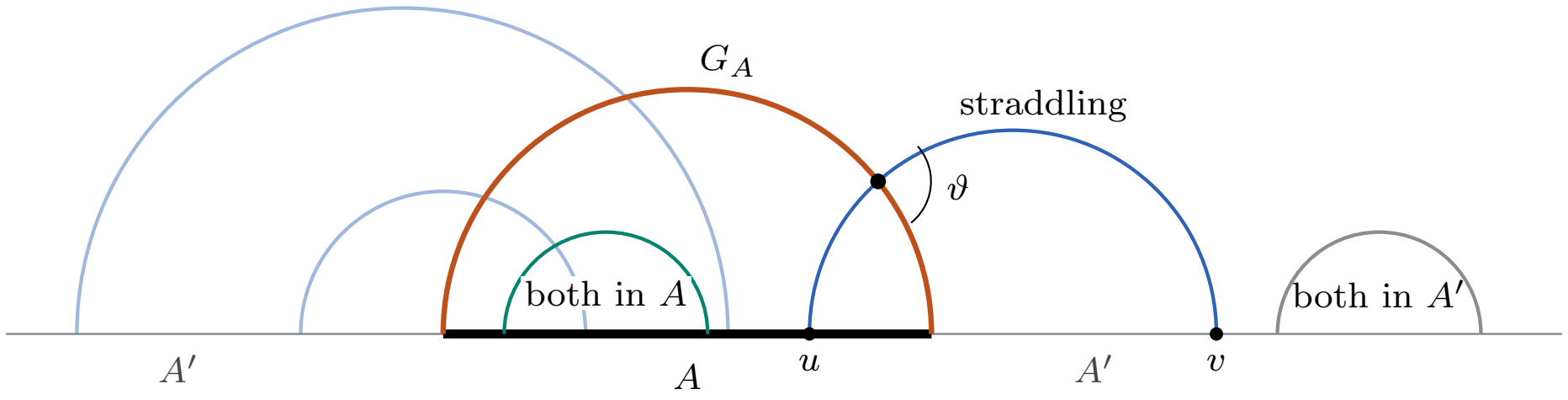

The same density follows from the integral geometry of kinematic space~\cite{Czech:2015qta}. For an equal-time interval $A$ with complement $A'$ on its time slice, Crofton's formula expresses the length of the RT geodesic $G_A$ as the invariant measure $\frac{\dx u\dx v}{(u-v)^2}$ of the pairs of points of the slice whose geodesics cross $G_A$. These are the pairs that straddle an endpoint of $A$, with one point in $A$ and the other in $A'$ (\cref{fig:classes}). With the entropy $S(u,v) = \frac c3\log\frac{\absv{u-v}}{\epsilon}$ of an interval in the vacuum, it reads
\begin{equation}
	S_{\rm EE}(A) \simeq \frac12\int_A\dx u\int_{A'}\dx v\;\partial_u\partial_v S(u,v)\,,\label{eq:crofton}
\end{equation}
to leading order in $\epsilon$, with $A'$ cut off at the distance $\epsilon$ from $A$. A geodesic that crosses $G_A$ at proper position $s$ and angle $\vartheta$ has the measure $\frac12\sin\vartheta\dx s\dx\vartheta$, so with $\dx s = \absv{\dx y}$ the formula assigns to each unit of corner rapidity the entropy $\frac12\cdot\frac c3\cdot\frac12\int_0^\pi\sin\vartheta\dx\vartheta = \frac c6$, the density found above. \Cref{eq:crofton} uses only the form of $S(u,v)$.

\subsection{Timelike pairs and complex rapidity}\label{subsec:complexrapidity}
For a timelike pair the RT geodesic is replaced by a complex geodesic, whose real and imaginary sections are listed in \cref{subsec:images} with the sectors that reach them. For the pair at equal position, $u_{1,2} = (t_c\mp R, x)$, the corner rapidity parametrizes all of them. With \cref{eq:definingrapidity} the equal-position gauge \cref{eq:equalposgaugeAdS} becomes
\begin{equation}
	X=x,\qquad T-t_c=R\coth y,\qquad z=R\operatorname{csch}y\,.\label{eq:TEErapidity}
\end{equation}
For $k_{1\,+}k_{2\,-}>0$ the rapidity is real and \cref{eq:TEErapidity} traces the real branches, again with $\dx s=\absv{\dx y}$. For $k_{1\,+}k_{2\,-}<0$ the corner momentum $K_Q$ is spacelike and \cref{eq:imaginaryY} gives 
\begin{equation}
	y=a \pm \frac{i\pi}{2}\,,
\end{equation}
with real $a$. \Cref{eq:TEErapidity} then becomes
\begin{equation}
	X=x,\qquad T-t_c=R\tanh a,\qquad z=\mp iR\operatorname{sech}a\,,\label{eq:connector}
\end{equation}
the section at imaginary depth that joins $u_1$ and $u_2$. The real branches lie at $\Im y=0$ and the joining section at $\Im y=\pm\frac\pi 2$. In the same way the equal-time gauge with $k_{1\,+}k_{2\,-}<0$ gives $X-x_c=R\coth a$ and $z=\mp iR\operatorname{csch}a$, the continuation of the RT geodesic outside the interval.

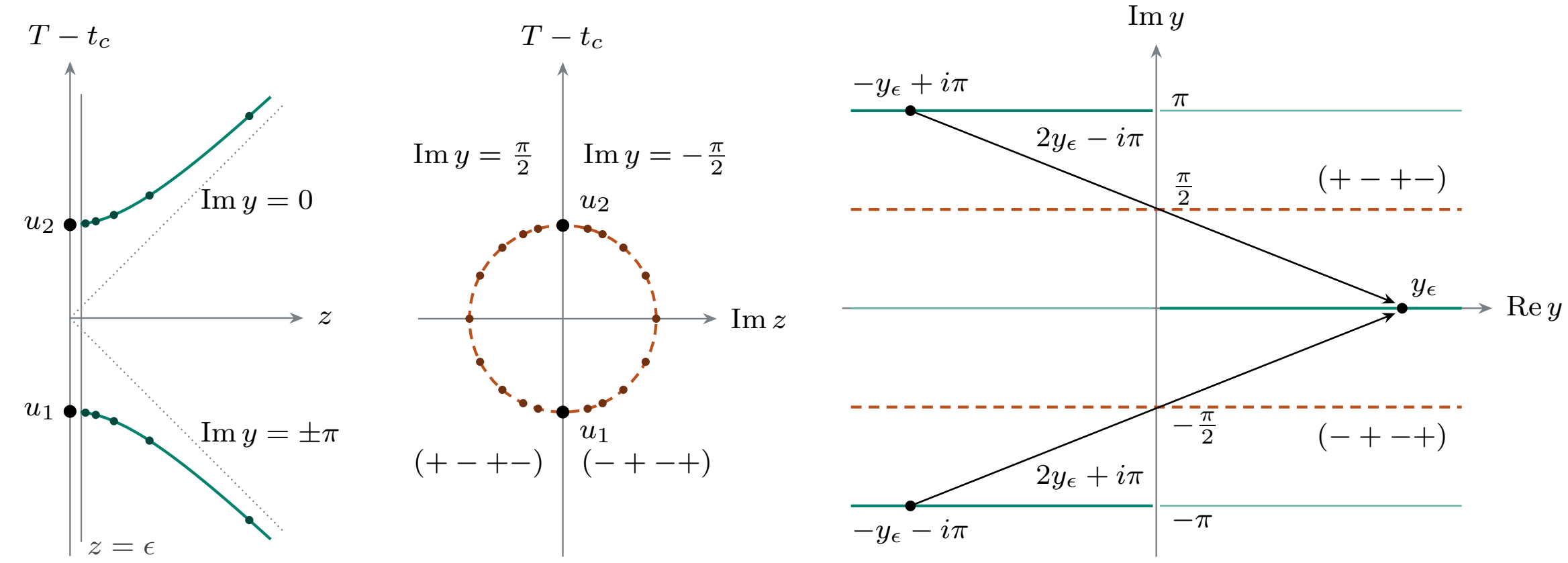
\begin{figure}[htbp]
	\centering
	\begin{minipage}[b]{.23\textwidth}\centering
		\begin{tikzpicture}[scale=0.92]
			\draw[figaxis] (0,0)--(2.5,0) node[right,figlab]{$z$};
			\draw[figaxis] (0,-2.55)--(0,2.75) node[above,figlab]{$T-t_c$};
			\draw[figaux,densely dotted] (0,0)--(2.3,2.3) (0,0)--(2.3,-2.3);
			\draw[figaux] (0.12,-2.4)--(0.12,2.4);
			\node[figlabg,anchor=north west,inner sep=1pt] at (0.14,-2.35) {$z=\epsilon$};
			\draw[thick,figT] plot[domain=0.45:2.9,samples=60] ({1/sinh(\x)},{cosh(\x)/sinh(\x)});
			\draw[thick,figT] plot[domain=0.45:2.9,samples=60] ({1/sinh(\x)},{-cosh(\x)/sinh(\x)});
			\foreach \y in {0.5,1,1.5,2,2.5}{
				\fill[figT!55!black] ({1/sinh(\y)},{cosh(\y)/sinh(\y)}) circle (1.25pt);
				\fill[figT!55!black] ({1/sinh(\y)},{-cosh(\y)/sinh(\y)}) circle (1.25pt);
			}
			\node[figpt] at (0,1) {};  \node[figlab,left] at (0,1) {$u_2$};
			\node[figpt] at (0,-1) {}; \node[figlab,left] at (0,-1) {$u_1$};
			\node[figlab,anchor=west] at (1.25,1.25) {$\Im y=0$};
			\node[figlab,anchor=west] at (1.25,-1.25) {$\Im y=\pm\pi$};
		\end{tikzpicture}
		\figpanel{a}{real branches}
	\end{minipage}\hfill
	\begin{minipage}[b]{.27\textwidth}\centering
		\begin{tikzpicture}[scale=0.92]
			\draw[figaxis] (-1.55,0)--(1.65,0) node[right,figlab]{$\Im z$};
			\draw[figaxis] (0,-2.55)--(0,2.75) node[above,figlab]{$T-t_c$};
			\draw[thick,figO,figimag] (0,0) circle (1);
			\foreach \a in {-2,-1.5,-1,-0.5,0,0.5,1,1.5,2}{
				\fill[figO!60!black] ({1/cosh(\a)},{tanh(\a)}) circle (1.25pt);
				\fill[figO!60!black] ({-1/cosh(\a)},{tanh(\a)}) circle (1.25pt);
			}
			\node[figpt] at (0,1) {};  \node[figlab,anchor=south west] at (0.03,1.0) {$u_2$};
			\node[figpt] at (0,-1) {}; \node[figlab,anchor=north west] at (0.03,-1.0) {$u_1$};
			\node[figlab] at (1.0,1.72) {$\Im y=-\frac\pi2$};
			\node[figlab] at (-0.95,1.72) {$\Im y=\frac\pi2$};
			\node[figlab,anchor=north] at (0.9,-1.25) {$(-+-+)$};
			\node[figlab,anchor=north] at (-0.9,-1.25) {$(+-+-)$};
		\end{tikzpicture}
		\figpanel{b}{imaginary depth}
	\end{minipage}\hfill
	\begin{minipage}[b]{.47\textwidth}\centering
		\begin{tikzpicture}[x=0.86cm,y=0.62cm]
			\draw[figaxis] (-3.6,0)--(3.85,0) node[right,figlab]{$\Re y$};
			\draw[figaxis] (0,-3.95)--(0,4.2) node[above,figlab]{$\Im y$};
			\draw[thick,figT] (0.04,0)--(3.5,0);
			\draw[figT!60,line width=.5pt] (-3.5,0)--(-0.04,0);
			\foreach \s in {1,-1}{
				\draw[thick,figT] (-3.5,{\s*3.1416})--(-0.04,{\s*3.1416});
				\draw[figT!60,line width=.5pt] (0.04,{\s*3.1416})--(3.5,{\s*3.1416});
				\draw[thick,figO,figimag] (-3.5,{\s*1.5708})--(3.5,{\s*1.5708});
			}
			\draw[figflow,line width=.5pt] (-2.817,3.1416)--(2.74,0.08);
			\draw[figflow,line width=.5pt] (-2.817,-3.1416)--(2.74,-0.08);
			\fill (2.817,0) circle (1.5pt); \node[figlab,anchor=south west,inner sep=1.2pt] at (2.86,0.1) {$y_\epsilon$};
			\fill (-2.817,3.1416) circle (1.5pt) node[figlab,above] {$-y_\epsilon+i\pi$};
			\fill (-2.817,-3.1416) circle (1.5pt) node[figlab,below] {$-y_\epsilon-i\pi$};
			\foreach \v/\l/\a in {3.1416/\pi/south west,1.5708/{\frac\pi2}/south west,
				-1.5708/{-\frac\pi2}/north west,-3.1416/{-\pi}/north west}{
				\node[figlab,inner sep=1.1pt,anchor=\a] at (0.12,\v) {$\l$};
			}
			\node[figlab,anchor=south west,inner sep=1pt] at (-1.43,2.42) {$2y_\epsilon-i\pi$};
			\node[figlab,anchor=north west,inner sep=1pt] at (-1.43,-2.42) {$2y_\epsilon+i\pi$};
			\node[figlab,anchor=south east] at (3.5,1.6) {$(+-+-)$};
			\node[figlab,anchor=north east] at (3.5,-1.6) {$(-+-+)$};
		\end{tikzpicture}
		\figpanel{c}{the plane of the rapidity}
	\end{minipage}
	\caption{The real branches and the imaginary-depth sections of the complex geodesic of a pair at equal position, parametrized by the complex rapidity $y$ of \cref{eq:TEErapidity}, for $R=1$. (a) The real branches at positive depth, in the plane of the pair. The branch from $u_2$ has real $y$, and the branch from $u_1$ has imaginary part $\pm\pi$. The dots are at equal steps of proper length, and the thin line is the cutoff. (b) The two sections with imaginary depth, \cref{eq:connector}, with their sign sectors; the right half has $\Im z>0$. (c) The same pieces in the plane of $y$, namely the real branches at positive depth (thick teal; the thin halves have negative depth) and the sections of (b) (dashed). The arrows give the length \cref{eq:TEELength} as the difference of the rapidities of the two ends at the cutoff, with $y_\epsilon = \operatorname{arcsinh}\frac R\epsilon$.}
	\label{fig:tee}
\end{figure}

The joining section carries the timelike entanglement entropy. Off shell the covariant map reaches it in the sectors $(+-+-)$ and $(-+-+)$ of \cref{eq:mapRimagesequalposition}. There both corner momenta are spacelike, $\bar y$ is real and $y=\bar y\pm \frac{i\pi}{2}$, with the upper sign in $(+-+-)$. \Cref{eq:generalpair} with $R_0=\mp iR$ is then \cref{eq:connector} with $a=\bar y$, which continues that parametrization to timelike pairs. Along the joining section $\dx s=\absv{\dx\bar y}$. The length \cref{eq:TEELength} is regulated at $z = +\epsilon$, which lies on the real branches, where $\bar y$ is complex. For $\Im z > 0$ the two ends are at 
\begin{equation}
	\bar y = \pm \bar y_c,\qquad \bar y_c = \operatorname{arcsinh}\frac{R}{\epsilon} + \frac{i\pi}{2}\,,
\end{equation}
and for $\Im z < 0$ at the complex conjugates, so that \cref{eq:TEELength} is $\mathcal L = 2\bar y_c$ or $2\bar y_c^*$, respectively. The $i\pi$ of the timelike entanglement entropy is therefore the imaginary part $\frac{i\pi}{2}$ of the mean corner rapidity, counted once at each end. The real branches, the joining sections and their ends are drawn in \cref{fig:tee}.

\subsection{Operator ordering and the sign of $i\pi$}\label{subsec:signipi}
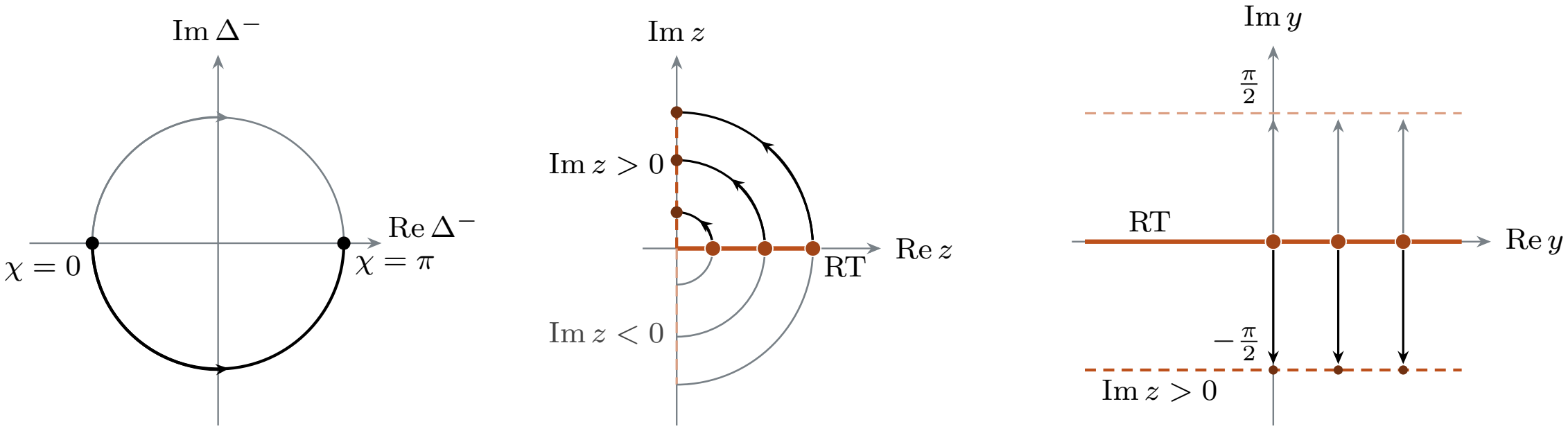
\begin{figure}[htbp]
	\centering
	\begin{minipage}[b]{.3\textwidth}\centering
		\begin{tikzpicture}[scale=0.6]
			\draw[figaxis] (-3.0,0)--(2.6,0) node[anchor=south west,figlab,inner sep=1.5pt]{$\Re\Delta^-$};
			\draw[figaxis] (0,-2.9)--(0,3.0) node[above,figlab]{$\Im\Delta^-$};
			\draw[figaux,line width=.5pt] (-2,0) arc (180:0:2);
			\draw[figaux,line width=.5pt,figflow] (-2,0) arc (180:85:2);
			\draw[thick] (-2,0) arc (180:360:2);
			\draw[thick,figflow] (-2,0) arc (180:275:2);
			\node[figpt] at (-2,0) {}; \node[figpt] at (2,0) {};
			\node[figlab,anchor=north east,inner sep=2pt] at (-2.05,-0.08) {$\chi=0$};
			\node[figlab,anchor=north west,inner sep=2pt] at (2.05,-0.08) {$\chi=\pi$};
		\end{tikzpicture}
		\figpanel{a}{the minus separation}
	\end{minipage}\hfill
	\begin{minipage}[b]{.3\textwidth}\centering
		\begin{tikzpicture}[scale=1.3]
			\draw[figaxis] (-0.25,0)--(1.5,0) node[right,figlab]{$\Re z$};
			\draw[figaxis] (0,-1.3)--(0,1.42) node[above,figlab]{$\Im z$};
			\draw[very thick,figO] (0,0)--(1,0);
			\draw[thick,figO,figimag] (0,0)--(0,1);
			\draw[figO!55,line width=.6pt,figimag] (0,0)--(0,-1);
			\foreach \r in {1,0.6481,0.2658}{
				\draw[figaux,line width=.5pt] (\r,0) arc (0:-90:\r);
				\draw[line width=.6pt] (\r,0) arc (0:90:\r);
				\draw[line width=.6pt,figflow] (\r,0) arc (0:52:\r);
				\node[figsample] at (\r,0) {};
				\fill[figO!60!black] (0,\r) circle (1.25pt);
			}
			\node[figlab,anchor=north west,inner sep=2pt] at (1.02,0) {RT};
			\node[figlab,anchor=east,inner sep=2pt] at (-0.03,0.62) {$\Im z>0$};
			\node[figlabg,anchor=east,inner sep=2pt] at (-0.03,-0.62) {$\Im z<0$};
		\end{tikzpicture}
		\figpanel{b}{the depth}
	\end{minipage}\hfill
	\begin{minipage}[b]{.37\textwidth}\centering
		\begin{tikzpicture}[x=0.62cm,y=0.78cm]
			\draw[figaxis] (-3.1,0)--(3.35,0) node[right,figlab]{$\Re y$};
			\draw[figaxis] (0,-2.25)--(0,2.4) node[above,figlab]{$\Im y$};
			\draw[very thick,figO] (-2.9,0)--(2.9,0);
			\draw[thick,figO,figimag] (-2.9,-1.5708)--(2.9,-1.5708);
			\draw[figO!55,line width=.6pt,figimag] (-2.9,1.5708)--(2.9,1.5708);
			\foreach \y in {0,1,2}{
				\draw[figaux,line width=.5pt,figflow] (\y,0)--(\y,1.5);
				\draw[line width=.6pt,figflow] (\y,0)--(\y,-1.5);
				\node[figsample] at (\y,0) {};
				\fill[figO!60!black] (\y,-1.5708) circle (1.25pt);
			}
			\node[figlab,anchor=east,inner sep=2pt] at (-0.05,-1.25) {$-\frac\pi2$};
			\node[figlab,anchor=east,inner sep=2pt] at (-0.05,1.9) {$\frac\pi2$};
			\node[figlab,anchor=south,inner sep=2.5pt] at (-1.9,0) {RT};
			\node[figlab,anchor=north,inner sep=2.5pt] at (-1.75,-1.5708) {$\Im z>0$};
		\end{tikzpicture}
		\figpanel{c}{the rapidity}
	\end{minipage}
	\caption{The continuation \cref{eq:rotation} from an equal-time pair to a pair at equal position, at fixed weights and fixed ratio $k_{1\,-}/k_{2\,-}$. (a) The minus separation $\Delta^-=-2Re^{i\chi}$ runs through the lower half plane (black) and ends on a pair at equal position with $u_2$ the later point. This is the prescription that gives $\langle O(u_2)O(u_1)\rangle$, and the grey path is the opposite one. (b) The depth turns by a quarter of a circle, $z(\chi)=e^{i\chi/2}z(0)$. A point of the RT geodesic, on the real axis, ends on the joining section \cref{eq:connector} with $\Im z>0$. The three arcs are for $\bar y=0$, $1$ and $2$, and the grey arcs are for the opposite prescription. (c) The rapidity moves down by $\frac\pi2$ at fixed real part $\bar y$, from the line of the RT geodesic to the line of the joining section with $\Im z>0$, as in \cref{fig:tee}(c).}
	\label{fig:signipi}
\end{figure}

In \cref{eq:TEEFull} the sign of the imaginary part follows the sign sector of the momenta, read with principal roots. In the CFT the sign is fixed by the ordering of the two operators, and the map reproduces this. Start from an equal-time scalar configuration in the physical sector, with positive roots and $\alpha\beta=\gamma\delta$, and rotate the minus separation as $\Delta^-=-2Re^{i\chi}$ with $\chi$ from $0$ to $\pi$, at fixed weights and fixed ratio $\frac{k_{1\,-}}{k_{2\,-}}$. The scalar condition then forces $(\gamma,\delta)\to e^{-i\frac\chi2}(\gamma,\delta)$, and the covariant map \cref{eq:mapR} gives
\begin{equation}
	\begin{gathered}
		z(\chi)=e^{i\frac\chi2}z(0),\qquad y(\chi)=y(0)-\frac{i\chi}{2}\,,\\
		x^+(\chi)=x^+(0),\qquad x^-(\chi)-u^-_c=e^{i\chi}\pts*{x^-(0)-u^-_c}\,,
	\end{gathered}\label{eq:rotation}
\end{equation}
where $u^-_c$ is the midpoint of $u^-_1$ and $u^-_2$, while $\bar y$ stays fixed, as in \cref{fig:signipi}. Along the path $\Im\Delta^-<0$. This is the prescription in which the time of the later point is continued as $t\to t(1-i0)$ relative to the earlier one, which for $u_2$ later gives the Wightman function $\langle O(u_2)O(u_1)\rangle$. At $\chi=\pi$ the pair is at equal position with $u_2$ later, and the image lies on the joining section with $\Im z>0$. Its entropy is \cref{eq:TEEFull} with the upper sign, which is the timelike entanglement entropy of \cite{Doi:2022iyj,Doi:2023zaf}. The opposite prescription gives the complex conjugate. The joining section \cref{eq:connector} with $\Im z > 0$ is the branch of the complex geodesic of \cite{Heller:2024whi} with imaginary part $+\frac{i\pi c}{6}$. The time-ordered twist correlator of \cite{Bernamonti:2026pxo}, in which the later time is continued as $t \to t- i0$, selects the same branch without reference to the map. Along the whole path the regulated length is the analytic continuation of \cref{eq:regulatedGeodesicLength} with $d^2=-\Delta^+\Delta^-$, so the bulk length and the CFT two-point function are continued along the same path. 

At $\chi=\pi$ the roots of the minus momenta are $-i\sqrt{\absv{k_{a\,-}}}$, while the principal roots in the same sector give $\Im z<0$. Both choices of roots lie in the same sign sector of the momenta, so the sign of $i\pi$ is carried by the branch of the roots, which the $i\epsilon$ prescription fixes once the ratio $\frac{k_{1\,-}}{k_{2\,-}}$ is held fixed. The continuation of the roots is a choice separate from the path of $\Delta^-$. Rotating only one root, $\gamma \to e^{-i\chi}\gamma$ at fixed $\delta$, also keeps the weights and the scalar condition. At $\chi = \pi$, the momenta are back in the physical sector and $\gamma$ is reversed. The covariant map with $\gamma$ reversed is the primed map $\mathsf M'$ of \cref{app:othersolutions}, and the image ends on the real branches \cref{eq:realTEEimage}. The regulated length \cref{eq:regulatedGeodesicLength} depends only on $\Delta^\pm$, so it acquires the same $+i\pi$ along the path. Another continuation of the roots thus moves the image to another section of the same complex geodesic and leaves the sign unchanged. When $u_1$ is the later point the same prescription rotates $\Delta^+$ with $\Im\Delta^+>0$, together with the plus roots, and the image again ends on the joining section with $\Im z>0$ and $\mathcal L=2\bar y_c$.

The mean of the two corner rapidities fixes the length, and their difference records which point is later,
\begin{equation}
	y-y_P=\log\frac{t+x}{t-x}-i\pi\sgn(t_2-t_1)\,,\label{eq:twist}
\end{equation}
where $(t,x)$ is the position of the later point relative to the earlier one and $t_a$ is the time of $u_a$. For a spacelike pair the difference is the real logarithm of \cref{eq:meanrapidity}. The same two quantities enter the holographic timelike entanglement entropy of a CFT with a gravitational anomaly \cite{Lim:2026qps}. We identify the affine parameter along the complex geodesic of that reference with $\bar y$ on \cref{eq:connector}, and the twist of its parallel-transported normal frame with $y - y_P$. With $c_L$ the central charge of the sector of $u^-$ and $c_R$ that of $u^+$, as in \cite{Lim:2026qps},
\begin{equation}
	S=\frac{c_L+c_R}{12}\,2\bar y_c-\frac{c_L-c_R}{12}\,\pts*{y-y_P}\,.\label{eq:anomalous}
\end{equation}
For a spacelike pair $2\bar y_c$ is, to leading order, the regulated length
\begin{equation}
	\log\frac{-\Delta^+\Delta^-}{\epsilon^2} = 2\log\frac{2R_0}{\epsilon}\,,
\end{equation}
of the geodesic of the pair, by \cref{eq:regulatedGeodesicLength,eq:yhat-frame}, and \cref{eq:anomalous} becomes, to leading order in $\epsilon$, $\frac{c_L}{6}\log\frac{-\Delta^-}{\epsilon}+\frac{c_R}{6}\log\frac{\Delta^+}{\epsilon}$~\cite{Castro:2014tta}. For a timelike pair it gives the imaginary part $\frac{i\pi c_L}{6}$ if $u_2$ is the later point and $\frac{i\pi c_R}{6}$ otherwise, the continuation of the same CFT expression. The twist operators have $h\propto c_R$ and $\bar h\propto c_L$, so their dimension $h+\bar h$ multiplies the mean of the corner rapidities and their spin $p_\theta=h-\bar h$ multiplies the difference. For $c_L=c_R$, as in the vector model, only $\bar y$ enters.

\subsection{The holographic UV cutoff as a cutoff on the corner Lorentz factor}
For an equal-time pair in the physical sector \cref{eq:RTrapidity} and \cref{eq:LorentzGamma} give 
\begin{equation}
	\cosh y=\Gamma_Q=\frac{E_Q}{m_Q}\,,
\end{equation}
and since $y_P=y$ the depth of the bulk point is
\begin{equation}
	z=R\operatorname{sech}y=\frac{R\,m_Q}{E_Q}=\frac{R\,m_P}{E_P}\,.\label{eq:depthLorentz}
\end{equation}
The holographic cutoff $z\geq\epsilon$ is therefore equivalent to each of
\begin{equation}
	\Gamma_Q\leq\frac R\epsilon,\qquad E_Q\leq\frac R\epsilon\,m_Q,\qquad \frac{L}{2\Gamma_Q}\geq\epsilon\,.\label{eq:cutoffs}
\end{equation}
The last form states that half the length of the interval, contracted by the Lorentz factor of the corner momentum, must exceed the cutoff. A pair shorter than $2\epsilon$ has no scalar image above the cutoff. For a boosted pair \cref{eq:generalpair} turns the cutoff into $\cosh\bar y\leq \frac{R_0}{\epsilon}$, a bound on the mean corner rapidity $\bar y$, which is boost invariant. The cutoff is reached at $\absv y=y_c$ with $\cosh y_c=\frac{R}{\epsilon}$, and the regulated length is
\begin{equation}
	\mathcal L=2y_c=2\operatorname{arccosh}\frac R\epsilon,\qquad S_{\rm EE}=\frac c3\operatorname{arccosh}\frac R\epsilon\simeq\frac c3\log\frac L\epsilon\,.\label{eq:arccosh}
\end{equation}

The bound involves the mass of the corner momentum as well as its energy, so on the CFT side $z\geq\epsilon$ is a bound on their ratio. Under $k_{a\,\pm}\to\lambda k_{a\,\pm}$ every bulk position is unchanged, so the depth depends only on ratios of momenta. The overall scale is fixed separately, by the weights through \cref{eq:cornermassesequation}, which fix only the product $m_Pm_Q$. With the convention $m_Q=\frac 1 R$, \cref{eq:depthLorentz} becomes $z=\frac{1}{E_Q}$, the usual UV/IR relation, and the holographic cutoff becomes the energy cutoff $E_Q\leq\frac{1}{\epsilon}$ on the corner momentum.

\subsection{Chiral momentum windows and the corner energy cutoff}
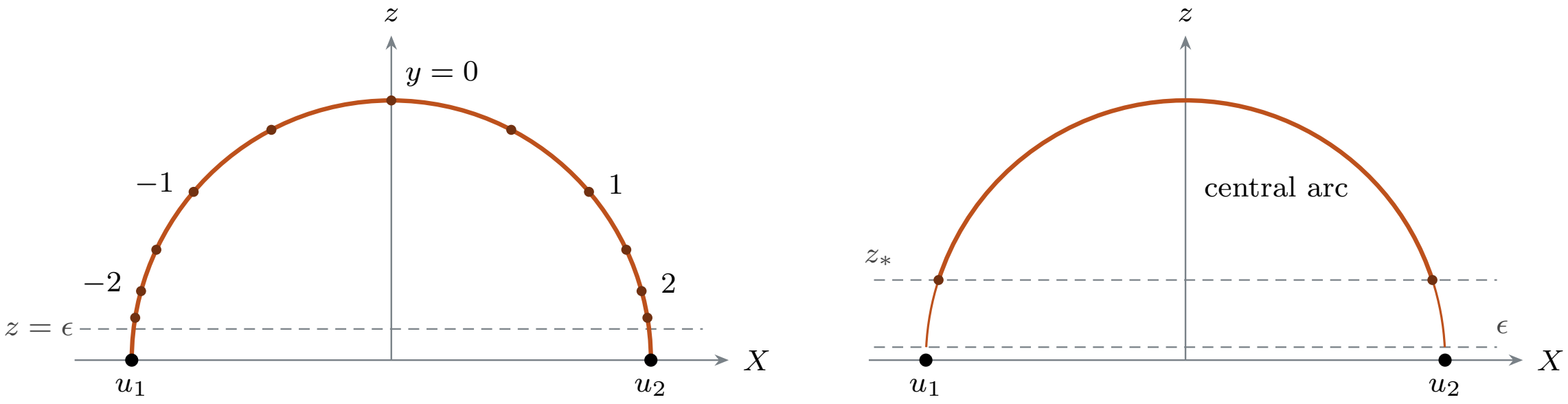
\begin{figure}[htbp]
	\centering
	\begin{minipage}[b]{.49\textwidth}\centering
		\begin{tikzpicture}[scale=2.5]
			\draw[figaxis] (-1.22,0)--(1.3,0) node[right,figlab]{$X$};
			\draw[figaxis] (0,0)--(0,1.25) node[above,figlab]{$z$};
			\draw[figaux,densely dashed] (-1.2,0.12)--(1.2,0.12);
			\node[figlabg,anchor=east,inner sep=1.5pt] at (-1.2,0.12) {$z=\epsilon$};
			\draw[very thick,figO] (1,0) arc (0:180:1);
			\foreach \y in {-2.5,-2,-1.5,-1,-0.5,0,0.5,1,1.5,2,2.5}{
				\fill[figO!60!black] ({tanh(\y)},{1/cosh(\y)}) circle (0.55pt);
			}
			\node[figlab,above right] at (0,1) {$y=0$};
			\node[figlab,right] at ({tanh(1)+0.02},{1/cosh(1)+0.03}) {$1$};
			\node[figlab,right] at ({tanh(2)+0.02},{1/cosh(2)+0.03}) {$2$};
			\node[figlab,left] at ({-tanh(1)-0.02},{1/cosh(1)+0.03}) {$-1$};
			\node[figlab,left] at ({-tanh(2)-0.02},{1/cosh(2)+0.03}) {$-2$};
			\node[figpt] at (-1,0) {}; \node[figlab,below] at (-1,-0.02) {$u_1$};
			\node[figpt] at (1,0) {};  \node[figlab,below] at (1,-0.02) {$u_2$};
		\end{tikzpicture}
		\figpanel{a}{equal steps of the rapidity}
	\end{minipage}\hfill
	\begin{minipage}[b]{.49\textwidth}\centering
		\begin{tikzpicture}[scale=2.5]
			\draw[figaxis] (-1.22,0)--(1.3,0) node[right,figlab]{$X$};
			\draw[figaxis] (0,0)--(0,1.25) node[above,figlab]{$z$};
			\draw[figaux,densely dashed] (-1.2,0.3085)--(1.2,0.3085);
			\node[figlabg,above] at (-1.18,0.3085) {$z_\ast$};
			\draw[figaux,densely dashed] (-1.2,0.05)--(1.2,0.05);
			\node[figlabg,above] at (1.22,0.05) {$\epsilon$};
			\draw[figO,line width=.6pt] (2.866:1) arc (2.866:17.97:1);
			\draw[figO,line width=.6pt] (177.134:1) arc (177.134:162.03:1);
			\draw[very thick,figO] (17.97:1) arc (17.97:162.03:1);
			\fill[figO!60!black] (17.97:1) circle (0.55pt) (162.03:1) circle (0.55pt);
			\node[figlab] at (0.35,0.67) {central arc};
			\node[figpt] at (-1,0) {}; \node[figlab,below] at (-1,-0.02) {$u_1$};
			\node[figpt] at (1,0) {};  \node[figlab,below] at (1,-0.02) {$u_2$};
		\end{tikzpicture}
		\figpanel{b}{a window on each chiral momentum}
	\end{minipage}
	\caption{The RT geodesic of an equal-time pair, $R=1$. (a) The dots are at equal steps $0.5$ of the corner rapidity $y$ of \cref{eq:RTrapidity}. They are equally spaced in proper length, \cref{eq:dsdy}, and accumulate towards the endpoints in the coordinates of the picture. The cutoff $z=\epsilon$ (dashed, here $\epsilon=0.12$) is the bound $\cosh y\le R/\epsilon$ of \cref{eq:cutoffs}. (b) For $\epsilon=0.05$, independent windows on the two chiral momenta of the on-shell map reach only the central arc (thick), down to the depth $z_\ast\simeq\sqrt{L\epsilon}$, with $L=2R$, and not the outer arcs (thin).}
	\label{fig:rapidity}
\end{figure}

A natural CFT counterpart of $z\geq\epsilon$ is a window on each chiral momentum. Independent windows on the two chiral momenta of the on-shell map, 
\begin{equation}
	k_{1\,+},k_{2\,-}\in\sq*{\frac 1L,\frac 1\epsilon}\,,
\end{equation}
reproduce only half of the entanglement entropy. The ratio then obeys
\begin{equation}
	\frac{k_{2\,-}}{k_{1\,+}}\in\sq*{\frac\epsilon L, \frac L\epsilon}\,,
\end{equation}
so $\absv y\leq\frac12\log\frac L\epsilon$, half the range $y_c\simeq\log\frac L\epsilon$ that \cref{eq:cutoffs} requires. Near an endpoint we have $z\simeq Le^{-\absv y}$, so the windows reach only
\begin{equation}
	z_*\simeq\sqrt{L\epsilon}\,,
\end{equation}
and the length covered is $\log \frac L\epsilon$, which gives half of the entanglement entropy. The square root comes from 
\begin{equation}
	z=\frac{2R\sqrt{k_{1\,+}k_{2\,-}}}{(k_{1\,+}+k_{2\,-})}\,,
\end{equation}
by which the depth scales as the inverse square root of the larger momentum. Adding the bilocals of type (R,L), each with its own windows, restores the full coefficient but both families only reach the central arc $z \geq z_\ast$. The sum counts that arc twice instead of covering the two outer arcs, whose total length equals that of the central arc only at leading order in $\frac\epsilon L$. The windows bound each chiral momentum from below by $\frac 1L$, while the full range of rapidity needs much smaller momenta. The energy cutoff $E_Q\leq\frac 1\epsilon$ at fixed $m_Q=\frac 1R$ provides them,
\begin{equation}
	\absv*{K_{Q\,\pm}}=\frac{m_Q}{2}e^{\pm y_Q}\in\sq*{\frac{\epsilon}{4R^2},\frac1\epsilon}\,,
\end{equation}
to leading order in $\frac\epsilon R$. The two ends differ by the factor 
\begin{equation}
	e^{2y_c} \simeq \pts*{\frac{2R}{\epsilon}}^2\,,
\end{equation} 
so this window covers the full rapidity range $2y_c$ and gives the full entanglement entropy. Its lower end $\frac{\epsilon}{4R^2}$ follows from holding the mass fixed, so the window needs no separate infrared cutoff. \Cref{fig:rapidity} shows the steps of the rapidity along the RT geodesic, the cutoff, and the arc reached by independent windows.

\section{Entanglement wedge}
\label{sec:bulkregions}
This section relates bilocals to the bulk regions of a boundary interval. Bilocals supported in the domain of dependence of the interval fill its entanglement wedge, a single bilocal reproduces only the edge of the wedge, and in phase space the set reached from the interval is smaller than the wedge. The rest-plane criterion of \cref{subsec:phasespacewedge} determines which scalar bulk states have a single bilocal representative supported in the diamond. For two intervals the scalar images of the bilocals with one point in the domain of dependence of each interval fill the connected wedge, the entanglement wedge of the connected phase, at every value of the cross ratio (\cref{app:connectedwedge}), although which surface, if any, computes the entropy depends on the theory.

\subsection{Scalar images and the wedge}\label{subsec:imageswedge}
The domain of dependence $D(A)$ of a boundary interval $A$, the causal wedge $\mathcal W_C(A)$ and the entanglement wedge $\mathcal W_E(A)$ are defined in \cref{subsec:geometry}. For one interval in the vacuum the two wedges coincide and are given by \cref{eq:entanglementwedge}. Their common edge is the RT geodesic, which is the scalar image of the equal-time bilocal at the endpoints of $A$. The entanglement wedge is the region whose bulk operators can be reconstructed from the algebra of $A$~\cite{Jafferis:2015del, Dong:2016eik}, and in this sense it is the bulk region that corresponds to $D(A)$.

We now let both endpoints vary in $D(A)$, and take their scalar images in the sector where they are real. Then
\begin{equation}
	\bigcup_{u_1, u_2\in D(A)}\sets*{\text{real scalar images}} = \mathcal W_E(A)\,.\label{eq:fillwedge}
\end{equation}
Here $D(A)$ is the closed diamond, the images are those of the covariant map on the regular part of its scalar slice, taken at positive depth, and $\mathcal W_E(A)$ is the closed set \cref{eq:entanglementwedge} with $z > 0$. The same statement holds for the open diamond and the interior of the wedge. Null separated pairs have no image. On-shell bilocals are not included in the union. An on-shell (L,R) bilocal is defined by the corner $Q$ alone. Its gauge-fixed point lies on the RT geodesic of the pair only in a gauge in which the pair is spacelike. In the equal-position gauge it lies on a real TEE branch and can leave the wedge, as does the ray without a gauge choice.  The argument has two steps. If $u_1, u_2 \in D(A)$, the diamond of the pair lies in $D(A)$ so the scalar image, a point of the geodesic $\Gamma(u_1, u_2)$, lies in $\mathcal W_E(A)$ by entanglement wedge nesting. Conversely, a point $(T, X, z)$ of the entanglement wedge lies on the RT semicircle of the equal-time pair
\begin{equation}
	u_{1,2} = \pts*{T, x_c \mp \sqrt{(X- x_c)^2 + z^2}}\,,
\end{equation}
which is in $D(A)$ by construction, and \cref{eq:RTrapidity} reaches every point of that semicircle. 

\Cref{eq:fillwedge} holds for the covariant map $\mathsf M$ and for the exchanged map $\mathsf M_\sigma$ alike, and the two maps differ only in which pairs give real images. The covariant map gives real scalar images for spacelike pairs and only imaginary ones for timelike pairs, and vice versa for $\mathsf M_\sigma$. In either case, the real image lies on the RT geodesic of a spacelike pair in $D(A)$, namely the pair $u_1, u_2$ itself for the covariant map, and the corners $P, Q$ of the timelike pair for $\mathsf M_\sigma$. Thus \cref{eq:fillwedge} is independent of the exchange $\sigma$. It is a statement about scalar images. The full image of a bilocal in $D(A)$, over all momenta and spins, leaves the wedge. At the level of fields, the analogous statement would be that the bulk field at a point of $\mathcal W_E(A)$ can be written with bilocals in $D(A)$ only. 

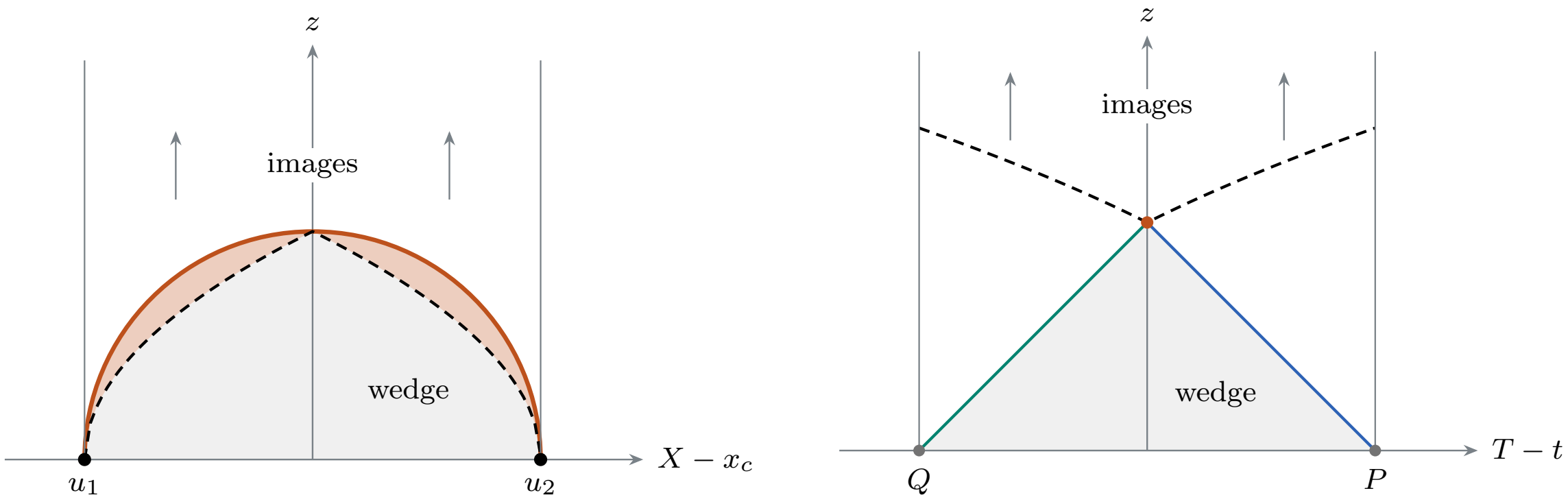
\begin{figure}[htbp]
	\centering
	\begin{minipage}[b]{.49\textwidth}\centering
		\begin{tikzpicture}[scale=2.2]
			\fill[figfloor] (-1,0) arc (180:0:1) -- cycle;
			\fill[figO!28] plot[domain=-1:1,samples=81] ({\x},{sqrt(1-abs(\x))}) -- (1,0) arc (0:180:1) -- cycle;
			\draw[figaxis] (-1.35,0)--(1.45,0) node[right,figlab]{$X-x_c$};
			\draw[figaxis] (0,0)--(0,1.82) node[above,figlab]{$z$};
			\draw[very thick,figO] (1,0) arc (0:180:1);
			\draw[thick,densely dashed] plot[domain=-1:1,samples=81] ({\x},{sqrt(1-abs(\x))});
			\draw[figaux] (-1,0)--(-1,1.75) (1,0)--(1,1.75);
			\foreach \x in {-0.6,0.6}{ \draw[figaxis] (\x,1.14)--(\x,1.44); }
			\node[figlab,fill=white,inner sep=1.2pt] at (0,1.29) {images};
			\node[figlab] at (0.42,0.3) {wedge};
			\node[figpt] at (-1,0) {}; \node[figlab,below] at (-1,-0.02) {$u_1$};
			\node[figpt] at (1,0) {};  \node[figlab,below] at (1,-0.02) {$u_2$};
		\end{tikzpicture}
		\figpanel{a}{the slice $T=t$}
	\end{minipage}\hfill
	\begin{minipage}[b]{.49\textwidth}\centering
		\begin{tikzpicture}[scale=2.2]
			\fill[figfloor] (-1,0)--(0,1)--(1,0)--cycle;
			\draw[figaxis] (-1.35,0)--(1.45,0) node[right,figlab]{$T-t$};
			\draw[figaxis] (0,0)--(0,1.82) node[above,figlab]{$z$};
			\draw[figT,line width=.8pt] (-1,0)--(0,1);
			\draw[figB,line width=.8pt] (0,1)--(1,0);
			\draw[thick,densely dashed] plot[domain=-1:1,samples=81] ({\x},{sqrt(1+abs(\x))});
			\draw[figaux] (-1,0)--(-1,1.75) (1,0)--(1,1.75);
			\foreach \x in {-0.6,0.6}{ \draw[figaxis] (\x,1.36)--(\x,1.66); }
			\node[figlab,fill=white,inner sep=1.2pt] at (0,1.51) {images};
			\node[figlab] at (0.3,0.25) {wedge};
			\node[figdot] at (0,1) {};
			\node[figcorner] at (-1,0) {}; \node[figlab,below] at (-1,-0.02) {$Q$};
			\node[figcorner] at (1,0) {};  \node[figlab,below] at (1,-0.02) {$P$};
		\end{tikzpicture}
		\figpanel{b}{the slice $X=x_c$}
	\end{minipage}
	\caption{The canonical image of a fixed equal-time bilocal, over all spins and positive momenta, compared with the entanglement wedge of its interval (grey), for $R=1$. (a) On the slice $T=t$ the wedge is the half-disk bounded by the RT geodesic (orange). The images lie on or above the dashed curve $z^2=R(R-\absv{X-x_c})$, between the vertical lines, and overlap the wedge only in the thin crescent (shaded orange). (b) On the slice $X=x_c$, drawn with $z$ upwards as in (a), the wedge is the triangle bounded by a generator of the future lightcone of $Q$ (teal) and one of the past lightcone of $P$ (blue). The images lie on or above the dashed curve $z^2=R(R+\absv{T-t})$, again between the vertical lines. The curve meets the wedge only at the point of the RT geodesic (dot).}
	\label{fig:envelope}
\end{figure}

Let the momenta and the spin of a fixed equal-time bilocal vary over the sector in which the covariant map is real.
\begin{itemize}
	\item The scalar image is the RT geodesic (\cref{subsec:images}), which is the edge of the wedge. The on-shell images are null generators of the lightcones of $P$ and $Q$ through it, so they extend beyond the wedge.
	\item For momenta of a common sign, the full image is contained in \begin{equation}
		\sets{u^+_1\leq x^+ \leq u^+_2}\cup\sets{u^-_2\leq x^- \leq u^-_1}\,,
	\end{equation}
	and approaches the boundary on the null lines through $u_1$ and $u_2$. The containment is proved in \cref{app:containment}.
	\item For positive momenta, on the slice $T=t$, the image lies on or above the curve $z^2 = R\pts{R - \absv{X - x_c}}$ and overlaps the wedge only in a thin crescent below the RT geodesic. On the slice $X=x_c$ it lies on or above $z^2 = R\pts{R + \absv{T-t}}$ and meets the wedge only at the RT point. Both bounds are proved in \cref{app:containment}.
\end{itemize}
A fixed bilocal thus reproduces the edge of the wedge and not the wedge itself. The second and third statements concern the canonical position of \cref{eq:bulkconformalgen} at nonzero spin, and the canonical position of a spinning image is not the covariant one, as shown in \cref{app:spinning}. In terms of the equivariant point $X_c$ of \cref{app:equivariant} there is no displacement, \emph{i.e.} for a fixed spacelike pair and momenta of a common sign, $X_c$ lies on the RT geodesic at every spin. The canonical position, however, can leave the wedge. \Cref{fig:envelope} compares the image of a fixed bilocal with the wedge.

The construction is causal rather than extremal. The scalar image $G(P,Q)$ is defined by null separation from the tips of the diamond, which is the definition of the causal information surface. Likewise, the on-shell images are the null rays that leave $Q$ and those arriving at $P$, and these rays generate the boundary of the causal wedge. The boundary of the entanglement wedge is defined differently, by the light sheets that leave the RT surface. For a single interval in the vacuum the two definitions give the same surfaces, because the RT geodesic is the intersection of the two lightcones. So in this case, we cannot determine which wedge the map produces. The compact BTZ black hole distinguishes the two surfaces within the class of maps constructed here. As we show in the companion paper~\cite{PaperII}, for a large interval of compact BTZ the image of the bilocal at its endpoints gives the connected geodesic, the causal information surface, while the RT surface is the geodesic of the complement together with the horizon. The horizon is the image of the bilocal at the fixed points of the identification, and the choice between the two configurations is made by homology and minimization, which are not part of the map. In a locally $\operatorname{AdS}_3$ geometry the two wedges of one interval can differ only through topology, so a local test of this conclusion requires a map that does not rely on $SO(2,2)$ symmetry. For several intervals \cref{eq:fillwedge} does not extend to either wedge, since a bilocal with one point in each interval has its scalar image on a geodesic joining the two intervals. Part of that geodesic lies outside the causal wedge of the union and outside its entanglement wedge in the disconnected phase. For two disjoint intervals $A$ and $B$ on one time slice, the scalar images of bilocals with one point in each of the diamonds $D(A)$ and $D(B)$ fill the connected wedge at every value of the cross ratio of the four endpoints, as shown in \cref{app:connectedwedge}. 

\subsection{The phase space picture}\label{subsec:phasespacewedge}
\Cref{eq:fillwedge} is a statement about positions. By \cref{eq:geomformscalar}, a scalar bilocal with momenta of a common sign and image $(X, V)$ has its two points at the ends of a spacelike geodesic through $X$ orthogonal to $V$. Conversely, for every such geodesic the scalar images of its endpoints sweep it as $\bar y$ varies, while $\varsigma$ and the mass are free. A bulk state $(X, V)$ is therefore the image of a scalar bilocal supported in $D(A)$ if and only if some spacelike geodesic through $X$ orthogonal to $V$ has both endpoints in $D(A)$. These geodesics sweep the totally geodesic surface $\Sigma(X, V)$ through $X$ orthogonal to $V$, which is a copy of the hyperbolic plane $H^2$. It consists of the points simultaneous with $X$ in the rest frame of the particle, whose worldline $X\cos\tau + V\sin\tau$ crosses it orthogonally. 

\begin{figure}[htbp]
	\centering
	\begin{tikzpicture}[scale=1.55]
		\begin{scope}
			\clip (-3.1,0) rectangle (3.5,2.1);
			\begin{scope}
				\clip (-0.5,0) circle (1.7);
				\clip (0.8,0) circle (1.8);
				\fill[figO!16] (-3,0) rectangle (3.4,2.1);
			\end{scope}
			\fill[figT!18] (0.1,0) circle (1.1);
			\draw[figB,line width=.7pt] (-0.5,0) circle (1.7);
			\draw[figT,line width=.7pt] (0.8,0) circle (1.8);
			\draw[thick] (0.1,0) circle (1.1);
		\end{scope}
		\draw[figaux] (-3.1,0) -- (3.5,0);
		\draw[line width=2pt] (-1,0) -- (1.2,0);
		\node[figpt] at (-2.2,0) {}; \node[figlab,below] at (-2.2,-0.03) {$e_2'$};
		\node[figpt] at (-1,0) {};   \node[figlab,below] at (-1,-0.03) {$e_1$};
		\node[figpt] at (1.2,0) {};  \node[figlab,below] at (1.2,-0.03) {$e_2$};
		\node[figpt] at (2.6,0) {};  \node[figlab,below] at (2.6,-0.03) {$e_1'$};
		\node[figdot] at (0.0154,1.62) {}; \node[figlab,above] at (0.0154,1.64) {$c$};
		\node[figlab] at (0.1,-0.25) {$a=\partial\Sigma\cap D(A)$};
		\node[figlab] at (0.1,0.55) {reached};
		\draw[figaux] (0.22,1.40)--(0.80,1.93); \node[figlab,anchor=west] at (0.80,1.97) {not reached};
		\node[figlab,text=figB,anchor=east] at (-1.88,1.25) {$\Sigma\cap N^-(P)$};
		\node[figlab,text=figT,anchor=west] at (2.32,1.25) {$\Sigma\cap N^+(Q)$};
		\node[figlabg] at (3.25,0.15) {$\partial\Sigma$};
	\end{tikzpicture}
	\caption{The criterion \cref{eq:phasecrit}, drawn in the surface $\Sigma(X,V)$ normal to the velocity. $\Sigma$ is a hyperbolic plane, and its boundary $\partial\Sigma$ is the horizontal line. The curve $\partial\Sigma$ enters the diamond $D(A)$ at $e_1$ and leaves it at $e_2$. The past lightcone $N^-(P)$ of the future tip and the future lightcone $N^+(Q)$ of the past tip cut $\Sigma$ along the two large geodesics, the blue one from $e_2'$ to $e_2$ and the teal one from $e_1$ to $e_1'$, which cross at a point $c$ of the RT geodesic of $A$; the part of $\Sigma$ inside the entanglement wedge is the region below both. A bulk state with position $X$ in the teal region, between the arc $a$ and its chord, is the image of a scalar bilocal with both points in $D(A)$. A state with $X$ in the orange region is inside the wedge but is not reached.}
	\label{fig:phasecrit}
\end{figure}
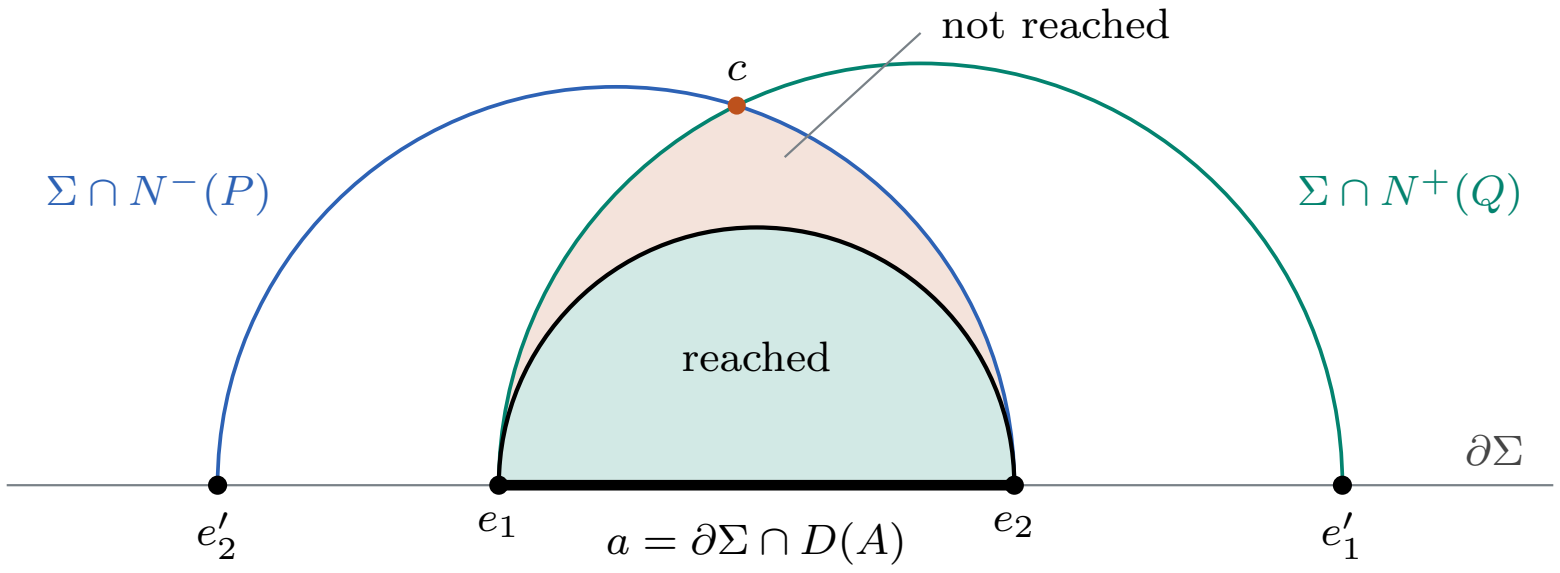

The boundary of $\Sigma$ is a spacelike curve on the boundary of $\operatorname{AdS}_3$. Let 
\begin{equation}
	a \equiv \partial\Sigma\cap D(A)\,,
\end{equation}
be an interval of that curve and call the geodesic of $\Sigma$ joining the endpoints of $a$ the \textit{chord} of $a$. The chord divides $\Sigma$ into two parts. If $X$ is in the part between $a$ and the chord, there are geodesics through $X$ with both ends in $a$. If $X$ is beyond the chord, a geodesic through $X$ with both ends in $a$ would have to cross the chord twice, which two geodesics of $H^2$ cannot do. Hence 
\begin{equation}
	(X, V)\;\text{is reached from } D(A) \Longleftrightarrow X\;\text{lies between }a\;\text{and its chord in }\Sigma(X, V)\,.\label{eq:phasecrit}
\end{equation}
We denote by $\Omega_A$ the set of bulk states $(X, V)$ which satisfy \cref{eq:phasecrit}. It is the set of images of the scalar bilocals supported in $D(A)$. Equivalently, by \cref{eq:geomformscalar}, the bilocal at the two endpoints of a spacelike interval creates particles on the RT geodesic of that interval that move orthogonally to it, and $\Omega_A$ is the union of these sets of states over the intervals with both endpoints in $D(A)$. A particle deep in the wedge that moves fast along the interval lies only on geodesics of intervals that extend beyond $D(A)$. Since $D(a) \subset D(A)$, the states of $\Omega_A$ with rest plane $\Sigma$ have their positions inside $\mathcal W_E(A)$, but in general these positions do not fill $\Sigma\cap\mathcal W_E(A)$. The surface $\Sigma$ meets the past lightcone of $P$ and the future lightcone of $Q$ along the two geodesics of $\Sigma$. When the endpoints of $a$ lie on different cones, these two geodesics cross at a point of the RT geodesic of $A$, and the part of $\Sigma\cap\mathcal W_E(A)$ beyond the chord of $a$ is not reached (\cref{fig:phasecrit}). 

A simple example shows how much smaller the reached set is than the intersection \mbox{$\Sigma\cap\mathcal W_E(A)$}. Consider $A$ to be the interval $\absv{x}\leq R$ at $t=0$. Take a particle on the axis of the wedge at $T=X=0$ and $z_0< R$, that moves along the interval with rapidity $\eta$. Suppose that at first, the particle is at rest ($\eta = 0$). Its velocity is normal to the time slice $T=0$, and so $\Sigma$ is the slice $T=0$. Then $a$ is the interval $A$ itself, the chord is the RT geodesic of $A$ and the particle is below it because $z_0 < R$. Now for a moving particle we can simply boost to a frame in which it is at rest with coordinates $T' = T\cosh\eta - X\sinh\eta$ and $X'= X\cosh\eta - T\sinh\eta$ and $z$ stays the same. This boost is an isometry of the bulk and the particle stays on the axis $X' = 0$ at $z=z_0$. In the primed coordinates, the same argument applies and thus $\Sigma$ is the slice $T'=0$ or in original coordinates the plane $T = X\tanh \eta$. The boundary of $\Sigma$ is the line $T'=0$ through the centre of the diamond and the part of this line inside $D(A)$ is shorter than $A$, \emph{i.e.} the interval  $\absv{X'} \leq Re^{-\absv \eta}$. The chord of $a$ is therefore the semicircle of radius $Re^{-\absv \eta}$ in the slice $T'=0$ and the particle is below it when $z_0\leq Re^{-\absv \eta}$. Hence,
\begin{equation}
	(X, V)\;\text{is the image of a scalar bilocal supported in }D(A)\Longleftrightarrow \absv\eta \leq\log\frac{R}{z_0}\,.\label{eq:velocitybound}
\end{equation}
At $z_0 = \frac{R}{2}$, we have $\absv\eta \leq \log 2$. As $\frac{z_0}{R}\to 0$, the allowed range of $\eta$ grows without bound and as $z_0\to R$ only $\eta = 0$ remains. In terms of the velocity $v = \tanh \eta$ along the interval the condition is
\begin{equation}
	\absv v \leq \frac{R^2 - z_0^2}{R^2 + z^2_0}\,,
\end{equation}
so at half the depth of the wedge, $z_0 = \frac{R}{2}$, the particle is reached only if $\absv v \leq \frac35$. The bound concerns only the velocity along the interval. The velocity in the radial direction is not restricted for $z_0 < R$. The point $X$ is the top of the geodesic of the equal-time pair $(0,\mp z_0)$, which lies in $A$, and by \cref{eq:geomformscalar} the momenta of this pair can be chosen so that $V$ is any timelike direction in the plane of $T$ and $z$. A point of the RT geodesic itself is reached only with a velocity normal to the geodesic, and the boosts in the normal plane, which form the modular flow of $A$, are unrestricted.

\begin{figure}[htbp]
	\centering
	\begin{tikzpicture}[scale=1.9]
		\begin{scope}
			\draw[figaux] (0,0) circle (1);
			\draw[thick,figT] (366.133:1) arc (456.133:498.526:2.5786);
			\draw[thick,figB] (439.158:1) arc (529.158:565.500:3.0468);
			\fill (6.133:1) circle (1.1pt); \node[figlab] at (6.133:1.14) {$1$};
			\fill (228.526:1) circle (1.1pt); \node[figlab] at (228.526:1.14) {$1'$};
			\fill (79.158:1) circle (1.1pt); \node[figlab] at (79.158:1.14) {$2$};
			\fill (295.500:1) circle (1.1pt); \node[figlab] at (295.500:1.14) {$2'$};
			\fill (0.1800,-0.1200) circle (1.3pt); \node[figlab,above left] at (0.1800,-0.1200) {$X$};
			\node at (0,-1.5) {\figpaneltext{a}{interlaced ends}};
		\end{scope}
		\begin{scope}[shift={(2.75,0)}]
			\draw[figaux] (0,0) circle (1);
			\draw[line width=2pt] (210:1) arc (210:330:1);
			\draw[line width=2pt,black!45] (30:1) arc (30:150:1);
			\draw[black,densely dotted,line width=.7pt] (330.000:1) arc (420.000:480.000:1.7321);
			\draw[black!55,densely dotted,line width=.7pt] (150.000:1) arc (240.000:300.000:1.7321);
			\node[figlab] at (270:1.16) {$a$};
			\node[figlab] at (90:1.16) {$a'$};
			\draw[figT,line width=.7pt] (299.353:1) arc (389.353:516.816:0.4935);
			\draw[figT,line width=.7pt] (304.699:1) arc (394.699:522.083:0.4944);
			\draw[figT,line width=.7pt] (311.288:1) arc (401.288:526.525:0.5179);
			\draw[figT,line width=.7pt] (319.754:1) arc (409.754:530.389:0.5700);
			\draw[figT,line width=.7pt] (287.471:1) arc (377.471:490.925:0.6562);
			\draw[figT,line width=.7pt] (290.954:1) arc (380.954:502.057:0.5646);
			\draw[figT,line width=.7pt] (294.856:1) arc (384.856:510.344:0.5152);
			\draw[black!45,line width=.6pt,dashed] (275.637:1) arc (365.637:367.561:59.5756);
			\fill (0.0600,-0.6200) circle (1.5pt);
			\node at (0,-1.5) {\figpaneltext{b}{a state in $\Omega_A$}};
		\end{scope}
		\begin{scope}[shift={(5.5,0)}]
			\draw[figaux] (0,0) circle (1);
			\draw[line width=2pt] (210:1) arc (210:330:1);
			\draw[line width=2pt,black!45] (30:1) arc (30:150:1);
			\draw[black,densely dotted,line width=.7pt] (330.000:1) arc (420.000:480.000:1.7321);
			\draw[black!55,densely dotted,line width=.7pt] (150.000:1) arc (240.000:300.000:1.7321);
			\node[figlab] at (270:1.16) {$a$};
			\node[figlab] at (90:1.16) {$a'$};
			\draw[black!45,line width=.6pt,dashed] (176.305:1) arc (266.305:273.212:16.5700);
			\draw[black!45,line width=.6pt,dashed] (193.654:1) arc (283.654:286.157:45.7716);
			\draw[black!45,line width=.6pt,dashed] (389.039:1) arc (479.039:481.118:55.1155);
			\draw[figB,line width=.7pt] (401.974:1) arc (491.974:498.487:17.5751);
			\draw[figB,line width=.7pt] (415.076:1) arc (505.076:515.563:10.8961);
			\draw[figB,line width=.7pt] (428.457:1) arc (518.457:532.188:8.3057);
			\draw[figB,line width=.7pt] (442.224:1) arc (532.224:548.255:7.1014);
			\draw[figB,line width=.7pt] (456.471:1) arc (546.471:563.716:6.5946);
			\draw[figB,line width=.7pt] (471.272:1) arc (561.272:578.572:6.5735);
			\draw[figB,line width=.7pt] (486.676:1) arc (576.676:592.868:7.0301);
			\draw[black!45,line width=.6pt,dashed] (502.688:1) arc (592.688:606.675:8.1518);
			\draw[black!45,line width=.6pt,dashed] (519.265:1) arc (609.265:620.089:10.5552);
			\fill (0.0700,0.0300) circle (1.5pt);
			\node at (0,-1.5) {\figpaneltext{c}{between the two chords}};
		\end{scope}
	\end{tikzpicture}
	\caption{The partition of the bulk states with a given surface $\Sigma$, drawn as a disk. In (b) and (c) the thick arcs $a$ and $a'$ are the parts of $\partial\Sigma$ in $D(A)$ and in $D(A')$, the dotted curves are their chords, and the black dot is the point $X$. (a) Two geodesics that cross at a point $X$ have interlaced ends, so that $1$, $2$, $1'$, $2'$ alternate around the boundary. (b) A point $X$ between $a$ and its chord lies on geodesics with both ends in $a$ (teal), and on none with both ends in $a'$, so the state is in $\Omega_A$. The dashed geodesic through $X$ has an end outside $a$. (c) A point $X$ between the two chords lies on no geodesic with both ends in one arc. Every geodesic through it has one end in $a$ and one in $a'$ (blue), or an end outside both (dashed).}
	\label{fig:interlace}
\end{figure}
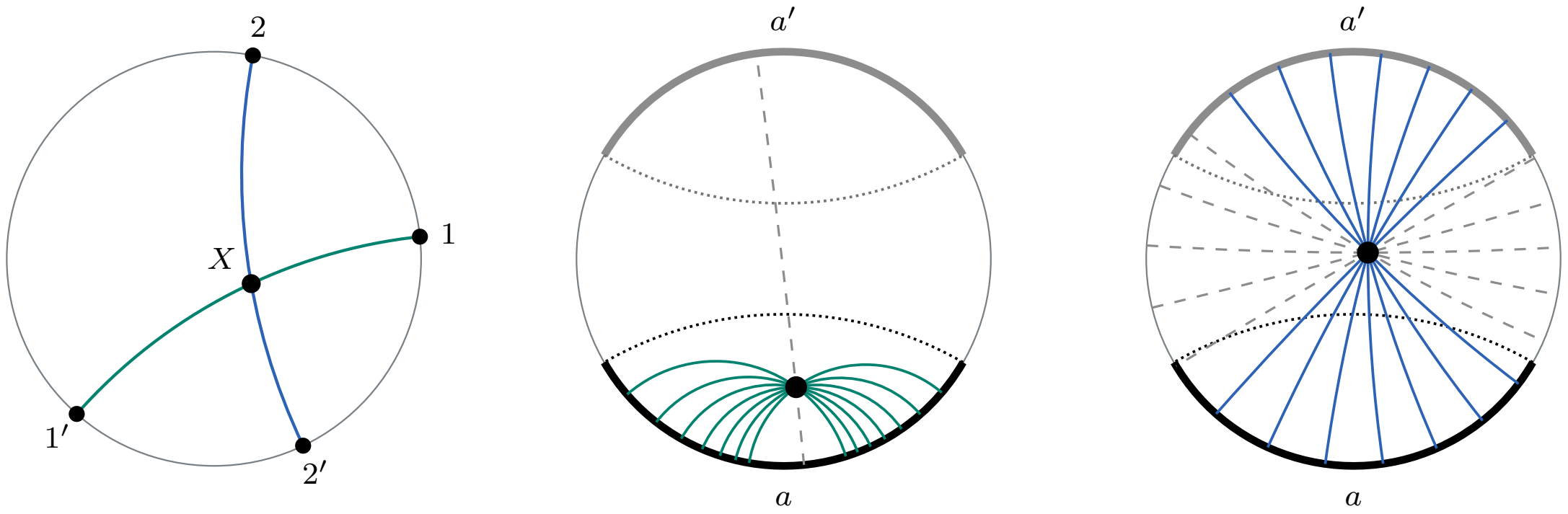

\Cref{eq:fillwedge} says that every point of the wedge is the position of some image of a bilocal supported in $D(A)$. It does not say that every state at that point is such an image. By \cref{eq:velocitybound}, a state in the wedge whose velocity along the interval is large enough is the image only of bilocals that are not supported in $D(A)$. However, what \emph{does hold} is a partition of the scalar bulk states, shown in \cref{fig:interlace}. Let $A'$ be the complement of $A$ on its time slice, let $a' = \partial\Sigma\cap D(A')$, and let $\Omega_{A'}$ be the set of states reached from $D(A')$. Two geodesics of $H^2$ that cross have interlaced endpoints, while $a$ and $a'$ are arcs of $\partial\Sigma$ that share at most their endpoints. A state reached from both diamonds is therefore reached by a single geodesic with its ends at the endpoints of $A$, so it lies on the RT geodesic of $A$ with $V$ orthogonal to it and is an image of the bilocal at those endpoints. Apart from these states, which belong to both sets if the diamonds are closed and to neither if they are open, a scalar bulk state is of exactly one of three kinds. It is in $\Omega_A$ or in $\Omega_{A'}$ or in neither of the two and then every bilocal with this image has one point in $D(A)$ and the other in $D(A')$, or a point outside both diamonds. The positions of the states of $\Omega_{A'}$ are in the wedge of $A'$, so a state whose position is inside $\mathcal W_E(A)$ is either of the first kind or the third. 

Consider a state of the third kind whose position is inside $\mathcal W_E(A)$. No single bilocal supported in $D(A)$ has it as its image. Spin does not help, because a bilocal with spin has an image with $p_\theta \neq 0$, which is a different state of the bulk field. A product of bilocals does not help either, because it is a state of several particles. In summary, coverage of positions, coverage of phase space and the reconstruction of the bulk field by operators of $D(A)$ are three different statements, and only the first is established for every point of the wedge.

We give two comments on what is meant by \emph{reached}. First, the statement refers to wave packets, \emph{i.e.} a bulk state outside $\Omega_A$ is not the image of a wave packet of the bilocal field concentrated near two points of $D(A)$ with definite momenta. It does not say that the state is \emph{orthogonal} to the states created from $D(A)$. The Reeh--Schlieder property gives the density of the states created from the vacuum by the local algebra, with no bound on the norm of the approximating combinations. Second, for the same reason \cref{eq:phasecrit} is not in conflict with the reconstruction of the entanglement wedge~\cite{Jafferis:2015del, Dong:2016eik}, which concerns the algebra of $A$ and not single bilocals.

\section{de Sitter}
\label{sec:dS}
On a Euclidean boundary the maps go to $\operatorname{dS}_3$, with the $\operatorname{CFT}_2$ living on $\mathcal I^+$~\cite{Strominger:2001pn}. The construction is that of \cref{sec:bilocalmaps} with another group. The global conformal group of the Euclidean plane is $SO(1,3)\simeq SL(2,\mathbb C)$, which is also the isometry group of $\operatorname{dS}_3$, and the maps follow from matching the generators of the two, with no analytic continuation from $\operatorname{AdS}_3$. On real data the matching has a family of real solutions with a spacelike bulk momentum, related by the flow of a function of the weights, and for two of them, up to a half turn of the flow, the scalar image of a fixed pair lies on a geodesic. Two points $w_1, w_2$ of $\mathcal I^+$ define a static patch, and the two maps send the bilocal to the two geodesics associated with it, the bifurcation circle of its horizon for the horizon map and the worldlines of its observers for the observer map. In both cases the scalar image of a fixed pair lies on one complex geodesic, which is $\Gamma(P, Q)$, anchored at the complexified corners, for the horizon map, and $\Gamma(w_1, w_2)$ for the observer map. The same two maps also follow from $\mathsf M_\sigma$ and $\mathsf M'$ by analytic continuation, which explains their geometry. The entropy to which the lengths of these geodesics are compared is the pseudo entropy, the counterpart of the entanglement entropy for a transition matrix between two states, which is complex in general and which replaces the holographic entanglement entropy in $\operatorname{dS}_3$~\cite{Doi:2022iyj,Doi:2023zaf}. We give the matching and the two maps, the images of a fixed pair with the part of the pseudo entropy that each reproduces, and the continuation from rapidity to angle. We carry the maps to global and static-patch coordinates and to Schwarzschild--de Sitter space in the companion paper~\cite{PaperII}.

\subsection{de Sitter conventions}\label{subsec:dSconv}
We set the $\operatorname{dS}$ radius to unity, so that the horizon semicircle has length $\pi$. The bulk is the Poincar\'e patch,	\begin{equation}
	\dx s^2 = \frac{-\dx \eta^2 + \dx x \dx \bar x}{\eta^2},\qquad x = x_\parallel - i x_\perp\,,
\end{equation}
with future infinity $\mathcal I^+$ at $\eta = 0$. The momenta conjugate to coordinates $(x, \bar x, \eta)$ are $(p, \bar p, -p^0)$, and the spin pair is again $(\theta, p_\theta)$. The embedding coordinates, with 
\begin{equation}
	-(X^0)^2 + \sum_i(X^i)^2  = 1\,,
\end{equation}
are
\begin{equation}
	X^0 = \frac{1 - \eta ^2 + x\bar x}{2\eta},\qquad X^1 = \frac{x_\parallel}{\eta},\qquad X^2 = \frac{x_\perp}{\eta},\qquad X^3 = \frac{1 + \eta^2 - x\bar x}{2\eta}\,.\label{eq:deSitterEmbedding}
\end{equation}
The coordinates of $\mathcal I^+$ are given by
\begin{equation}
	w = w_\parallel - iw_\perp,\qquad \bar w = w_\parallel + i w_\perp\,,\label{eq:deSitterbdycoordinates}
\end{equation}
which are the limits of $x$ and $\bar x$ as $\eta \to 0$. A point of the Euclidean plane has real $w_\parallel$ and $w_\perp$, implying $\bar w = w^\ast$.  A boundary point $a$ is the null vector,
\begin{equation}
	U_a\propto \pts{1 + w\bar w, 2w_\parallel, 2w_\perp, 1 - w\bar w}\,.
\end{equation}
The null-intersection geodesic $G(a,b)$ is defined as in \cref{eq:nullgeodesic}. The boundary theory on $\mathcal I^+$ is Euclidean. A bilocal is a pair of points $(w_a, \bar w_a)$ with momenta $(k_a, \bar k_a)$, with $\sets{w_a, k_b} = \sets{\bar w_a, \bar k_b} = \delta_{ab}$. The generators of $SO(1,3)\simeq SL(2,\mathbb C)$ are 
\begin{equation}
	L_n = \sum_a k_a w_a^{n+1},\qquad \bar L_n = \sum_a \bar k_a \bar w_a^{n+1},\quad n = -1,0, 1\,.
\end{equation}
Separation is defined as $\Delta = w_2 - w_1$. When we use the phrase \emph{real data}, we mean the constraint
\begin{equation}
	\bar w_a = w^\ast_a,\qquad \bar k_a = k^\ast_a\,.\label{eq:dSreality}
\end{equation}
We also use analytically continued momenta with $k_a$ and $\bar k_a$ both real and independent. This corresponds to an imaginary transverse momentum $q_\perp = -i(k - \bar k)$. For continued momenta a sign sector is the four signs of $(k_1, \bar k_1, k_2, \bar k_2)$. The corners defined in \cref{eq:corners} are now defined as $P = (w_2, \bar w_1)$ and $Q = (w_1, \bar w_2)$. They do not obey $\bar w = w^\ast$, so they are not points of the Euclidean plane but rather of its complexification. For two real points $w_1 = x_c - R$ and $w_2 = x_c + R$,  \cref{eq:deSitterbdycoordinates} gives
\begin{equation}
	P = (w_\parallel = x_c, w_\perp = iR),\qquad Q = (w_\parallel = x_c, w_\perp = -iR)\,.\label{eq:dScomplexcorners}
\end{equation}
With $w_\perp = i\tau$ the coordinates $w$ and $\bar w$ are real lightcone coordinates of a Lorentzian plane with time $\tau$, and $P, Q$ are tips of the causal diamond of the pair in that plane. 

The isometries of $\operatorname{dS}_3$ act on $\mathcal I^+$ as the conformal group of the plane. In the coordinates $(x, \bar x, \eta)$ the metric is minus the Poincar\'e metric \cref{eq:AdSmetric} of $\operatorname{AdS}_3$ written with $(x^+, x^-, z)\to(x, \bar x, \eta)$, so the two have the same Killing vectors,
\begin{equation}
	\partial_x\,,\qquad x\partial_x + \frac12\eta\partial_\eta\,,\qquad x^2\partial_x + x\eta\partial_\eta + \eta^2\partial_{\bar x}\,,\label{eq:dSKilling}
\end{equation}
together with those obtained by $x\leftrightarrow\bar x$. The generators of a particle are these vector fields contracted with the momenta, together with the contribution of the spin pair, which follows from the embedding space $\mathbb R^{1,3}$ as in \cref{app:embeddingSpin}. They are
\begin{equation}
	L_{-1} = p, \qquad L_0 = px - \frac12\eta p^0,\qquad L_1 = px^2 - x\eta p^0 + \eta^2\bar p - \frac{p^2_\theta - 2iW\eta p_\theta}{4p}\,,\label{eq:dSbulkconformalgen}
\end{equation}
where $W^2 = 4p\bar p - (p^0)^2$, and the $\bar L_n$ follow from $(x, p) \leftrightarrow (\bar x, \bar p)$ and $W \to -W$. The Casimirs are
\begin{equation}
	pL_1 - L_0^2 = h^2\,,\qquad \bar p\bar L_1 - \bar L_0^2 = \bar h^2\,,\qquad h = \frac12\pts*{W\eta + ip_\theta}\,,\quad \bar h = \frac12\pts*{W\eta - ip_\theta}\,.\label{eq:dSweights}
\end{equation}
On real data $\bar L_n = L^\ast_n$. Formally, \cref{eq:dSbulkconformalgen} follows from \cref{eq:bulkconformalgen} by the substitution
\begin{equation}
	(x^+, x^-, z, p_+, p_-, p_z, p_\theta) \to (x, \bar x, \eta, p, \bar p, -p^0, ip_\theta)\,,\label{eq:adstods}
\end{equation}
with $\theta \to -i\theta$ so that the spin one-form $p_\theta\dx\theta$ is the same. We use this substitution to compare the maps with those of $\operatorname{AdS}_3$. The roots are defined as
\begin{equation}
	\alpha = \sqrt{k_1}, \qquad \beta = \sqrt{k_2},\qquad \sqrt{\bar k_a} = \pts*{\sqrt{k_a}}^\ast\quad \text{(on real data)}\,.\label{eq:deSitterroots}
\end{equation}
For analytically continued momenta the roots of $k_a$ and $\bar k_a$ are taken separately with the rule $\sqrt{k} = i\sqrt{\absv k}$ for $k<0$. The distinction matters on the cut. If both $k_a$ are negative reals and $\bar k_a = k_a$, switching from conjugate to independent roots reverses $W, \eta$ and $p^0$ on the regular chart. For the horizon map, if the two nonzero real $k_a$ have opposite signs, conjugate roots give $W = 4\Re(\alpha\beta^\ast) = 0$, whereas independent roots give a nonzero imaginary $W$. With conjugate roots, real data with $k_1k_2 < 0$ therefore lie on the boundary $W = 0$.

Lengths are converted into entropies as in \cref{eq:entropyfromlengthAdS} with 
\begin{equation}
	S_{\rm GH} = \frac{2\pi}{4G} = \frac{\pi c_{\rm dS}}{3},\qquad c_{\rm dS} = \frac{3}{2G}\,,\label{eq:deSitterEntropy}
\end{equation}
where $S_{\rm GH}$ is the Gibbons--Hawking entropy~\cite{Gibbons:1977mu}.

\subsection{Matching the generators}\label{subsec:dSmatching}
The matching follows the steps of \cref{subsec:matching}. The generators $L_{-1}$ and $\bar L_{-1}$ give
\begin{equation}
	p = k_1 + k_2\,,\qquad \bar p = \bar k_1 + \bar k_2\,.
\end{equation}
The Casimirs of the bilocal are $h^2 = k_1k_2\Delta^2$ and $\bar h^2 = \bar k_1\bar k_2\bar\Delta^2$, with $\bar\Delta = \bar w_2 - \bar w_1$. With the roots $\alpha$, $\beta$ of \cref{eq:deSitterroots} and $\bar\alpha = \sqrt{\bar k_1}$, $\bar\beta = \sqrt{\bar k_2}$, \cref{eq:dSweights} gives
\begin{equation}
	W\eta + ip_\theta = 2\varepsilon\Delta\alpha\beta\,,\qquad W\eta - ip_\theta = 2\bar\varepsilon\bar\Delta\bar\alpha\bar\beta\,,
\end{equation}
with signs $\varepsilon,\bar\varepsilon = \pm1$. To separate $W$ from $\eta$ we need $p^0$, which the generators do not fix, since it enters $L_0$ and $\bar L_0$ only in $px - \frac12 \eta p^0$ and $\bar p \bar x - \frac12\eta p^0$ and the Casimirs only through $W^2 = 4p\bar p - (p^0)^2$. With $p = \alpha^2 + \beta^2$ and $\bar p = \bar\alpha^2 + \bar\beta^2$, the identity
\begin{equation}
	\pts*{\alpha^2+\beta^2}\pts*{\bar\alpha^2+\bar\beta^2} = \pts*{\alpha\bar\alpha - \beta\bar\beta}^2 + \pts*{\alpha\bar\beta + \bar\alpha\beta}^2 = \pts*{\alpha\bar\alpha + \beta\bar\beta}^2 + \pts*{\alpha\bar\beta - \bar\alpha\beta}^2
\end{equation}
writes $p\bar p$ as a sum of two squares of polynomials in the roots in two ways, and we take $p^0$ and $W$ to be twice such a pair. On real data $\bar\alpha = \alpha^\ast$ and $\bar\beta = \beta^\ast$, so that $\alpha\bar\alpha = \absv{k_1}$, $\beta\bar\beta = \absv{k_2}$ and $\alpha\bar\beta + \bar\alpha\beta = 2\Re(\alpha\beta^\ast)$ are real, while $\alpha\bar\beta - \bar\alpha\beta$ is imaginary. A real point needs a real $\eta = \frac{h + \bar h}{W}$. With the first pair, $W$ and $p^0$ are real, $\bar h = h^\ast$, and the bulk momentum is spacelike, $g^{\mu\nu}p_\mu p_\nu = \eta^2W^2>0$. The two ways of assigning the first pair to $p^0$ and $W$ give the horizon and the observer maps below, both with $\varepsilon = \bar\varepsilon = 1$. With the second pair, assigned so that $p^0$ is real, $W$ is imaginary, $\bar h = -h^\ast$ and the momentum is timelike, which is the branch of \cref{app:dStimelike}. In each case $\eta$ follows from $W\eta = h+\bar h$ and the spin from $ip_\theta = h-\bar h$, the generators $L_0$ and $\bar L_0$ give $x$ and $\bar x$, and $\theta$ is fixed up to a constant by requiring the map to be canonical.

\begin{resultframe}
A bilocal of the Euclidean plane with points $w_1, w_2$ and momenta $k_1, k_2$, on real data $\bar w_a = w_a^\ast$ and $\bar k_a = k_a^\ast$, goes to a particle of $\operatorname{dS}_3$ with
\begin{equation}
	\begin{gathered}
		p = k_1 + k_2\,,\qquad \theta = 2\Im\tan^{-1}\sqrt{\frac{k_2}{k_1}}\,,\qquad p_\theta = 2\Im\pts*{\Delta\sqrt{k_1k_2}}\,,\\
		x = \frac{k_1w_1 + k_2w_2 + \frac12\eta p^0}{k_1+k_2}\,,
	\end{gathered}\label{eq:dScommon}
\end{equation}
where $\Delta = w_2 - w_1$, $\bar p = p^\ast$ and $\bar x = x^\ast$, and a square root of a product (or a quotient) stands for the product (or the quotient) of the roots \cref{eq:deSitterroots}. The horizon map and the observer map differ in $p^0$, $W$ and the time $\eta$,
\begin{align}
	\mathsf M_{\rm hor}\quad & p^0 = 2\pts*{\absv{k_1} - \absv{k_2}},\quad W = 4\Re\pts*{\sqrt{k_1}\,\sqrt{k_2}^{\,\ast}},\quad \eta = \frac{2\Re\pts*{\Delta\sqrt{k_1k_2}}}{W}\,,\label{eq:mapD}\\
	\mathsf M_{\rm obs}\quad & p^0 = 4\Re\pts*{\sqrt{k_1}\,\sqrt{k_2}^{\,\ast}},\quad W = 2\pts*{\absv{k_2} - \absv{k_1}},\quad \eta = \frac{2\Re\pts*{\Delta\sqrt{k_1k_2}}}{W}\,.\label{eq:mapDperp}
\end{align}
Both have the weights $h = \Delta\sqrt{k_1k_2}$ and $\bar h = h^\ast$, and a spacelike bulk momentum. For a pair with zero spin the image of the horizon map lies on the bifurcation circle $\Gamma(P,Q)$ of the static patch defined by the two points, and that of the observer map on the worldlines $\Gamma(w_1, w_2)$ of its observers.
\end{resultframe}

The same two maps follow from those of $\operatorname{AdS}_3$ by analytic continuation. Reading $(u^+_a, u^-_a, k_{a\,+}, k_{a\,-})$ as $(w_a, \bar w_a, k_a, \bar k_a)$, so that $\gamma = \bar\alpha$ and $\delta = \bar\beta$, and the bulk variables by \cref{eq:adstods}, the exchanged map $\mathsf M_\sigma$ of \cref{tab:othermaps} becomes the horizon map and the primed map $\mathsf M'$ becomes the observer map, up to an additive constant in $\theta$ (\cref{app:othersolutions}). The continuation explains which geodesics carry their scalar images. The scalar image of $\mathsf M_\sigma$ lies on the geodesic $\Gamma(P,Q)$ anchored at the other two corners of the diamond, which for two points of $\mathcal I^+$ are complex, and that of $\mathsf M'$ lies on the geodesic $\Gamma(w_1,w_2)$ that ends on the two points. The covariant map $\mathsf M$ read with the same data has imaginary $\eta$.

\subsection{The horizon map}\label{subsec:mapD}
The horizon map \cref{eq:mapD} sends real points and real momenta of the Euclidean boundary to real points of Lorentzian $\operatorname{dS}$, since $\eta$, $p^0$, $W$, $p_\theta$ and $\theta$ are all real on real data. Here $\theta$ is a kind of rapidity (\cref{app:embeddingSpin}). For general complex data, $\mathsf M_{\rm hor}$ is replaced by the holomorphic form obtained by applying the full canonical continuation \cref{eq:adstods} to \cref{eq:familyI}, with $p_z = -p^0$ and the factors of $i$ in the spin pair. We do not apply $\sigma$ itself to de Sitter data, because it would pair $w_1$ with $\bar w_2$ and thus is incompatible with the reality constraint \cref{eq:dSreality}. For the conjugate root prescription on real Euclidean data, consider $\phi_a \equiv \arg k_a \in (-\pi, \pi)$. The principal roots of the products on the left obey
\begin{align}
	\sqrt{k_1 k_2} &= \sqrt{k_1}\sqrt{k_2},\qquad \forall\;\absv*{\phi_1 + \phi_2} < \pi\,,\\
	\sqrt{\bar k_1 k_2} &= \pts*{\sqrt{k_1}}^\ast\sqrt{k_2},\qquad \forall\;\absv*{\phi_2 - \phi_1} < \pi\,.
\end{align}
Both hold when $\Re k_1, \Re k_2 > 0$, which is sufficient but not necessary. Points with $W = 0$ are not in the chart. Since the horizon map is $\mathsf M_\sigma$ read with the de Sitter data, its scalar image inherits the null-intersection identity of $\mathsf M_\sigma$ with reality condition \cref{eq:dSreality}.

\subsection{The observer map}\label{subsec:mapDperp}
\begin{figure}[htbp]
	\centering
	\begin{tikzpicture}[scale=1.25]
		\fill[figfloor] (3,0)--(3,3)--(1.5,1.5)--cycle;
		\fill[figfloor] (0,0)--(0,3)--(1.5,1.5)--cycle;
		\draw[black!60] (0,0)--(3,0) (0,3)--(3,3);
		\draw[figaux,dashed] (0,0)--(3,3) (0,3)--(3,0);
		\foreach \r in {0.5,0.85}{
			\draw[figaux] plot[domain=-89:89,samples=50] ({3*(1-asin(\r*cos(\x))/180)},{3*(\x/180+0.5)});
			\draw[figaux,figflow] ({3*(1-asin(\r)/180)},1.48)--({3*(1-asin(\r)/180)},1.56);
		}
		\draw[very thick,figO] (0,0)--(0,3) (3,0)--(3,3);
		\node[figpt] at (0,3) {}; \node[figlab,above] at (0,3.03) {$w_1$};
		\node[figpt] at (3,3) {}; \node[figlab,above] at (3,3.03) {$w_2$};
		\node[figlab,above] at (1.5,3.0) {$\mathcal I^+$};
		\node[figlab,below] at (1.5,0) {$\mathcal I^-$};
		\node[figlab,anchor=west] at (3.12,1.5) {$\Gamma(w_1,w_2)$};
		\draw[figaux] (1.5,1.5)--(1.5,0.72); \node[figlab,fill=white,inner sep=1pt] at (1.5,0.6) {$\Gamma(P,Q)$};
		\node[circle,fill=figT,inner sep=0pt,minimum size=5pt] at (1.5,1.5) {};
	\end{tikzpicture}
	\caption{The two geodesics of a pair of points $w_1,w_2$ of $\mathcal I^+$ on the Penrose diagram of $\operatorname{dS}_3$. A point of the diagram is a circle, which shrinks to a point on the left and right edges. The two edges are the worldlines of the observers that end at $w_1$ and at $w_2$ (orange), the real scalar image of the observer map. The diagonals are their cosmological horizons, and the static patches are shaded. The centre is the bifurcation circle of the horizons (teal), the real scalar image of the horizon map. The time translation of the static patch moves points along the worldline and along its orbits at nonzero radius (thin lines with arrows), and fixes the bifurcation circle.}
	\label{fig:dSpenrose}
\end{figure}
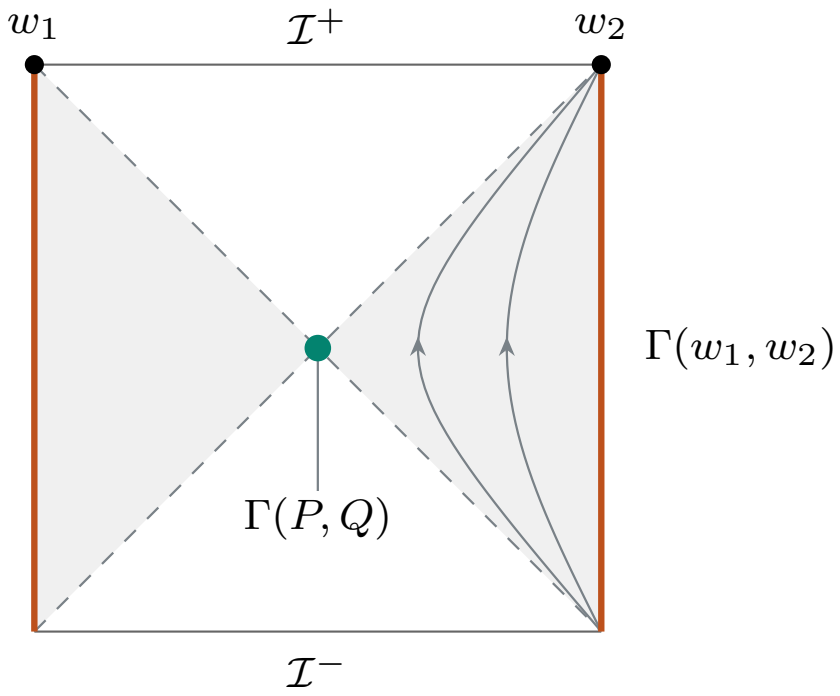

As in \cref{subsec:matching}, the matching fixes a map only up to the flow of a function of the weights, and the two maps \cref{eq:mapD,eq:mapDperp} are related by such a flow. Take the flow of $F_\omega = \omega(h+\bar h)$ for unit time. It rotates $(\alpha, \beta)$ (and $(\alpha^\ast, \beta^\ast)$) by the angle $\frac{\omega}{2}$.  We define the following quantities, 
\begin{equation}
	\mathcal A \equiv \absv{k_1} - \absv{k_2},\qquad \mathcal B \equiv 2\Re(\alpha \beta^\ast).
\end{equation}
For $\mathsf M_{\rm hor}$, we see $p^0 = 2\mathcal A$ and $W = 2\mathcal B$. After the flow the map becomes
\begin{equation}
	\begin{gathered}
		p^0 = 2\pts*{\mathcal A \cos \omega + \mathcal B\sin \omega},\qquad W = 2\pts*{\mathcal B\cos \omega - \mathcal A\sin\omega}\,,\\
		\eta = \frac{\Re(\Delta\alpha\beta)}{\mathcal B\cos\omega - \mathcal A\sin\omega},\qquad x = \frac{k_1 w_1 + k_2 w_2}{k_1 + k_2} + \frac{\eta\pts*{\mathcal A\cos\omega + \mathcal B\sin\omega}}{k_1 + k_2}\,,
	\end{gathered}
\end{equation}
with $p, \theta$ and $p_\theta$ unchanged. It is real on real data. For general $\omega$, the scalar image of a fixed pair is a two-dimensional surface, except for $\omega \in \sets*{0,\frac{\pi}{2}}\mod{\pi}$, where it is a geodesic instead. The reason is that at a scalar image of $\mathsf M_{\rm hor}$, the bulk momentum is spacelike, so the geodesic generated by the Casimirs is a closed great circle and a quarter turn along it carries the image to a point of $\Gamma(w_1, w_2)$. This quarter turn $\omega = \frac{\pi}{2}$ is the observer map \cref{eq:mapDperp}, with the same $p$, $\theta$ and $p_\theta$ as the horizon map. The horizon map sets the depth with $\mathcal B$ and the energy $p^0$ with $\mathcal A$. The roles are flipped for the observer map. The conformal group therefore does not choose between the maps $\mathsf M_{\rm hor}$ and $\mathsf M_{\rm obs}$. In $\operatorname{AdS}_3$ the real, endpoint-anchored image of a spacelike pair selects $\mathsf M$, but here on a Euclidean boundary a map of each kind is real, and thus reality does not decide between anchoring at the points $w_1, w_2$ or at the corners. They answer different questions (\cref{fig:dSpenrose}). On real Euclidean scalar data  $\mathsf M_{\rm hor}$ traces the real bifurcation circle and gives the real part of the pseudo entropy without a cutoff, and real spinning data gives real points off the circle. $\mathsf M_{\rm obs}$ uses the corner rapidity, as $\mathsf M$ does in $\operatorname{AdS}_3$, and its scalar image ends at the two points of the pair. 

\subsection{Images of a fixed pair of points}
We now fix the two boundary points and let the momenta vary, over real Euclidean values and over the sign sectors of analytically continued momenta. For the horizon and observer maps, we give the bulk curve on which the scalar images lie, the real or complex section of it that the momenta reach, and the part of the $\operatorname{dS}$ pseudo entropy that its regulated length reproduces.

\subsubsection{Horizon map}\label{subsubsec:imagesmapD}
Consider two points of $\mathcal I^+$ on the real axis, at distance $2R$, 
\begin{equation}
	w_{1} = x_c - R,\qquad w_2 = x_c+R\,,
\end{equation}
whose complexified corners $P, Q$ are \cref{eq:dScomplexcorners}. The scalar image of the horizon map lies on $\Gamma(P, Q)$ which is the bulk curve
\begin{equation}
	x_\parallel = x_c,\qquad \eta^2 - x_\perp^2 = R^2\,.\label{eq:dScurve}
\end{equation}
The momenta are either real Euclidean momenta for real data, or analytically continued momenta as in \cref{subsec:dSconv}. For real points and real momenta, $\mathsf M_{\rm hor}$ produces a real curve. We take its part at $\eta > 0$. Momenta with $\Re(\Delta\alpha\beta)\Re(\alpha\beta^\ast) < 0$ give $\eta<0$, the antipodal half of the same great circle. It is the intersection of the past lightcones of $w_1$ and $w_2$, which is a spacelike geodesic that comes closest to future infinity at $\eta = R$ but never reaches it. In the embedding coordinates \cref{eq:deSitterEmbedding}, the plane of the curve is (at $x_c = 0$)
\begin{equation}
	X^1 = 0, \qquad X^0 = \frac{(1 - R^2)}{(1 + R^2)}X^3\,,
\end{equation}
and $X^2 = \frac{x_\perp}{\eta}$ is free along the curve. The plane is positive definite, so the curve lies on a great circle. The Poincar\'e chart covers an open half of it, and its proper length is exactly $\pi$, independent of $R$ and of any cutoff. For $R=1$, it is the half of the circle $X^0 = X^1 = 0$, \emph{i.e.} the bifurcation circle of a static patch horizon. From \cref{eq:deSitterEntropy},
\begin{equation}
	\frac{\pi}{4G} = \frac{\pi c_{\rm dS}}{6} = \frac{S_{\rm GH}}{2}\,,\label{eq:dSrealEntropy}
\end{equation}
which equals the finite real part of the holographic pseudo entropy~\cite{Doi:2022iyj, Doi:2023zaf}. The geodesic of those references is a different curve, which we discuss below as the image of the observer map. The two real parts agree because every half great circle has length $\pi$.

\begin{figure}[htbp]
	\centering
	\begin{minipage}[b]{.47\textwidth}\centering
		\begin{tikzpicture}[scale=1.05]
			\draw[figaxis] (-2.4,0)--(2.5,0) node[right,figlab]{$x_\perp$};
			\draw[figaxis] (0,-0.2)--(0,2.6) node[above,figlab]{$\eta$};
			\node[figlabg,below] at (1.9,0) {$\mathcal I^+$};
			\draw[very thick,figT] plot[domain=-1.45:1.45,samples=60] ({sinh(\x)},{cosh(\x)});
			\foreach \a in {-60,-45,-30,-15,0,15,30,45,60}{
				\fill[figT!55!black] ({tan(\a)},{1/cos(\a)}) circle (1.4pt);
			}
			\draw[figaux,densely dotted] (0,0)--(0,1);
			\node[figlab,right] at (0.05,0.3) {$\eta=R$};
			\node[figlab,below right] at (0.02,0.96) {$\varphi_k=0$};
			\node[figlab,below right] at ({tan(45)},{1/cos(45)}) {$\frac\pi4$};
			\node[figlab,below left] at ({-tan(45)},{1/cos(45)}) {$-\frac\pi4$};
			\node[figlab,below right] at ({tan(60)},{1/cos(60)}) {$\frac\pi3$};
			\node[figlab,below left] at ({-tan(60)},{1/cos(60)}) {$-\frac\pi3$};
			\node[figlab] at (0.85,2.05) {length $\pi$};
		\end{tikzpicture}
		\figpanel{a}{real Euclidean momenta}
	\end{minipage}\hfill
	\begin{minipage}[b]{.47\textwidth}\centering
		\begin{tikzpicture}[scale=1.05]
			\draw[figaxis] (-2.4,0)--(2.5,0) node[right,figlab]{$\tilde x_\perp$};
			\draw[figaxis] (0,-1.7)--(0,2.0) node[above,figlab]{$\eta$};
			\node[figlabg,left] at (0,-1.55) {$\tilde\eta$};
			\draw[very thick,figT] plot[domain=0:180,samples=60] ({cos(\x)},{sin(\x)});
			\draw[thick,figT,figimag] plot[domain=0:1.3,samples=40] ({cosh(\x)},{-sinh(\x)});
			\draw[thick,figT,figimag] plot[domain=0:1.3,samples=40] ({-cosh(\x)},{-sinh(\x)});
			\node[figcorner] at (1,0) {};  \node[figlab,above right] at (1,0) {$P$};
			\node[figcorner] at (-1,0) {}; \node[figlab,above left] at (-1,0) {$Q$};
			\node[figlab,anchor=south west,inner sep=1pt] at (0.76,0.74) {$k_a\bar k_a>0$};
			\node[figlab,right] at (1.25,-0.62) {$k_a\bar k_a<0$};
		\end{tikzpicture}
		\figpanel{b}{continued momenta, $x_\perp=i\tilde x_\perp$}
	\end{minipage}
	\caption{The scalar image of the horizon map for two points $w_{1,2}=x_c\mp R$ of $\mathcal I^+$, in the plane $x_\parallel=x_c$, with $R=1$. All curves are sections of the complex geodesic \cref{eq:dScurve}, anchored at the complexified corners $P$ and $Q$ of \cref{eq:dScomplexcorners}. (a) Real points and real Euclidean momenta give the real section, an open half of a great circle. The dots are at equal steps $\frac{\pi}{12}$ of the angle $\varphi_k=\arg k_1$, which is the proper length along the image; they cover $\absv{\varphi_k}\le\frac\pi3$ of the range $\absv{\varphi_k}<\frac\pi2$. (b) Analytically continued momenta give the sections with imaginary $x_\perp$. These are the semicircle with real $\eta$ that joins $P$ and $Q$, for $k_a\bar k_a>0$ (solid, drawn upwards), and the two branches with imaginary $\eta=i\tilde\eta$ that leave $P$ and $Q$, for $k_a\bar k_a<0$ (dashed, drawn downwards).}
	\label{fig:dShor}
\end{figure}
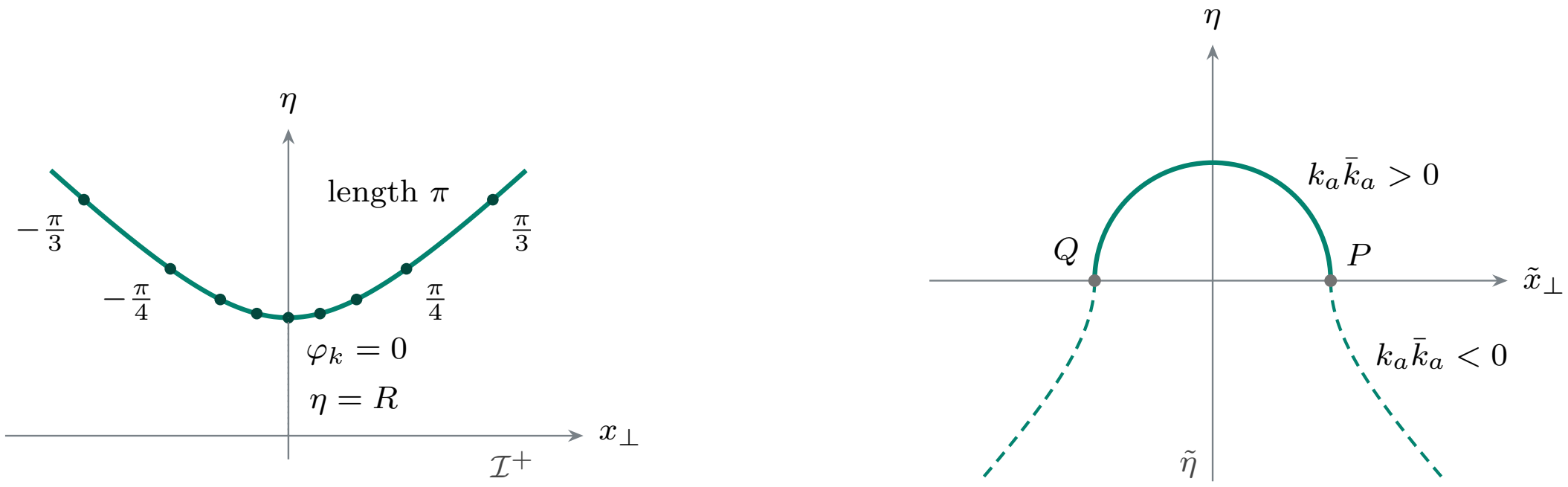

With continued momenta the image moves to the sections with imaginary $x_\perp$, which either join the complexified corners or start from them. With $x_\parallel = x_c$ throughout, for real Euclidean momenta we have
\begin{equation}
	\bar k_a = k^\ast_a:\quad \eta,x_\perp\in \mathbb R,\qquad \eta^2 - x_\perp^2 = R^2\,,
\end{equation}
and the image has length $\pi$ and gives the real part $\frac{\pi c_{\rm dS}}{6}$. And for analytically continued momenta, we have two cases,
\begin{equation}
	\begin{aligned}
		k_a\bar k_a > 0&:\quad x_\perp = i\tilde x_\perp,\;\; \tilde x_\perp\in\mathbb R,\qquad &\eta^2 + \tilde x^2_\perp = R^2\,,\\
		k_a\bar k_a < 0&:\quad x_\perp = i\tilde x_\perp,\, \eta = i\tilde \eta,\;\; \tilde x_\perp,\tilde\eta \in\mathbb R,\qquad  &\tilde x^2_\perp - \tilde \eta^2 = R^2\,.
	\end{aligned}
\end{equation}
In the first case the image joins $P$ and $Q$ and in the second, the image comes out of $P$ and $Q$ (\cref{fig:dShor}). Both of them have lengths that are imaginary and logarithmically divergent, \emph{i.e.} $\pm2i\log\frac{2R}{\epsilon}$ at leading order with cutoff $\absv \eta = \epsilon$ at the complexified corners. Combining the real section with complex ones, as for the TEE, we obtain for the geodesic anchored at $P$ and $Q$,
\begin{equation}
	S = \frac{\pi c_{\rm dS}}{6}\pm i\frac{c_{\rm dS}}{3}\log\frac{2R}{\epsilon}\,,\label{eq:pseudoentropy}
\end{equation}
where the sign of the imaginary part is the sign of the imaginary length. This matches the form of the pseudo entropy defined in~\cite{Doi:2022iyj, Doi:2023zaf}, with two qualifications. 
First, the sign is not fixed by the map. It can be determined from the state and the replica prescription. And second, the cutoff is placed at the complexified corners, while the geodesic of the references ends at the two points. In the plane they give the same logarithm, but on the sphere they only agree with an additional cutoff rule, which we discuss in the companion paper~\cite{PaperII}. The real section of the horizon map carries the real part of the pseudo entropy while its complex sections carry the imaginary part subject to the aforementioned prescription. 

\subsubsection{Observer map}\label{subsubsec:imagesmapDperp}
The observer map gives instead the geodesic of~\cite{Doi:2022iyj, Doi:2023zaf}. It is the geodesic $\Gamma(w_1, w_2)$, whose real section consists of the timelike geodesics ending at $w_1$ and $w_2$. These are the worldlines of the observers whose static-patch horizon contains the half-circle discussed above. The scalar condition $p_\theta = 0$ is the same for the two $\operatorname{dS}$ maps. For the two points $w_{1,2} = x_c \mp R$ of \cref{subsubsec:imagesmapD} it can be written with one complex parameter, the de Sitter corner rapidity
\begin{equation}
	e^y = \frac{\sqrt{\bar k_2}}{\sqrt{k_1}},\qquad \bar k_2 = k_1 e^{2y},\qquad \bar k_1 = k_2 e^{-2y}\,, \label{eq:dSrapidity}
\end{equation}
which is \cref{eq:cornerrapidityQ} with $k_{1\,+} \to k_1$ and $k_{2\,-}\to \bar k_2$. The scalar image of the observer map is
\begin{equation}
	x_\perp = 0\,,\qquad x_\parallel - x_c = R\coth y,\qquad \eta = R\operatorname{csch} y\,,\qquad \dx s^2 = -\dx y^2\,,\label{eq:dSobserverimage}
\end{equation}
which has the form of \cref{eq:TEErapidity}. It lies on 
\begin{equation}
	\Gamma(w_1, w_2) = \sets*{x_\perp = 0,\ \eta^2 = (x_\parallel - x_c)^2 - R^2}\,,
\end{equation}
for complex $y$. For $x_c = 0$ and $R=1$ its embedding coordinates \cref{eq:deSitterEmbedding} are 
\begin{equation}
	X = (\sinh y, \cosh y, 0, 0)\,.
\end{equation}
The shift $y \to y + i\pi$ is therefore the antipodal map, and the real points are the worldlines $X^2 = 0$ and $X^3 = 0$ of the observers at the two poles of the static patch whose horizon is the circle of the horizon map. For any $x_c$ and $R$ the sections of the image are the following lines of the $y$ plane,
\begin{equation}
	\begin{aligned}
		\Im y = 0, \Re y > 0:\qquad &\text{the worldline that ends at $w_2$, with proper time $y$}\,,\\
		\Im y = \pi, \Re y < 0:\qquad &\text{the worldline that ends at $w_1$}\,,\\
		\Im y = \pm\frac\pi 2:\qquad &\eta = i\tilde \eta,\;\; \tilde\eta\in \bbR,\quad (x_\parallel - x_c)^2 + \tilde{\eta}^2 = R^2,\quad (\text{joins $w_1$ and $w_2$})\\
		y = i\psi,\;\; 0<\psi<\pi:\qquad & x_\parallel - x_c = -iR\cot\psi,\quad \eta = -iR\csc \psi,\quad (\text{the connector})\,.
	\end{aligned}\label{eq:dSobserversections}
\end{equation}
Euclidean momenta with the roots \cref{eq:deSitterroots}, away from the negative real axis, give real rapidity $y = \frac12\log\absv*{\frac{k_2}{k_1}}$. For $\absv{k_2} > \absv{k_1}$ the image is the worldline that ends at $w_2$. For $\absv{k_1} > \absv{k_2}$ it consists of points with $\eta < 0$, the antipodes of the worldline that ends at $w_1$. That worldline itself is reached directly only when both $k_a$ are negative reals, which shifts $y$ by $i\pi$, and otherwise with one root reversed. Continued momenta, with the roots of \cref{subsec:dSconv}, give real $y$ in the sectors $(++++), (----), (+--+)$ and $(-++-)$, and $\Im y = \pm \frac\pi 2$ in $(++--)$ and $(--++)$. The sectors $(+-+-)$ and $(-+-+)$ need one reversed root, and that branch is $\mathsf M$ read with the de Sitter data of \cref{app:othersolutions}. The connector, which joins the two worldlines at $y = 0$ and $y = i\pi$, needs complex momenta, $\bar k_2 = k_1 e^{2i\psi}$. 

\begin{figure}[htbp]
	\centering
	\begin{minipage}[b]{.51\textwidth}\centering
		\begin{tikzpicture}[scale=1.12]
			\draw[figaxis] (-2.6,0)--(2.75,0) node[right,figlab]{$x_\parallel$};
			\draw[figaxis] (0,-1.35)--(0,2.55) node[above,figlab]{$\Re\eta$};
			\node[figlabg,right] at (0,-1.25) {$\Im\eta$};
			\node[figlabg] at (2.45,-0.18) {$\mathcal I^+$};
			\draw[very thick,figO] plot[domain=0.45:2.6,samples=60] ({cosh(\x)/sinh(\x)},{1/sinh(\x)});
			\draw[very thick,figO] plot[domain=0.45:2.6,samples=60] ({-cosh(\x)/sinh(\x)},{1/sinh(\x)});
			\foreach \y in {0.5,1.0,1.5,2.0} {
				\fill[figO!65!black] ({cosh(\y)/sinh(\y)},{1/sinh(\y)}) circle (1.3pt);
				\fill[figO!65!black] ({-cosh(\y)/sinh(\y)},{1/sinh(\y)}) circle (1.3pt);
			}
			\draw[thick,figO,figimag] plot[domain=0:180,samples=60] ({cos(\x)},{-sin(\x)});
			\node[figpt] at (-1,0) {}; \node[figlab,above left] at (-1,0) {$w_1$};
			\node[figpt] at (1,0) {};  \node[figlab,above right] at (1,0) {$w_2$};
			\node[circle,fill=figT,inner sep=0pt,minimum size=3.6pt] at (0,1) {};
			\node[figlab] at (1.1,2.05) {$\Im y=0$};
			\node[figlab] at (-1.1,2.05) {$\Im y=\pi$};
			\node[figlab] at (-1.55,-0.8) {$\Im y=\pm\frac\pi2$};
		\end{tikzpicture}
		\figpanel{a}{the plane $x_\perp=0$}
	\end{minipage}\hfill
	\begin{minipage}[b]{.46\textwidth}\centering
		\begin{tikzpicture}[scale=0.92]
			\draw[figaxis] (-3.0,-0.7)--(3.1,-0.7) node[right,figlab]{$\Re y$};
			\draw[figaxis] (-3.0,-0.7)--(-3.0,3.0) node[above,figlab]{$\Im y$};
			\foreach \v/\l in {0/0,1.1/{\frac\pi2},2.2/\pi} { \draw[figaux] (-3.0,\v)--(-3.08,\v); \node[figlab,left] at (-3.05,\v) {$\l$}; }
			\draw[figaux] (0,-0.7)--(0,-0.78); \node[figlab,below] at (0,-0.75) {$0$};
			\draw[figO!60,line width=.5pt] (-2.6,0)--(0,0);
			\draw[figO!60,line width=.5pt] (0,2.2)--(2.6,2.2);
			\draw[thick,figO,figimag] (-2.6,1.1)--(2.6,1.1);
			\draw[very thick,figO] (2.6,0)--(0,0) (0,2.2)--(-2.6,2.2);
			\draw[thick] (0,0)--(0,2.2);
			\draw[figO,-{Stealth[length=4.7pt,width=4pt]}] (1.6,0)--(1.18,0);
			\draw[-{Stealth[length=4.7pt,width=4pt]}] (0,0.70)--(0,1.02);
			\draw[figO,-{Stealth[length=4.7pt,width=4pt]}] (-0.98,2.2)--(-1.40,2.2);
			\node[figlab,right] at (2.6,0) {$w_2$};
			\node[figlab,above] at (-2.5,2.2) {$w_1$};
			\node[figlab,right] at (0.05,1.65) {length $\pi$};
			\node[figlab,below] at (1.4,0) {$+ iy_\epsilon$};
			\node[figlab,above] at (-1.2,2.2) {$+ iy_\epsilon$};
		\end{tikzpicture}
		\figpanel{b}{the path in the plane of $y$}
	\end{minipage}
	\caption{The scalar image of the observer map for two points $w_1,w_2$ of $\mathcal I^+$, \cref{eq:dSobserverimage}, with $R=1$. (a) The plane $x_\perp=0$ through the two points, with real $\eta$ drawn upwards and imaginary $\eta$ downwards. The real section consists of the two timelike geodesics that end at $w_2$ and at $w_1$ (solid). The dots are at equal steps $0.5$ of the rapidity $y$, which is the proper time. The semicircle with imaginary $\eta$ joins the two points (dashed). The scalar image of the horizon map lies in the orthogonal plane and crosses this one only at the teal dot. (b) The sections \cref{eq:dSobserversections} in the plane of the complex rapidity. The two worldlines are the real axis and the line with imaginary part $\pi$, and their thin halves lie outside the Poincar\'e patch. The dashed line is the semicircle of (a). The connector between the worldlines is black, and the path drawn passes through $+i\pi$.}
	\label{fig:dSobs}
\end{figure}
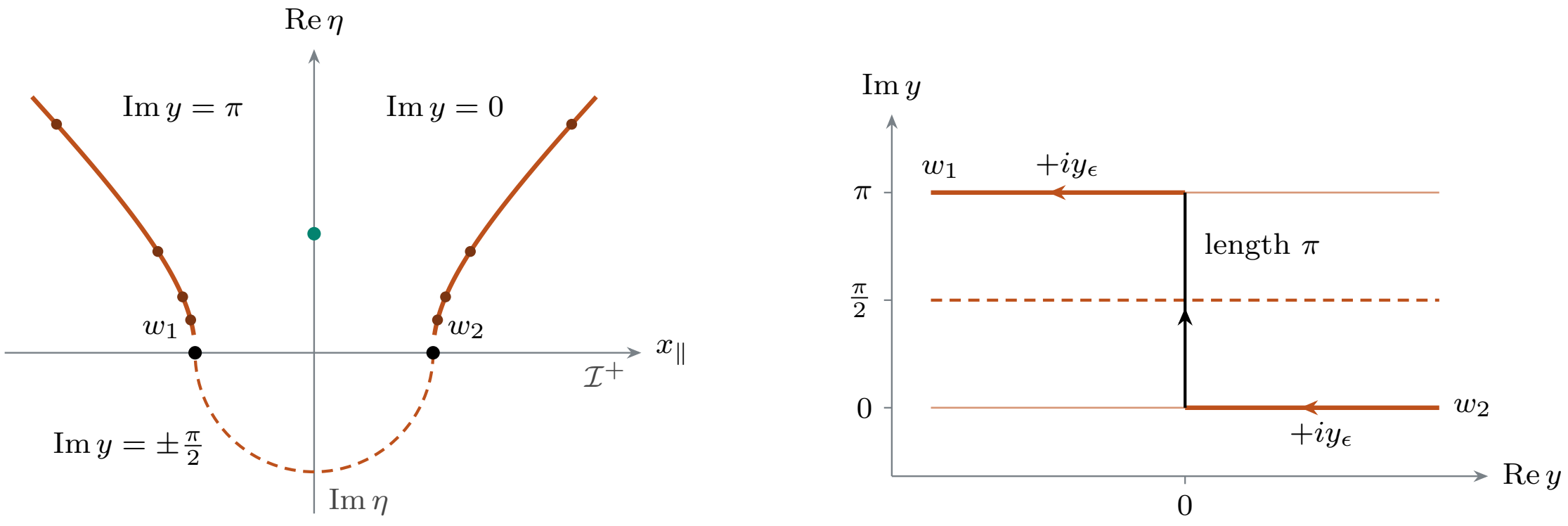

Since \cref{eq:dSobserverimage} is meromorphic in $y$, lengths are read off from a path in the $y$ plane. With the cutoff at $\eta = \epsilon$, where $\sinh y_\epsilon = \frac{R}{\epsilon},$ each worldline contributes an imaginary length
\begin{equation}
	\pm iy_\epsilon \simeq \pm i\log\frac{2R}{\epsilon}\,,
\end{equation}
and the connector has the real length $\pi$. The path 
\begin{equation}
	y_\epsilon\longrightarrow 0 \longrightarrow \pm i\pi \longrightarrow -y_\epsilon \pm i\pi\,,
\end{equation}
with roots continued along it and $\dx \mathcal L = \mp i\dx y$ so that the real part is positive, gives
\begin{equation}
	\mathcal L = \pi \pm 2iy_\epsilon\,,
\end{equation}
which reproduces \cref{eq:pseudoentropy} with the same pairing of signs (\cref{fig:dSobs}). The real part is the jump $\pi$ in $\Im y$, and the straight path along $\Im y = \frac\pi 2$, the imaginary semicircle, gives the imaginary part alone. 

In the embedding space the images of the horizon and observer maps lie in two orthogonal planes. Every geodesic of $\operatorname{AdS}_3$ or $\operatorname{dS}_3$ is the section of a hyperboloid by a plane through the origin. The null vectors $U_a$, $U_b$ of two boundary points span a plane $\Pi$ of signature $(-, +)$, and the embedding space splits as $\Pi\oplus\Pi_\perp$. The section by $\Pi$ is $\Gamma(a,b)$ and the section by $\Pi_\perp$ is $G(a,b)$. In $\operatorname{AdS}_3$, $\bbR^{2,2} = (-,+)\oplus(-,+)$, and both sections are hyperbolas that end on the boundary. For $a, b = u_{1,2}$ they are $\Gamma(u_1, u_2)$ and $\Gamma(P, Q)$. In $\operatorname{dS}_3$, $\bbR^{1,3} = (-,+)\oplus(+,+)$. The plane $\Pi$ contains the only time direction, so $\Pi_\perp$ is Euclidean and its section is a great circle, with no real null direction. The null directions of $\Pi_\perp$ are complex vectors $U_P$ and $U_Q$, which is why the corners of two points of $\mathcal I^+$ are complex. The circle $\Gamma(P, Q)$ carries the image of the horizon map and the worldlines $\Gamma(w_1, w_2)$ carry that of the observer map. 

The conformal transformations that fix $w_1$ and $w_2$ form $SO(2) \times SO(1,1)$. The rotation acts on $\Pi_\perp$. It moves the image of the horizon map along the circle and fixes every point of $\Gamma(w_1, w_2)$. The boost acts on $\Pi$. It shifts $y$, moves the image of $\mathsf M_{\rm obs}$ along the worldlines and fixes the circle pointwise. The boost is the time translation of the static patch of the observer on $\Gamma(w_1, w_2)$, and the circle is the bifurcation circle of its cosmological horizon. The Bunch--Davies state restricted to the static patch is thermal with respect to this boost, at temperature $\frac{1}{2\pi}$, so the boost is the modular flow of the static patch, just as in $\operatorname{AdS}_3$ the boost that fixes the RT geodesic pointwise is the modular flow of the interval \cref{eq:1psubgroups}. On $\mathcal I^+$ it is not the modular flow of a region of the $\operatorname{CFT}$, and the quantity computed there is a pseudo entropy. 

The two $\operatorname{dS}$ maps divide the pseudo entropy between their sections in opposite ways. For $\mathsf M_{\rm hor}$ the real part $\frac{\pi c_{\rm dS}}{6}$ comes from real Euclidean momenta, whose image is the open half of the great circle with length $\pi$. The imaginary part comes from analytically continued momenta, whose images join $P$ and $Q$ for $k_a\bar k_a>0$ or leave them for $k_a\bar k_a < 0$, each with length $\pm 2i\log\frac{2R}{\epsilon}$ and with the cutoff at the complexified corners. For $\mathsf M_{\rm obs}$ the cutoff is at the two points. The imaginary part comes from the two worldlines, each of which contributes half, or from the imaginary semicircle $\Im y = \pm\frac{\pi}{2}$ that joins $w_1$ and $w_2$, which continued momenta reach in the sectors $(++--)$ and $(--++)$. The real part comes only from the connector, which needs complex momenta. In both cases the sign of the imaginary part needs a state or a replica prescription.

\subsection{From rapidity to angle}
For the horizon map with Euclidean momenta and the two points $w_{1,2} = x_c \mp R$, the scalar image is
\begin{equation}
	x_\parallel = x_c,\qquad x_\perp = R\tan\varphi_k,\qquad \eta = R\sec\varphi_k\,,\label{eq:dSangle}
\end{equation}
where $\varphi_k = \arg k_1$. The induced metric is 
\begin{equation}
	\dx s^2 = \frac{-\dx \eta^2 + \dx x^2_\perp}{\eta^2} = \dx \varphi_k^2\,,
\end{equation}
so $\dx s = \absv{\dx \varphi_k}$ (\cref{fig:dShor}(a)). As $\varphi_k$ ranges over the open interval $\pts*{-\frac\pi 2, \frac\pi2}$, \emph{i.e.} $\Re k_1 > 0$, the length is $\pi$. This is the real part $\frac{\pi c_{\rm dS}}{6}$ of the pseudo entropy \cref{eq:dSrealEntropy} and it needs no cutoff. The continuation $y \to i\varphi_k$ maps 
\begin{equation}
	(\tanh y, \operatorname{sech} y) \to (i\tan\varphi_k, \sec\varphi_k)\,,
\end{equation}
so that \cref{eq:dSangle} is the Euclidean version of \cref{eq:RTrapidity}. In each case the parameter measures length along the image, and $y_f - y_i$ denotes the change along the whole TEE curve,
\begin{equation}
	\begin{aligned}
		\text{RT, spacelike pair}:\quad &y\in (-y_c, y_c),\quad \cosh y_c = \frac{R}{\epsilon},\qquad &S = \frac{y_c c}3\simeq \frac c3\log\frac{2R}{\epsilon}\,,\\
		\text{TEE, timelike pair}:\quad &y_f - y_i = 2y_\epsilon \pm i\pi,\quad \sinh y_\epsilon = \frac R\epsilon,\quad & S\simeq \frac c3\log\frac{2R}{\epsilon}\pm \frac{i\pi c}{6}\,,\\
		\text{$\operatorname{dS}$, real section}:\quad &\varphi_k\in\pts*{-\frac\pi 2,\frac\pi 2},\qquad &S = \frac{\pi c_{\rm dS}}{6}\,.
	\end{aligned}
\end{equation}
On the TEE curve, $\Im y$ takes the values $0, \pm \frac\pi 2$ and $\pm \pi$ on its pieces (\cref{subsec:complexrapidity}). The range of $y$ is unbounded as $\epsilon \to 0$, while that of $\varphi_k$ is finite. The EE diverges because the rapidity of a Lorentzian boost is unbounded, and the real part of the $\operatorname{dS}$ pseudo entropy is finite because the angle of a Euclidean rotation has a finite range. With analytically continued momenta $\varphi_k$ becomes complex, $\varphi_k = is$ for $k_a \bar k_a > 0$ and $\varphi_k = \pm\frac\pi 2 + is$ for $k_a\bar k_a < 0$ with $s \in \bbR$. The angle becomes a rapidity again, and the divergent imaginary part of the pseudo entropy appears.

With the observer map the de Sitter statements take the form they have in $\operatorname{AdS}_3$. Its scalar image \cref{eq:dSobserverimage} is parametrized by the corner rapidity. The two worldlines along $\Im y = 0$ and $\Im y = \pi$ give the divergent imaginary part, and the connector gives the real part. For the TEE the roles are exchanged. The real sections give the divergent real part, and a jump of $\pi$ in $\Im y$ gives $\frac{i\pi c}{6}$. In both cases the finite term comes from an imaginary rapidity interval of length $\pi$.

\section{Discussion}
\label{sec:discussion}
In bilocal holography the bulk fields are the bilocal collective field written in new variables. For a two-dimensional boundary we have determined where in the bulk the field built from a given bilocal is located. A wave packet of the bilocal field at two boundary points is carried to a wave packet of the bulk field at one point of $\operatorname{AdS}_3$, and under the covariant map a pair whose image has zero spin goes to a point of the geodesic that ends on it. The entropy of an interval is then the length of the geodesic that carries the images of the pair of its endpoints, and the holographic cutoff is a cutoff on the Lorentz factor of a corner momentum. For a timelike pair the geodesic is complex, and the regulated length of the section that joins the two points gives the timelike entanglement entropy with its imaginary part. In $\operatorname{dS}_3$ the real part of the pseudo entropy is the length of the half horizon circle that carries the images of the horizon map. For bilocals of free constituents the matching separates the scalars, which are images of pairs of opposite chirality and lie on null rays, from the higher-spin currents, which are images of pairs of the same chirality and live on the boundary. We now discuss what this geometric reading rests on, which map carries it, how it relates to the OPE blocks of kinematic space, and what is needed to extend it from wave packets to the full bulk field.

The reading rests on the conformal group alone. Length along the geodesic is measured by the mean corner rapidity because a boost in the stabilizer of the pair shifts the rapidity and moves the image along the geodesic by the same proper distance. The entropies that it reproduces are fixed in the same way. The entropy $\frac c3\log\frac{2R}{\epsilon}$ of a single interval in the vacuum is fixed by conformal symmetry~\cite{Holzhey:1994we,Calabrese:2004eu}. The timelike entanglement entropy and the pseudo entropy of $\operatorname{dS}_3$~\cite{Doi:2022iyj,Doi:2023zaf} are continuations of the same function, and on the bulk side the continuation takes the rapidity to complex values. None of these derives the RT formula in a higher-spin theory or fixes Newton's constant. For two intervals the map fills the connected wedge at every cross ratio (\cref{app:connectedwedge}), while the entropy of free fermions~\cite{Casini:2005rm,Casini:2008wt} differs from the one given by the RT prescription~\cite{Headrick:2010zt,Hartman:2013mia,Faulkner:2013yia}, so the geometry of the images does not decide which surface, if any, computes the entropy.

The geodesic is a property of the map. Among the four maps of \cref{subsec:matching} only $\mathsf M$ and the primed map $\mathsf M'$ send a pair of points to the geodesic that ends on them, while the Crofton measure \cref{eq:crofton} of the pairs that straddle an endpoint of an interval is the same for every map. In the higher-spin theory dual to a free vector model the geometry itself depends on a choice of gauge, since gauge transformations change the metric and with it geodesics and causal structure~\cite{Ammon:2011nk}. There the entanglement entropy has been proposed to be a Wilson line of the Chern--Simons connection that reduces to a geodesic length in backgrounds without higher-spin charge~\cite{Ammon:2013hba,deBoer:2013vca}. The collective field is a singlet, so the bulk field built from it comes in a fixed gauge, and what remains is the freedom to assign bulk coordinates to a bilocal, which within the conformal group is the flow of $F(h,\bar h)$. The maps are built from the conformal generators alone, and how the higher-spin generators act on them is open.

Kinematic space~\cite{Czech:2015qta,Czech:2016xec,deBoer:2016pqk} and bilocal holography~\cite{Das:2003vw,deMelloKoch:2010wdf} start from the same object, since the fluctuation of the bilocal field is a sum of the OPE blocks of the singlet families, which for a scalar family are bulk fields integrated over the geodesic that ends on the pair. The bilocal map keeps the momenta conjugate to the two points, so that a pair with given momenta goes to a point of its geodesic. The integral over geodesics is a transform whose kernel is supported on the incidence set $Z$ of pairs and the points of their geodesics, and its classical limit is the conormal bundle of $Z$. On $p_\theta=0$, after the quotient by translations of $\theta$, the graph of the covariant map is Lagrangian, lies over $Z$ and is invariant under a common rescaling of the momenta, so it lies in the conormal bundle of $Z$, which has the same dimension. At $p_\theta=0$ the covariant map is therefore the geometric-optics limit of the relation between OPE blocks and bulk fields.

The statements of this paper concern wave packets of the bulk field. The canonical maps are the stationary-phase content of the transform \cref{eq:mapkernel}, built on the momentum-space map of~\cite{deMelloKoch:2018ivk}, and for a single scalar family they were compared with the exact map of fields in \cref{subsec:scalarfamilyexactmap}. For the full bilocal field the transform is defined only on a chart, and its position-space kernel, which in the sign sectors with imaginary roots needs a choice of contour, has not been constructed. With that kernel the filling \cref{eq:fillwedge} could become a reconstruction of the bulk field in the entanglement wedge from bilocals supported in $D(A)$, if the inversion can be done with these bilocals alone.

The same kernel is needed to study the collective action. The flow of $F(h,\bar h)$ acts on the bulk field as the redefinition $\tilde H\to e^{iF(C_2,\bar C_2)}\tilde H$. With the normalization of~\cite{deMelloKoch:2018ivk} the quadratic kernel of the collective action is a function of the two Casimirs, so it commutes with this redefinition, which leaves the quadratic action unchanged if it also respects the reality condition of the collective field. The vertices of the collective action are carried by the same change of variables and give the bulk interactions order by order in $\frac1N$, and in general they depend on $F$. Bulk locality has been used to derive the light-cone map~\cite{deMelloKoch:2024juz}, and whether the locality of the vertices fixes $F$ is open. In $\operatorname{AdS}_3$ it would decide whether the interactions single out the map that carries the geodesic, and in $\operatorname{dS}_3$ whether they distinguish the horizon map from the observer map.

\acknowledgments

J.Y. thanks Antal Jevicki and Robert de Mello Koch for discussions at an early stage of this work. We would like to acknowledge discussions with Antal Jevicki, Robert de Mello Koch and Kenta Suzuki. J.Y. was supported by the National Research Foundation of Korea (NRF) grant funded by the Korean government (MSIT) (RS-2022-NR069038) and by the Brain Pool program funded by the Ministry of Science and ICT through the National Research Foundation of Korea (RS-2025-25457100). E.J. was supported by the National Research Foundation of Korea (NRF) grant funded by the Korean government (MSIT) (RS-2025-00564305). K.L. was supported by a KIAS Individual Grant (PG096201) at Korea Institute for Advanced Study. Parts of this work were presented by K.L. and J.Y. at the 2025 Spring Meeting of the Korean Physical Society and by J.Y. at the Seoul String Series.

\appendix
\addtocontents{toc}{\protect\setcounter{tocdepth}{1}}

\section{Construction of the bilocal maps}\label{app:construction}

A bilocal map for AdS$_3$ was introduced in \cite{deMelloKoch:2018ivk}, where its momentum-space form was found by comparing wavefunctions. Here we bring the bilocal and the bulk particle to the same canonical variables, in which the conformal generators have the same form. This gives the map, shows that it is canonical, and determines the freedom that conformal symmetry leaves.

\subsection{Two points of one chirality}
For two points $u_1,u_2$ on a line with momenta $k_1,k_2$, define
\begin{equation}
K=k_1+k_2,\qquad \mathcal X=\frac{k_1u_1+k_2u_2}{k_1+k_2},\qquad h=\sqrt{k_1}\sqrt{k_2}\,(u_2-u_1),\qquad \tan b=\frac{\sqrt{k_2}}{\sqrt{k_1}} .
\label{eq:Achiral}
\end{equation}
Then
\begin{equation}
L_{-1}=K,\qquad L_0=K\mathcal X,\qquad L_1=K\mathcal X^2+\frac{h^2}{K}\,,
\label{eq:Aform}
\end{equation}
and 
\begin{equation}
 k_1\dx u_1+k_2\dx u_2=K\dx \mathcal X-h\dx\,(2b)\,,
\end{equation}
so $(\mathcal X,K)$ and $(h,2b)$ are canonical pairs, $h^2$ is the Casimir, and $2b$ does not appear in the generators. For the bilocal we take the points in the order $(1,2)$ in the plus sector and $(2,1)$ in the minus sector,
\begin{equation}
\begin{gathered}
h=\sqrt{k_{1\,+}}\sqrt{k_{2\,+}}\,(u_2^+-u_1^+),\qquad \tan b_+=\frac{\sqrt{k_{2\,+}}}{\sqrt{k_{1\,+}}},\\
\bar h=\sqrt{k_{1\,-}}\sqrt{k_{2\,-}}\,(u_1^--u_2^-),\qquad \tan b_-=\frac{\sqrt{k_{1\,-}}}{\sqrt{k_{2\,-}}},
\end{gathered}
\label{eq:Ahb}
\end{equation}
so that $h,\bar h>0$ for a spacelike pair, $\Delta^+>0>\Delta^-$, with positive momenta. Then
\begin{equation}
\sum_a\left(k_{a\,+}\dx u_a^++k_{a\,-}\dx u_a^-\right)=K_+\dx \mathcal X^++K_-\dx \mathcal X^--h\dx\,(2b_+)-\bar h\dx\,(2b_-).
\label{eq:Abilocalform}
\end{equation}

\subsection{The spinning particle}
The two Casimirs of the bilocal are independent, while those of a scalar particle are equal, so the bulk particle needs a spin pair $(\theta,p_\theta)$. With
\begin{equation}
\mathcal X^\pm\equiv x^\pm+\frac{zp_z}{2p_\pm},\qquad h=\tfrac12\left(Wz+p_\theta\right),\qquad \bar h=\tfrac12\left(Wz-p_\theta\right),
\label{eq:Ahbulk}
\end{equation}
the bulk generators \eqref{eq:bulkconformalgen}, those of a particle in AdS$_3$ with a spin degree of freedom \cite{deMelloKoch:2018ivk}, take the form \eqref{eq:Aform} in each sector. A mode $e^{-is\theta}$ of the bulk field has $p_\theta=h-\bar h=s$.

With the momentum parametrized by $\varphi\in(0,\pi)$, $p_z=-2\sqrt{p_+p_-}\cos\varphi$ and $W=2\sqrt{p_+p_-}\sin\varphi$, the bulk Liouville form becomes
\begin{equation}
p_+\dx x^++p_-\dx x^-+p_z\dx z+p_\theta \dx \theta=p_+\dx \mathcal X^++p_-\dx \mathcal X^--h\dx\,(\varphi-\theta)-\bar h\dx\,(\varphi+\theta).
\label{eq:Abulkform}
\end{equation}

\subsection{The map}
The Liouville forms \eqref{eq:Abilocalform} and \eqref{eq:Abulkform} coincide if
\begin{equation}
p_\pm=K_\pm,\qquad \mathcal X^\pm_{\rm bulk}=\mathcal X^\pm,\qquad h_{\rm bulk}=h,\quad \bar h_{\rm bulk}=\bar h,\qquad \varphi-\theta=2b_+,\quad \varphi+\theta=2b_- .
\label{eq:Amap}
\end{equation}
The map is canonical because the Liouville forms agree, and it carries the bilocal generators to the bulk ones because both take the form \eqref{eq:Aform}. Solving \eqref{eq:Amap} gives the covariant map $\mathsf M$ \eqref{eq:mapR}. For positive momenta every quantity is real, $p_\pm>0$ and $W>0$, so a bilocal with positive momenta is mapped to a future-directed massive particle, with $z>0$ for a spacelike pair. At $p_\theta=0$ the image is null separated from the other two corners of the causal diamond, so it lies on the geodesic that ends at $u_1$ and $u_2$. As the momenta vary at fixed points the image moves along this geodesic, and for an equal-time pair it is the Ryu--Takayanagi geodesic of the interval. In the on-shell limit $k_{1\,-}=k_{2\,+}=0$ one has $h=\bar h=0$ and $W=0$, the depth is left undetermined, and the image is the null geodesic that leaves the corner $Q=(u_1^+,u_2^-)$. This is the on-shell map. For two points of one chirality, \cref{eq:Achiral} is itself the higher-spin map \cref{eq:higherspinmap}, with $(x^+, p_+) = (\mathcal X, K)$ and $(\theta, p_\theta) = (-2b, h)$.

\subsection{Uniqueness}
A canonical transformation that carries the bilocal generators to the bulk ones preserves $K_\pm$, $\mathcal X^\pm$, $h$ and $\bar h$, up to the signs of $h$ and $\bar h$. By \eqref{eq:Abilocalform} it can therefore differ from \eqref{eq:Amap} only by the flow of a function $F(h,\bar h)$,
\begin{equation}
\varphi-\theta=2b_+-\frac{\partial F}{\partial h},\qquad \varphi+\theta=2b_--\frac{\partial F}{\partial\bar h}.
\label{eq:Ageneral}
\end{equation}
In the bulk the flow of $h+\bar h=Wz$ moves the particle along its geodesic and the flow of $h-\bar h=p_\theta$ rotates $\theta$. For the bulk field, whose spin-$s$ component is the mode $e^{-is\theta}$, the flow is the redefinition by the phase $e^{iF}$ with $F$ a function of the two Casimir operators. For a generic $F$ the scalar image of a fixed pair is not a geodesic, and we take $F=0$.

\subsection{Other solutions and square roots}
\label{app:conothers}
With the order $(1,2)$ in both sectors the same steps give $\mathsf M_\sigma$ \eqref{eq:familyI}, which is the momentum-space map of \cite{deMelloKoch:2018ivk}. Its scalar image lies on the geodesic that ends at the other two corners of the diamond. It is related to $\mathsf M$ by the exchange $\sigma$ of \cref{eq:diagexchange}, which commutes with the conformal group because the generators of the minus sector are symmetric in the two points. With positive momenta the scalar condition $h=\bar h$ is met by a spacelike pair for $\mathsf M$ and by a timelike pair for $\mathsf M_\sigma$. The identities \eqref{eq:Aform} and \eqref{eq:Abulkform} hold for arbitrary complex roots $\alpha,\beta,\gamma,\delta$, so the maps are canonical for every sign of the momenta, provided one root is chosen for each $k_{a\,\pm}$. Roots of products such as $\sqrt{k_{1\,+}k_{2\,+}}$ taken on a fixed branch do not have this property. Reversing a single root exchanges the real and the imaginary sections of the scalar image. The other real solutions and their images are listed in \cref{app:othersolutions}.

\subsection{Derivation of the on-shell gauges}
\label[appendix]{app:onshellgauges}
In Cartesian coordinates, the on-shell map
\eqref{eq:onshellAdS} takes the form
\begin{equation}
    T=\frac{u_1^++u_2^-}{2}+\zeta\cosh y,
    \qquad
    X=\frac{u_1^+-u_2^-}{2}+\zeta\sinh y,
    \qquad z=\zeta.
\end{equation}
On the positive-momentum branch, the definition
$e^y=\frac\delta\alpha$ gives
\begin{equation}
    \cosh y
    =\frac{k_{1\,+}+k_{2\,-}}{2\alpha\delta},
    \qquad
    \sinh y
    =\frac{k_{2\,-}-k_{1\,+}}{2\alpha\delta}.
\end{equation}

For the equal-time gauge, we consider a pair
$u_a=(t,x_a)$ with $x_2>x_1$, so that
$u_1^+=t+x_1$ and $u_2^-=t-x_2$. Hence
\begin{equation}
    T-t=-\frac{x_2-x_1}{2}+\zeta\cosh y,
    \qquad
    X=\frac{x_1+x_2}{2}+\zeta\sinh y.
\end{equation}
Imposing $T=t$ gives
\begin{equation}
    z=\zeta=\frac{x_2-x_1}{2\cosh y},
    \qquad
    X=\frac{x_1+x_2}{2}
    +\frac{x_2-x_1}{2}\tanh y,
\end{equation}
which reproduces \eqref{eq:equaltimegaugeAdS}.

For the equal-position gauge, with a pair $u_{1,2}=(t_c\mp R,x)$, we instead have
\begin{equation}
    T-t_c=\zeta\cosh y,
    \qquad
    X-x=-R+\zeta\sinh y.
\end{equation}
The condition $X=x$ gives
\begin{equation}
    z=\zeta=R\operatorname{csch}y,
    \qquad
    T-t_c=R\coth y,
\end{equation}
which reproduces \eqref{eq:equalposgaugeAdS}.
For $y=0$ the gauge condition has no finite solution.

\section{Other solutions}
\label{app:othersolutions}

The matching of the generators in \cref{subsec:matching} has solutions other than the covariant map. Up to the partners described below, four representatives of the solutions are real, with a timelike bulk momentum, when the four momenta have a common sign. They are the covariant map $\mathsf M$, the primed map $\mathsf M'$, and their compositions with the exchange, $\mathsf M_\sigma = \mathsf M\circ\sigma$ and $\mathsf M'_\sigma = \mathsf M'\circ\sigma$. They are listed in \cref{tab:othermaps}. Each solution carries the six bilocal generators to the bulk generators of a spinning particle. Reversing the signs of $\gamma$ and $\delta$ together takes each solution to a partner with $(z,p_z,W)\to-(z,p_z,W)$ and the same $x^\pm$ and $p_\theta$. The rows are related by the exchange $\sigma$ of \cref{eq:diagexchange}, which acts on the roots as $\gamma\leftrightarrow\delta$ and on the separations as $\Delta^-\to-\Delta^-$, and by the reversal of $\gamma$ or $\delta$.

The coordinates $x$, $\bar x$ and $z$ of the coordinate map given in~\cite{deMelloKoch:2018ivk} are also those of $\mathsf M_\sigma$, once $u^+_a$ and $u^-_a$ are read as $u_a$ and $\bar u_a$ and the depth there as $iz$.

\subsection{Images in AdS$_3$}
At $p_\theta=0$ the images of $\mathsf M_\sigma$ and $\mathsf M'_\sigma$ lie on $\Gamma(P,Q)$, the geodesic anchored at the corners, and those of $\mathsf M$ and $\mathsf M'$ lie on $\Gamma(u_1,u_2)$. The four maps differ in which pairs have a real image. For a timelike pair $u_{1,2}=(t_c\mp R,x)$ with positive momenta, $\mathsf M_\sigma$ gives the RT geodesic $T=t_c$, $(X-x)^2+z^2=R^2$ of the spacelike diagonal of the diamond, whose regulated length gives the entropy $\frac c3\log\frac{T_0}{\epsilon}$, the real part of the timelike entanglement entropy. For an equal-time pair $u_{1,2}=(t,x_c\mp R)$, $\mathsf M_\sigma$ has scalar data only in the sectors $(+-+-)$ and $(-+-+)$ of $(k_{1\,+},k_{1\,-},k_{2\,+},k_{2\,-})$, and the image is then the semicircle $X=x_c$, $(T-t)^2+\absv{z}^2=R^2$ at imaginary depth. The map $\mathsf M'_\sigma$ sends an equal-time pair with positive momenta to the real curve $X=x_c$, $(T-t)^2-z^2=R^2$.

The map $\mathsf M'$ has the scalar locus of $\mathsf M$ with the real and imaginary sections exchanged. A timelike pair in the sectors $(++++)$, $(----)$, $(+--+)$ and $(-++-)$, where $K_Q$ and $K_P$ are timelike, goes to the real branches $X=x$, $(T-t_c)^2-z^2=R^2$ of the timelike entanglement entropy. As for the on-shell map, $z<0$ on the branch from the earlier point. An equal-time pair in the sectors $(+-+-)$ and $(-+-+)$ goes to the continuation $T=t$, $(X-x_c)^2-\absv{z}^2=R^2$ of the RT geodesic outside the interval, at imaginary depth.

\subsection{Reversal of the momenta}\label{app:reversal}
Reversing all four momenta exchanges the sectors $(++++)$ and $(----)$, and on these two sheets it reverses the momenta of the image and leaves its position unchanged. With principal roots each root obeys $\sqrt{-k} = i\pts*{\sqrt k}^\ast$, so every product of two roots goes to its negative complex conjugate. For real boundary points and real momenta, the images of bilocal maps then obey
\begin{equation}
		k_{a\,\pm} \to -k_{a\,\pm},\qquad (x^\pm, z, \theta)\to (x^\pm, z, \theta)^\ast,\qquad p_\pm \to -p_\pm,\qquad  (p_z, W, p_\theta) \to -\pts{p_z, W, p_\theta}^\ast\,.\label{eq:momentareversal}
\end{equation}
On the two sheets where the four momenta have a common sign, every quantity is real, and the rule instead reads $(x^\pm, z, \theta)$ unchanged and $(p_\pm, p_z, W, p_\theta) \to -(p_\pm, p_z, W, p_\theta)$. In sectors of mixed sign, the reversal of momenta conjugates the image.

\subsection{de Sitter data}
With real Euclidean data $\bar w_a=w_a^\ast$, $\bar k_a=k_a^\ast$, the roots obey $\gamma=\alpha^\ast$ and $\delta=\beta^\ast$. Reading $(u^+_a,u^-_a,k_{a\,+},k_{a\,-})$ as $(w_a,\bar w_a,k_a,\bar k_a)$ and the bulk variables by \cref{eq:adstods}, $\mathsf M_\sigma$ is the horizon map \cref{eq:mapD} and $\mathsf M'$ is the observer map \cref{eq:mapDperp} with $\theta$ shifted by $\mp\frac{i\pi}{2}$ for $\Re(\frac\beta\alpha) \gtrless 0$, while $\mathsf M_\sigma$ needs no shift.

\subsection{Timelike momentum in de Sitter}\label{app:dStimelike}
A massive particle in $\operatorname{dS}_3$ has a timelike momentum. On real data $\bar L_n = L^\ast_n$, so the matching of the Casimirs allows $\bar h = h^\ast$ and $\bar h = -h^\ast$. Since $W\eta = h + \bar h$ and the bulk momentum has $g^{\mu\nu}p_\mu p_\nu = \eta^2W^2$, the first branch has a spacelike momentum and the second a timelike one. The horizon map lies on the first branch. The map $\mathsf M'_\sigma$ read with real data lies on the second. With $\gamma = \alpha^\ast$ and $\delta = \beta^\ast$ it gives
\begin{equation}
	\begin{gathered}
		\eta = \frac{\Im\pts*{\Delta\alpha\beta}}{2\Im\pts*{\beta\alpha^\ast}},\qquad W = 4i\Im\pts*{\beta\alpha^\ast},\qquad p^0 = 2\pts*{\absv{k_1} + \absv{k_2}},\\
		x = \frac{k_1w_1 + k_2w_2 + \eta\pts*{\absv{k_1} + \absv{k_2}}}{k_1 + k_2},\qquad h = \Delta\alpha\beta,\qquad \bar h = -h^\ast\,.
	\end{gathered}\label{eq:dStimelike}
\end{equation}
The point is real with $\bar x = x^\ast$, and $\eta^2W^2 = -4\pts*{\Im h}^2 < 0$. The spin pair is imaginary, with $p_\theta = -2i\Re\pts*{\Delta\alpha\beta}$ and $\theta = -2i\Re\tan^{-1}\frac\beta\alpha$ from \cref{eq:familyI} with $\delta\to-\delta$. Hence $h - \bar h = ip_\theta$ is real and so is $i\theta$, as $\theta$ is in $\operatorname{AdS}_3$, while on the branch of the horizon map $\theta$ is a rapidity. The scalar slice is $\Re\pts*{\Delta\alpha\beta} = 0$, which for the real pair of \cref{subsubsec:imagesmapD} is $k_1k_2 < 0$. There the horizon map has $p_\theta \neq 0$. The image of $\mathsf M'_\sigma$ on this slice is the curve \cref{eq:dScurve} at
\begin{equation}
	\eta = \frac{R}{\cos\arg k_1},\qquad x_\perp = R\tan\arg k_1\,.
\end{equation}
The horizon map is scalar for $k_1k_2 > 0$ and has its image on the same curve, so the two branches reach \cref{eq:dScurve} from the two signs of $k_1k_2$.

\section{The bulk point as a M\"obius map}\label{app:mobius}
This appendix characterizes the scalar image of $\mathsf M$ by the cut of its null cone on the boundary, which gives a second derivation of its position on $\Gamma(u_1, u_2)$ and of the corner rapidity.

\begin{figure}[htbp]
	\centering
	\begin{minipage}[c]{.55\textwidth}\centering
		\begin{tikzpicture}[x={(1.8cm,0cm)},y={(0.65cm,0.49cm)},z={(0cm,1.8cm)}]
			\def\Xo{0.4621}\def\zo{0.8868}
			\fill[figfloor] (-1.6,-1.5,0)--(1.6,-1.5,0)--(1.6,1.5,0)--(-1.6,1.5,0)--cycle;
			\fill[figshade] (-1,0,0)--(0,1,0)--(1,0,0)--(0,-1,0)--cycle;
			\draw[black!60] (-1,0,0)--(0,1,0)--(1,0,0)--(0,-1,0)--cycle;
			\draw[figB,line width=.9pt] plot[domain=-1:1,samples=50] ({\Xo+\zo*sinh(\x)},{\zo*cosh(\x)},0);
			\foreach \s in {-1.0,0.25,1.0}{
				\draw[figB,dash pattern=on 2.4pt off 1.5pt,line width=.5pt] (\Xo,0,\zo)--({\Xo+\zo*sinh(\s)},{\zo*cosh(\s)},0);
			}
			\draw[figB,dash pattern=on 2.4pt off 1.5pt,line width=.8pt] (\Xo,0,\zo)--(0,1,0);
			\draw[very thick,figO] plot[domain=0:180,samples=60] ({cos(\x)},0,{sin(\x)});
			\foreach \s in {-1.0,0.25,1.0}{
				\draw[figT,line width=.5pt] ({\Xo+\zo*sinh(\s)},{-\zo*cosh(\s)},0)--(\Xo,0,\zo);
			}
			\draw[figT,line width=.8pt] (0,-1,0)--(\Xo,0,\zo);
			\draw[figT,line width=.9pt] plot[domain=-1:1,samples=50] ({\Xo+\zo*sinh(\x)},{-\zo*cosh(\x)},0);
			\node[figsample] at (\Xo,0,\zo) {}; \node[figlab,above right,inner sep=2pt] at (\Xo,0,\zo) {$X$};
			\node[figpt] at (-1,0,0) {}; \node[figlab,below left] at (-1,0,0) {$u_1$};
			\node[figpt] at (1,0,0) {};  \node[figlab,below right] at (1,0,0) {$u_2$};
			\node[figcorner] at (0,1,0) {};  \node[figlab,anchor=north,inner sep=3pt] at (0,1,0) {$P$};
			\node[figcorner] at (0,-1,0) {}; \node[figlab,anchor=north,inner sep=3.5pt] at (0,-1,0) {$Q$};
			\draw[figaxis] (1.6,-1.5,0)--(1.95,-1.5,0) node[right,figlab]{$X$};
			\draw[figaxis] (1.6,1.5,0)--(1.6,1.9,0) node[above,figlab]{$T$};
			\draw[figaxis] (-1.6,-1.5,0)--(-1.6,-1.5,0.6) node[above,figlab]{$z$};
		\end{tikzpicture}
	\end{minipage}\hfill
	\begin{minipage}[c]{.43\textwidth}\centering
		\begin{tikzpicture}[scale=1.42]
			\draw[figaxis] (-1.85,0)--(1.95,0) node[right,figlab]{$x$};
			\draw[figaxis] (0,-1.98)--(0,2.08) node[above,figlab]{$t$};
			\fill[figshade] (-1,0)--(0,1)--(1,0)--(0,-1)--cycle;
			\draw[black!60] (-1,0)--(0,1)--(1,0)--(0,-1)--cycle;
			\begin{scope}
				\clip (-1.75,-1.88) rectangle (1.75,1.88);
				\foreach \th/\se in {0/1,0.6640/0.7477,-0.6640/0.7477}{
					\draw[figB,line width=.7pt] plot[domain=-1.7:1.7,samples=60] ({\th+\se*sinh(\x)},{\se*cosh(\x)});
					\draw[figT,line width=.7pt] plot[domain=-1.7:1.7,samples=60] ({\th+\se*sinh(\x)},{-\se*cosh(\x)});
				}
			\end{scope}
			\draw[very thick] (-1,0)--(1,0);
			\foreach \th in {0,0.6640,-0.6640}{
				\node[figsample] at (\th,0) {};
			}
			\node[figpt] at (-1,0) {}; \node[figlab,below left] at (-1,0) {$u_1$};
			\node[figpt] at (1,0) {};  \node[figlab,below right] at (1,0) {$u_2$};
			\node[figcorner] at (0,1) {};  \node[figlab,anchor=north west,inner sep=1pt] at (0.04,0.79) {$P$};
			\node[figcorner] at (0,-1) {}; \node[figlab,anchor=south west,inner sep=1pt] at (0.04,-0.79) {$Q$};
			\node[figlab,anchor=south,inner sep=1.5pt] at (1.061,1.88) {$-0.8$};
			\node[figlab,anchor=south,inner sep=1.5pt] at (1.592,1.88) {$0$};
			\node[figlab,anchor=west,inner sep=1.5pt] at (1.75,1.32) {$0.8$};
			\draw[figaxis] (-1.5,-0.78)--(-1.2,-0.48) node[right,figlab,inner sep=1pt]{$u^+$};
			\draw[figaxis] (-1.5,-0.78)--(-1.8,-0.48) node[left,figlab,inner sep=1pt]{$u^-$};
		\end{tikzpicture}
	\end{minipage}
	\par\vspace{4pt}
	\begin{minipage}[t]{.55\textwidth}\centering
		\figpaneltext{a}{the null cone of a bulk point}
	\end{minipage}\hfill
	\begin{minipage}[t]{.43\textwidth}\centering
		\figpaneltext{b}{cuts of three bulk points}
	\end{minipage}
	\caption{The M\"obius map of a bulk point, for an equal-time pair. (a) The null cone of a point $X$ of $\Gamma(u_1,u_2)$ (orange) cuts the boundary along the graph $u^+=M_X(u^-)$, the future cone along the branch through $P$ (blue, generators dashed) and the past cone along the branch through $Q$ (teal).  (b) The cuts on the boundary for three points of the geodesic, those with $\bar y=y=-0.8$, $0$ and $0.8$ in \cref{eq:generalpair}; the dots are the projections of the points. The values of $y$ label the branches through $P$, and the branch of each cut through $Q$ is its reflection in $t=0$. Every cut passes through $P$ and $Q$. In the plotted coordinates, $\dif tx = \tanh y$ at $Q$ and $\dif tx = -\tanh y$ at $P$.}
	\label{fig:mobius}
\end{figure}
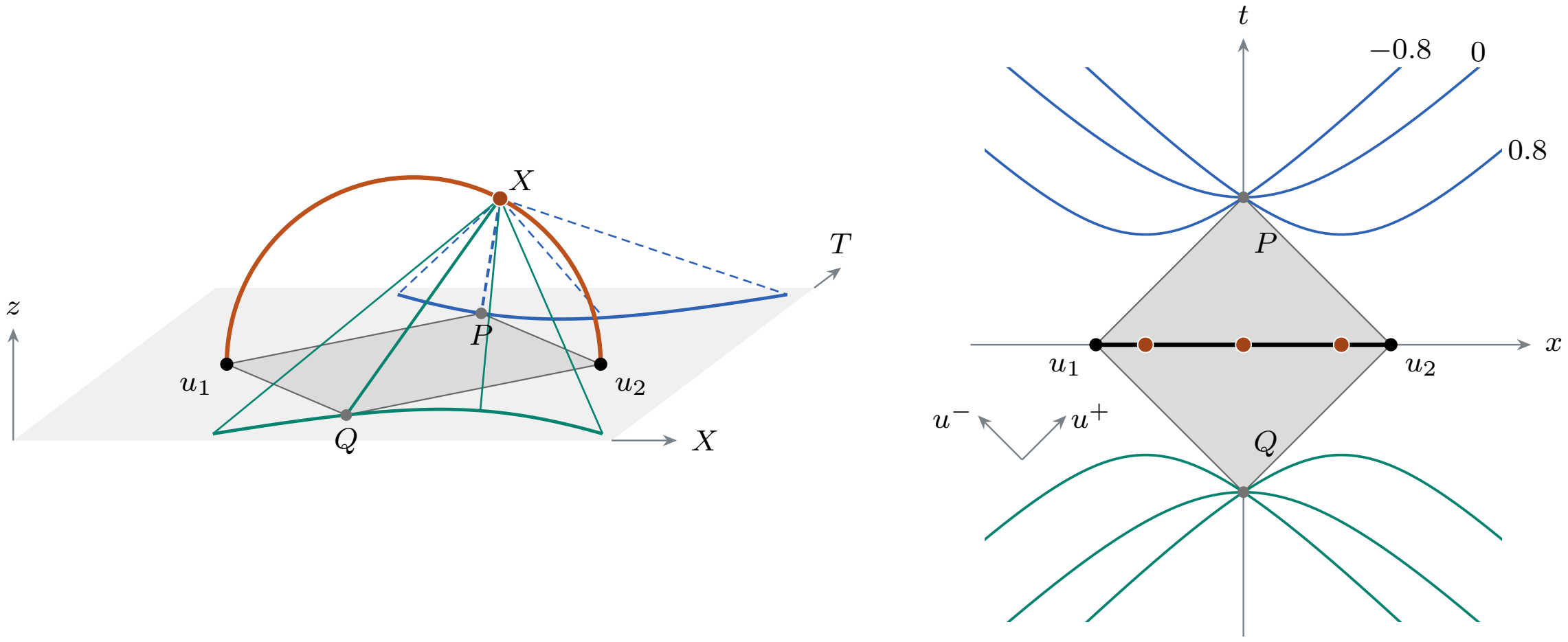

The null cone of a point $X = (x^\pm, z)$ with $z\neq 0$ cuts the boundary along the graph $u^+ = M_X(u^-)$ (\cref{fig:mobius}), where
\begin{equation}
	M_X(v) = x^+ - \frac{z^2}{x^- - v},\qquad \partial_v M_X(v) = -\frac{z^2}{(x^- - v)^2}\,.
\end{equation}
For a quadratic chiral vector field $\xi(u)\partial_u$, let $L(\xi)$ and $\bar L(\xi)$ be its charges in the two chiralities. The scalar bulk generators at $X$ obey
\begin{equation}
	L(\xi) = -\bar L(M^\ast_X\xi)\,,\label{eq:chargeMobius}
\end{equation}
where 
\begin{equation}
	(M^\ast_X\xi)(v) = \frac{\xi(M_X(v))}{\partial_v M_X(v)}\,.
\end{equation}
A boundary covector $\kappa$ at $v$ pushes forward to $\frac{\kappa}{\partial_v M_X(v)}$. To match the charges endpoint by endpoint, each minus covector must push forward to the negative of the paired plus covector. For the pairing of $\mathsf M$ this gives
\begin{equation}
	\begin{aligned}
		M_X(u^-_1) &= u^+_2,\qquad \partial_v M_X (u^-_1) = -\frac{k_{1\,-}}{k_{2\,+}}\,,\\
		M_X(u^-_2) &= u^+_1,\qquad \partial_v M_X (u^-_2) = -\frac{k_{2\,-}}{k_{1\,+}}\,.
	\end{aligned}\label{eq:MobiusConditions}
\end{equation}

The two values imply that $X$ is null separated from $P$ and from $Q$, so $X \in G(P, Q)$. One of the derivative conditions then fixes the point on that curve. The value and derivative at $u^-_1$ give 
\begin{equation}
	z^2 = \frac{k_{1\,-}}{k_{2\,+}}(x^- - u^-_1)^2,\qquad x^+ = u^+_2 + \frac{k_{1\,-}}{k_{2\,+}}(x^- - u^-_1)\,, 
\end{equation}
and the value at $u^-_2$ gives
\begin{equation}
	x^- - u^-_1 = \frac{k_{2\,+}\Delta^+\Delta^-}{k_{2\,+}\Delta^+ - k_{1\,-}\Delta^-},\qquad x^+ - u^+_2 =  \frac{k_{1\,-}}{k_{2\,+}}(x^- - u^-_1),\qquad z^2 = \frac{k_{1\,-}}{k_{2\,+}}(x^- - u^-_1)^2\,.
\end{equation}
This determines the point up to the sign of $z$, the radial sheet, whenever the denominator is nonzero. On the scalar slice of the covariant map, the denominator is $\frac{\beta\Delta^+ W}{2\delta}$, so the point is determined wherever $W\neq 0$. The remaining derivative, at $u^-_2$, is a condition on the bilocal rather than on the point. Every M\"obius map obeys
\begin{equation}
	\partial_v M(v_1)\partial_v M(v_2)(v_1 - v_2)^2 = \pts*{M(v_1) - M(v_2)}^2\,.
\end{equation}
At $v_{1,2} = u^-_{1,2}$, the RHS is $\pts*{\Delta^+}^2$. So the two derivatives in \cref{eq:MobiusConditions} are compatible exactly when
\begin{equation}
	k_{1\,-}k_{2\,-}\pts*{\Delta^-}^2 = k_{1\,+}k_{2\,+}\pts*{\Delta^+}^2\,,
\end{equation}
which is equivalent to $\bar h^2 = h^2$. This relation has the two branches $h = \pm \bar h$.  The scalar slice of the covariant map, $p_\theta = h-\bar h = 0$, is the branch $h = \bar h$. \Cref{eq:MobiusConditions} also gives the corner rapidity directly, 
\begin{equation}
	y = \frac12\log\pts*{-\partial_v M_X(u^-_2)}\,,
\end{equation}
on the chosen branch. The map $\mathsf M_\sigma$ uses the pairing $M_X(u^-_a) = u^+_a$.

\section{The spinning particle from the embedding space}

\label{app:embeddingSpin}

We derive the classical bulk generators \eqref{eq:bulkconformalgen} from the embedding-space description of the higher-spin field, following \cite{deMelloKoch:2018ivk}. The reduction is performed on a regular complexified chart, after which a real form is selected. We set the AdS radius to unity and reserve $(x^+,x^-,z)$ for the final canonical coordinates.

\subsection{Embedding constraints}
Write the generating function of the tensor fields as $H(X;Y)$ on $\mathbb R^{2,2}$, where $Y^A$ is an auxiliary polarization vector. With canonical momenta $P_A$ and $K_A$ conjugate to $X^A$ and $Y^A$, respectively, the isometry charges are
\begin{equation}
J_{AB}=X_AP_B-X_BP_A+Y_AK_B-Y_BK_A .
\end{equation}
The classical constraints are
\begin{equation}
\begin{aligned}
T_1&=X\cdot P+Y\cdot K, & T_2&=X\cdot K,\\
T_3&=K\cdot K, & T_4&=P\cdot K,
\end{aligned}
\qquad T_i=0 .
\label{eq:embSpinConstraints}
\end{equation}
They generate joint rescalings, tangentiality, and the classical counterparts of the trace and divergence conditions. Their only nonzero independent brackets are $\{T_1,T_3\}=2T_3$, $\{T_1,T_4\}=2T_4$ and $\{T_2,T_4\}=T_3$. Thus they are first class. The gauges $X^2=-1$ and $X\cdot Y=0$ fix the flows of $T_1,T_2$ locally, since the bracket matrix of $(X^2+1,X\cdot Y)$ with $(T_1,T_2)$ is $\operatorname{diag}(-2,-1)$ on the section. All the constraints are invariant under the ambient isometries.

\subsection{Reduction to intrinsic variables}
Use the Poincar\'e section \eqref{eq:PoincareAdS3embedding}, temporarily denoting its coordinates by $\xi^\mu=(\xi^+,\xi^-,Z)$, and write $Y^A=v^\mu\partial_\mu X^A$. The induced metric is $g_{\mu\nu}=Z^{-2}\eta_{\mu\nu}$, with $\eta^{+-}=\eta^{-+}=-2$ and $\eta^{zz}=1$. The pullback of the Liouville form gives
\begin{equation}
\begin{gathered}
P\cdot \dx X+K\cdot \dx Y=p_\mu \dx \xi^\mu+q_\mu \dx v^\mu,\\
q_\mu=K\cdot\partial_\mu X,\qquad
p_\mu=P\cdot\partial_\mu X+v^\nu K\cdot\partial_\mu\partial_\nu X .
\end{gathered}
\label{eq:embSpinLiouville}
\end{equation}
Here $T_2=0$ implies $K^A=Z^2\eta^{\mu\nu}q_\nu\partial_\mu X^A$, while $T_1=0$ fixes $X\cdot P=-Y\cdot K$. Since $K\cdot\partial_\rho\partial_\mu X=q_\tau\Gamma^\tau_{\rho\mu}$ and
\begin{equation}
\Gamma^\tau_{\rho\mu}=-\frac{1}{Z}
\left(\delta^\tau_\rho\delta^z_\mu+\delta^\tau_\mu\delta^z_\rho
-\eta_{\rho\mu}\eta^{\tau z}\right),
\end{equation}
the remaining constraints reduce to
\begin{equation}
\begin{aligned}
T_3&=Z^2q^2,\\
T_4&=Z^2q\cdot p-Z^2q^\mu v^\rho q_\tau\Gamma^\tau_{\rho\mu}
=Z^2q\cdot p+Zq^2v^z .
\end{aligned}
\label{eq:embSpinReducedConstraints}
\end{equation}
Contractions of intrinsic momenta in what follows use the flat metric $\eta_{\mu\nu}$. For $Z\ne0$, one may therefore replace $T_3,T_4$ by $\frac{q^2}{2}$ and $q\cdot p$, whose flows are
\begin{equation}
\delta v^\mu=bq^\mu+cp^\mu,\qquad
\delta\xi^\mu=cq^\mu,\qquad
\delta q_\mu=\delta p_\mu=0.
\label{eq:embSpinGaugeFlow}
\end{equation}
In particular, $j=q_\mu v^\mu$ is gauge invariant on $q^2 = q\cdot p =0$.

\subsection{The canonical spin pair}
For real timelike momentum, $p^2=-W^2<0$, the plane orthogonal to $p$ is spacelike, so a nonzero null polarization must be complex. The equations $q^2=q\cdot p=0$ give
\begin{equation}
(q_+,q_-,q_z)=q_+(1,\zeta_q^2,-2\zeta_q),\qquad
\zeta_q=\frac{-p_z\pm iW}{2p_+},
\end{equation}
where $W^2=4p_+p_--p_z^2$. Choose the root $2p_+\zeta_q+p_z=iW$, so that
\begin{equation}
\frac{q_-}{q_z}=\frac{p_z-iW}{4p_+},\qquad
\frac{q_+}{q_z}=\frac{p_z+iW}{4p_-}.
\label{eq:embSpinRatios}
\end{equation}
The gauge $v^+=v^-=0$ fixes both flows in \eqref{eq:embSpinGaugeFlow}, since the determinant of their action on $(v^+,v^-)$ is $q^+p^--q^-p^+=-2iWq_z$. We restrict to $Wq_z\ne0$. Then $j=q_zv^z$ and the remaining internal one-form is $q_z\dx v^z$.

On either real timelike momentum sheet take $\kappa=2\sqrt{|p_+|}\sqrt{|p_-|}>0$, with a local analytic extension on the complex chart. Define
\begin{equation}
\widehat q=-\frac{q_z}{\kappa}=e^{i\theta},\qquad
p_\theta=-ij,\qquad
x^\pm=\xi^\pm+\frac{j}{2p_\pm},\qquad z=Z.
\label{eq:embSpinCanonical}
\end{equation}
Indeed, $q_z \dx v^z=\dx j-j \dx\,\log\kappa+p_\theta \dx \theta$ and
$\dx\,\log\kappa=\tfrac12\pts*{\frac{\dx p_+}{p_+} + \frac{\dx p_-}{p_-}}$. The shift in $x^\pm$ absorbs the extra terms, giving the exact identity
\begin{equation}
p_\mu \dx \xi^\mu+q_z\dx v^z
=p_+\dx x^++p_-\dx x^-+p_z\dx z+p_\theta \dx \theta .
\label{eq:embSpinFinalLiouville}
\end{equation}
Thus $\{\theta,p_\theta\}=1$, with $\{q_z,p_\theta\}=iq_z$.

\subsection{Reduction of the isometry charges}
The tangent lift of a Killing vector $\mathcal K$ acts by $\delta\xi^\mu=\mathcal K^\mu$ and $\delta v^\mu=v^\nu\partial_\nu\mathcal K^\mu$. Contracting \eqref{eq:embSpinLiouville} with this lift yields the ambient moment map on the section,
\begin{equation}
J[\mathcal K]=p_\mu\mathcal K^\mu+q_\mu v^\nu\partial_\nu\mathcal K^\mu .
\label{eq:embSpinMomentMap}
\end{equation}
Since the charges preserve the constraints, they may be evaluated in the gauge $v^+=v^-=0$. The three unbarred Killing vectors are $\partial_+$, $\xi^+\partial_++\tfrac12Z\partial_Z$, and $(\xi^+)^2\partial_++\xi^+Z\partial_Z+Z^2\partial_-$. Their charges, using \eqref{eq:embSpinRatios}, are
\begin{equation}
\begin{aligned}
L_{-1}&=p_+,\\
L_0&=p_+\xi^++\tfrac12Zp_z+\tfrac12j,\\
L_1&=p_+(\xi^+)^2+\xi^+Zp_z+Z^2p_-
+j\xi^++\frac{Zj}{2p_+}(p_z-iW).
\end{aligned}
\label{eq:embSpinIntermediateCharges}
\end{equation}
Inserting \eqref{eq:embSpinCanonical} gives $L_0=p_+x^++\frac12 zp_z$. The terms involving $j$ in $L_1$ complete the shifted orbital terms, leaving
\begin{equation}
    -\frac{j^2 + 2iWzj}{4p_+} = \frac{p_\theta^2 + 2Wz p_\theta}{4p_+}\,.
\end{equation}
This reproduces \eqref{eq:bulkconformalgen}; the barred sector follows by $+\leftrightarrow-$ and $W\to-W$, as follows from the opposite signs in \eqref{eq:embSpinRatios}.

\subsection{Real form}
In the reduced complex variables an antiholomorphic involution is
\begin{equation}
(x^\mu,p_\mu,\widehat q,p_\theta)\longmapsto
\left((x^\mu)^*,p_\mu^*,\frac{1}{\widehat q^*},p_\theta^*\right).
\label{eq:embSpinRealInvolution}
\end{equation}
Its fixed locus has real $x^\mu,p_\mu,p_\theta$ and $|\widehat q|=1$. In the above gauge this means $|q_z|=\kappa$, $j^*=-j$ and $\operatorname{Im}\xi^\pm=-\frac{p_\theta}{2p_\pm}$. Since $\dx \theta=\frac{\dx\widehat q}{i\widehat q}$, the involution conjugates \eqref{eq:embSpinFinalLiouville}; its fixed locus carries the real canonical form, with internal phase space $T^*S^1$. The six charges are real there and their Hamiltonian flows preserve this real form on the regular chart.

\subsection{de Sitter real form}
In $\mathbb R^{1,3}$ the gauge is $X^2=+1$, with the same ambient constraints. The $\operatorname{dS}$ bulk variables are $(x,\bar x,\eta;p,\bar p,-p^0)$ of \cref{subsec:dSconv}. On the real spacelike branch, $W^2=4 p\bar p-(p^0)^2>0$; the plane orthogonal to the momentum is Lorentzian and admits real null polarizations. The continuation of the spin pair is
\begin{equation}
(\theta,p_\theta)_{\rm AdS}\longmapsto(-i\theta,ip_\theta)_{\rm dS},
\end{equation}
which preserves $p_\theta \dx\theta$ and gives \eqref{eq:dSbulkconformalgen}. With $\bar p=p^*$ the continued ratios in \eqref{eq:embSpinRatios} are conjugate. On the component $q_\eta<0$, take
\begin{equation}
q_\eta=-2\absv{p}e^\theta,\qquad j=q_\eta v^\eta=-p_\theta\in\mathbb R.
\end{equation}
Then $\widehat q=e^\theta>0$ and $\theta\in\mathbb R$ is a rapidity, rather than a compact angle. The spin one-form follows again from $q_\eta \dx v^\eta=\dx j-j\dx\,\log(2\absv p)+p_\theta \dx\theta$, with the extra terms absorbed by the conjugate position shifts. The internal real phase space is locally $T^*\mathbb R$, and the continued charges obey $\bar L_n=L_n^*$. The reality conditions for the boundary data and the two real maps are given in \cref{eq:dSreality,eq:mapD,eq:mapDperp}.

\section{The change of variables beyond leading order}
\label{app:quantumcorrection}

The classical canonical transformation of \cref{app:construction}
can be compared with the quantum Casimir on a positive-momentum
chiral chart. Consider two constituents of weight $j$ with the
momentum-space generators \cref{eq:generatorsweightj}, and let
$\hat L_n$ denote the sum of their generators. Set
\begin{equation}
    K=k_1+k_2,\qquad \lambda=\frac{k_2}{K}=\sin^2 b,
    \qquad a=1-j,
\end{equation}
where $b$ is the angle of \cref{eq:Achiral}. The chain rule gives
\begin{equation}
 \partial_{k_1}=\partial_K-\frac\lambda K\partial_\lambda,\qquad   \partial_{k_2}=\partial_K+\frac{1-\lambda}{K}\partial_\lambda\,.
\end{equation}
The symmetrized chiral Casimir is therefore
\begin{equation}
\begin{aligned}
    \hat C&=\frac12\pts*{\hat L_{-1}\hat L_1+\hat L_1\hat L_{-1}}
             -\hat L_0^2\\
    &=-\lambda(1-\lambda)\partial_\lambda^2
       -2a(1-2\lambda)\partial_\lambda+2a(2a-1).
\end{aligned}
\label{eq:FquantumCasimir}
\end{equation}
In terms of $2b$, this becomes
\begin{equation}
    \hat C=-\partial_{2b}^2-(4a-1)\cot(2b)\,\partial_{2b}
             +2a(2a-1).
\end{equation}
Writing a wavefunction as
\begin{equation}
    f(b) = (\sin 2b)^{-\frac{4a-1}{2}}\psi(b)
\end{equation}
removes the first derivative.
The resulting operator on $\psi$ is
\begin{equation}
    \hat C_{\rm red}=-\partial_{2b}^2
       +\frac{(2j-1)^2-\frac14}{\sin^2(2b)}-\frac14.
\label{eq:FquantumPotential}
\end{equation}
Thus, in addition to the classical angular momentum squared,
the quantum Casimir contains an internal angular potential.
For a representation of quantum weight $h_{\rm q}$,
\begin{equation}
    \pts*{-\partial_{2b}^2
       +\frac{(2j-1)^2-\frac14}{\sin^2(2b)}}\psi
    =\pts*{h_{\rm q}-\frac12}^2\psi.
\end{equation}
Comparison with the classical Casimir $h^2$ gives the
semiclassical identification $h_{\rm cl}\leftrightarrow
h_{\rm q}-\frac12$ on the branch of large positive weights.
Applying it to both chiralities yields
\begin{equation}
    Wz\leftrightarrow\Delta-1,\qquad
    p_\theta\leftrightarrow s,
\label{eq:Fweightshift}
\end{equation}
where $\Delta=h_{\rm q}+\bar h_{\rm q}$ and
$s=h_{\rm q}-\bar h_{\rm q}$. This is a comparison of the
shifted Casimir with its semiclassical counterpart, not a
shift of the weights that enter the expectation values of the
charges of a state, such as those of the local quench studied in~\cite{PaperII}. In particular, the
classical momentum change of variables alone is not an exact
operator intertwiner for the full bilocal field. This does not
preclude the exact map for an individual scalar family constructed
in \cref{subsec:scalarfamilyexactmap}.

\section{Spinning images}\label{app:spinning}
At nonzero spin the canonical position $(x^\pm, z)$ is not a covariant point. The covariant datum of a spinning bilocal is the worldline of its charges~\cite{PaperII}. Every isometry and every identification acts on this worldline geometrically at every spin, and the equivariant point $X_c$ of \cref{app:equivariant} is its crossing with $G(P,Q)$.

\subsection{Canonical position}
With $\sets{x^\pm, p_\pm} = \sets{z, p_z} = 1$, the brackets of $(x^\pm, z)$ with $L_{-1}$ and $L_0$ of \cref{eq:bulkconformalgen} are the Killing vectors at every spin. The brackets with $L_1$ are
\begin{equation}
	\begin{gathered}
		\sets{x^+, L_1} = \pts{x^+}^2 + \frac{p_\theta\sq*{\pts{p^2_z - W^2}z - Wp_\theta}}{4Wp^2_+}\,,\\
		\sets{x^-, L_1} = z^2 + \frac{zp_\theta}{W},\qquad
		\sets{z, L_1} = x^+z - \frac{zp_zp_\theta}{2Wp_+}\,,
	\end{gathered}\label{eq:canonicalL1}
\end{equation}
and those with $\bar L_n$ follow from $+\leftrightarrow -$ and $W\to -W$. Every extra term is proportional to $p_\theta$. The translations, the dilatation and the boost therefore move the canonical position as a point at every spin, while the special conformal transformations do so only at $p_\theta = 0$. For $p_\theta \neq 0$ and a generic transformation that involves $L_1$ or $\bar L_1$, the canonical position of the transformed bilocal is not the transformed canonical position. A rotation of global $\operatorname{AdS}_3$ about its centre, which defines the conical defect by an identification, is such a transformation, so for $p_\theta\neq0$ this identification does not relate the canonical points of a bilocal and of its image. The dilatation that defines the compact BTZ black hole involves only $L_0$ and $\bar L_0$, and it relates the canonical points at every spin. Both identifications are studied in~\cite{PaperII}.

\subsection{Equivariant position}\label{app:equivariant}
At nonzero $p_\theta$, a special conformal transformation of the canonical coordinates $(x^\pm , z)$ contains spin-dependent terms. For a spacelike pair on a regular, real common-sign sheet, $h\bar h>0$. Define $X_c = (x^\pm_c, z_c)$ at positive depth as
\begin{equation}
	x^\pm_c = x^\pm \mp \frac{p_z p_\theta}{2Wp_\pm},\qquad z^2_c = z^2 - \frac{p^2_\theta}{W^2} = \frac{4h\bar h}{W^2}\,.\label{eq:Xc}
\end{equation}
The Poisson brackets of $X_c$ with the six generators are the $\operatorname{AdS}$ Killing vectors evaluated at $X_c$,
\begin{equation}
	\begin{gathered}
		\sets{x^+_c, L_{-1}} = 1,\qquad \sets{x^+_c, L_0} = x^+_c,\qquad \sets{x^+_c, L_1} = \pts{x^+_c}^2\,,\\
		\sets{x^-_c, L_1} = z^2_c,\qquad \sets{z_c, L_0} = \frac12 z_c,\qquad \sets{z_c, L_1} = x^+_c z_c\,,
	\end{gathered}
\end{equation}
with barred versions of the above obtained by $+\to -$ on the RHS, and all other brackets vanishing. The components of this equivariant position have the bracket
\begin{equation}
	\sets{x^+_c, x^-_c} = -\frac{2p_zp_\theta}{W^3}\,.\label{eq:Xcbracket}
\end{equation}
\Cref{eq:Xc} cancels the spin terms in \cref{eq:allspincanonicalfactors}. Consequently, $x^\pm_c = u^\pm_1 + f\Delta^\pm$ and 
\begin{equation}
	(x^+_c - u^+_1)(x^-_c - u^-_2) = (x^+_c - u^+_2)(x^-_c - u^-_1) = z^2_c\,.
\end{equation}
Thus $X_c$ remains on $G(P, Q)$ at every spin. On the physical spacelike sheet it is also the scalar image of the same endpoints with $k_{a\,\pm} \to \pts*{\frac{\bar h}{h}}^{\pm\frac12}k_{a\,\pm}$. This rescaling equalizes the two weights and preserves $f$ and $W$. For a timelike pair on a real common-sign sheet, $h\bar h< 0$, so the analogous algebraic construction has no real depth.

\section{Containment of the canonical image}
\label{app:containment}

Consider the equal-time pair $u^+_{1,2}=\mp R$
in the plus sector and $u^-_{1,2}=\pm R$ in the minus
sector, with positive roots. Defining
$D_\pm=p_\pm(\alpha\gamma+\beta\delta)>0$,
the covariant map $\mathsf M$ of \cref{eq:mapR} gives
\begin{equation}
\begin{aligned}
    (R-x^+)D_+
    &=R\pts*{
        2\alpha^3\gamma+\alpha^2\beta\delta
        +\alpha\beta^2\gamma+\beta\gamma^2\delta
        -\alpha\gamma\delta^2
    },\\
    (x^++R)D_+
    &=R\pts*{
        2\beta^3\delta+\alpha^2\beta\delta
        +\alpha\beta^2\gamma+\alpha\gamma\delta^2
        -\beta\gamma^2\delta
    },\\
    (x^-+R)D_-
    &=R\pts*{
        2\alpha\gamma^3+\alpha^2\beta\delta
        +\beta\gamma^2\delta+\alpha\gamma\delta^2
        -\alpha\beta^2\gamma
    },\\
    (R-x^-)D_-
    &=R\pts*{
        2\beta\delta^3+\alpha\beta^2\gamma
        +\beta\gamma^2\delta+\alpha\gamma\delta^2
        -\alpha^2\beta\delta
    }.
\end{aligned}
\label{eq:containmentpolynomials}
\end{equation}
If either of the first two expressions is negative,
the magnitude of its negative term exceeds both
$\alpha^2\beta\delta$ and $\alpha\beta^2\gamma$.
The remaining two expressions are therefore positive.
Consequently,
\begin{equation}
    |x^+|\leq R
    \qquad\text{or}\qquad
    |x^-|\leq R
\end{equation}
at arbitrary spin.

With principal roots, simultaneous reversal of all four
momenta leaves the canonical position invariant.
Translations, boosts and dilatations act geometrically
on the canonical coordinates. The result therefore
extends to any spacelike pair with momenta of a common
sign. With the endpoints ordered such that
$\Delta^+>0>\Delta^-$,
\begin{equation}
    u_1^+\leq x^+\leq u_2^+
    \qquad\text{or}\qquad
    u_2^-\leq x^-\leq u_1^-.
    \label{eq:canonicalcontainment}
\end{equation}
The bounds on the slices $T=t$ and $X=x_c$ in the third statement of \cref{subsec:imageswedge} hold for the canonical position at strictly positive momenta, and both are sharp. Take $t=x_c=0$ and $R=1$, with the angles $b_\pm\in(0,\frac\pi2)$, $\varphi$ and $\theta$ of \cref{eq:bAngles,eq:angleparametrization}, and define
\begin{equation}
	\varpi\equiv-\frac{\sin\theta}{\sin\varphi}\,,\qquad \varkappa\equiv\cos\varphi\,,\qquad \hat y\equiv\frac12\log\frac{p_+}{p_-}\,,\qquad \hat s\equiv \frac{p_\theta}{W}\,,
\end{equation}
so that $\absv\varpi<1$ and $\cos\theta>\absv\varkappa$. Inserting the roots in \cref{eq:mapR} gives, at every spin,
\begin{equation}
	\begin{gathered}
		\hat s=\sinh\hat y\cos\theta+\varpi\varkappa\cosh\hat y\,,\qquad z=\cosh\hat y\cos\theta+\varpi\varkappa\sinh\hat y\,,\\
		T=\varkappa\hat s\sinh\hat y\,,\qquad X=\varpi-\varkappa\hat s\cosh\hat y\,,\qquad z^2=1-\varpi^2+\hat s^2\,,
	\end{gathered}
\end{equation}
with $z>0$. On the slice $T=0$ one of $\varkappa$, $\hat s$ and $\hat y$ vanishes. If $\varkappa=0$ or $\hat s=0$, then
\begin{equation}
    X = \varpi,\qquad z^2\geq1-\varpi^2\geq1-\absv X\,.
\end{equation}
If $\hat y=0$, then
\begin{equation}
 \hat s=\varpi\varkappa,\qquad X=-\sin\theta\sin\varphi,\qquad z^2=1-\sin^2\theta\geq1-\absv X\,,
\end{equation}
because $\absv{\sin\theta}<\sin\varphi$. The bound is approached as $\absv{\sin\theta}\to\sin\varphi$, where one of the roots tends to zero. On the slice $X=0$ one has $\varpi=\varkappa\hat s\cosh\hat y$, and the relations above give
\begin{equation}
	\hat s\cosh\hat y\pts{1-\varkappa^2}=z\sinh\hat y\,,\qquad z^2-1=\hat s^2-\varpi^2=\hat s\sinh\hat y\cos\theta\,,\qquad \absv T=\absv\varkappa\hat s\sinh\hat y\,.
\end{equation}
The first relation shows that $\hat s\sinh\hat y\geq0$, and then $z^2-1\geq\absv\varkappa\hat s\sinh\hat y=\absv T$, with equality only at $T=0$. For $0<T<1$ the bound is approached as the roots tend to 
\begin{equation}
    (\alpha,\beta,\gamma,\delta)=\pts*{(1+T)^{-\frac12},\,0,\,\sqrt{\frac T{1-T}},\,1}\,,
\end{equation}
where $x^+=x^-=T$ and $z^2=1+T$, and for $-1<T<0$ with the momenta of the two points interchanged. Restoring the scale and the centre,
\begin{equation}
	T=t:\quad z^2\geq R\pts{R-\absv{X-x_c}}\,,\qquad\qquad X=x_c:\quad z^2\geq R\pts{R+\absv{T-t}}\,.\label{eq:slicebounds}
\end{equation}
On the slice $X=x_c$ the wedge \cref{eq:entanglementwedge} requires $z\leq R-\absv{T-t}$, so its only common point with the canonical image is the top of the RT geodesic.

\section{Bilocals connecting two intervals}\label{app:connectedwedge}
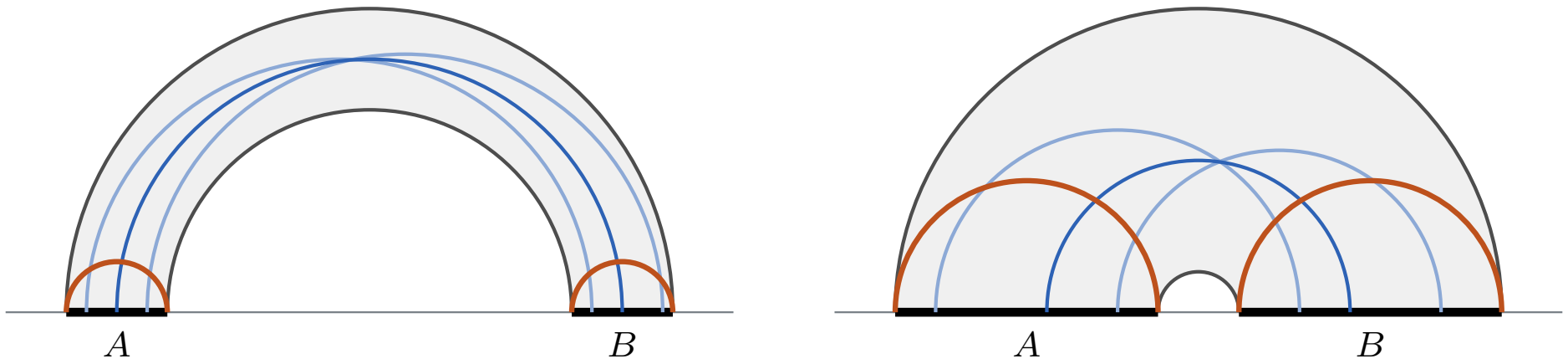
\begin{figure}[htbp]
	\centering
	\begin{tikzpicture}[scale=0.8]
		\begin{scope}
			\fill[figfloor] (-3,0) arc (180:0:3) -- (2,0) arc (0:180:2) -- cycle;
			\draw[figaux] (-3.6,0)--(3.6,0);
			\draw[line width=2pt] (-3,0)--(-2,0);
			\draw[line width=2pt] (2,0)--(3,0);
			\node[figlab] at (-2.5,-0.32) {$A$};
			\node[figlab] at (2.5,-0.32) {$B$};
			\draw[thick,black!70] (3,0) arc (0:180:3);
			\draw[thick,black!70] (2,0) arc (0:180:2);
			\draw[thick,figB!55] (2.2,0) arc (0:180:2.5);
			\draw[thick,figB!55] (2.9,0) arc (0:180:2.55);
			\draw[thick,figB] (2.5,0) arc (0:180:2.5);
			\draw[very thick,figO] (-2,0) arc (0:180:0.5);
			\draw[very thick,figO] (3,0) arc (0:180:0.5);
			\node at (0,-1.0) {\figpaneltext{a}{$x<\frac12$}};
		\end{scope}
		\begin{scope}[shift={(8.2,0)}]
			\fill[figfloor] (-3,0) arc (180:0:3) -- (0.4,0) arc (0:180:0.4) -- cycle;
			\draw[figaux] (-3.6,0)--(3.6,0);
			\draw[line width=2pt] (-3,0)--(-0.4,0);
			\draw[line width=2pt] (0.4,0)--(3,0);
			\node[figlab] at (-1.7,-0.32) {$A$};
			\node[figlab] at (1.7,-0.32) {$B$};
			\draw[thick,black!70] (3,0) arc (0:180:3);
			\draw[thick,black!70] (0.4,0) arc (0:180:0.4);
			\draw[thick,figB!55] (1.0,0) arc (0:180:1.8);
			\draw[thick,figB!55] (2.4,0) arc (0:180:1.6);
			\draw[thick,figB] (1.5,0) arc (0:180:1.5);
			\draw[very thick,figO] (-0.4,0) arc (0:180:1.3);
			\draw[very thick,figO] (3,0) arc (0:180:1.3);
			\node at (0,-1.0) {\figpaneltext{b}{$x>\frac12$}};
		\end{scope}
	\end{tikzpicture}
	\caption{The slice $T=0$ of the connected wedge of two intervals $A$ and $B$ (shaded), between the geodesic over $[a_1,b_2]$ and the geodesic over the gap $[b_1,a_2]$ (black). The geodesics of equal-time bilocals with one point in $A$ and the other in $B$ (blue) lie in this region and, as the two points vary, fill it. Each of them crosses the RT geodesic of $A$ and that of $B$ (orange) once. In a holographic CFT the entropy of $A\cup B$ is given by the two orange geodesics in (a), where the cross ratio is $x<\frac12$, and by the two black geodesics in (b), where $x>\frac12$. In both cases the equal-time bilocals that connect $A$ and $B$ fill the shaded region.}
	\label{fig:twoint}
\end{figure}

Let $A=[a_1,b_1]$ and $B=[a_2,b_2]$ be two intervals on the time slice $t=0$, with $a_1<b_1<a_2<b_2$, and let
\begin{equation}
	x = \frac{(b_1 - a_1)(b_2 - a_2)}{(a_2 - a_1)(b_2 - b_1)}
\end{equation}
be their cross ratio. In a holographic CFT the entropy of $A\cup B$ is computed for $x<\frac12$ by the RT geodesics of $A$ and $B$, and for $x>\frac12$ by the geodesics over $[a_1, b_2]$ and over the gap $[b_1, a_2]$, and the entanglement wedge of $A\cup B$ is connected only in the second phase~\cite{Headrick:2010zt, Hartman:2013mia, Faulkner:2013yia}. For free fermions the entropy is given by neither configuration~\cite{Casini:2005rm,Casini:2008wt}. Here we show that the scalar images of the bilocals with one point in $D(A)$ and the other in $D(B)$ fill the connected wedge, the region between the geodesic over $[a_1,b_2]$ and that over the gap, at every value of $x$ (\cref{fig:twoint}). Which surface, if any, computes the entropy is therefore decided by the dynamics and not by the map.

Define
\begin{align}
    m_o&=\frac{a_1+b_2}{2},&
    R_o&=\frac{b_2-a_1}{2},\\
    m_g&=\frac{b_1+a_2}{2},&
    R_g&=\frac{a_2-b_1}{2}.
\end{align}
For $u_1\in D(A)$ and $u_2\in D(B)$, the scalar
image satisfies \cref{eq:nullconditions}. Writing
$\xi=x^+$ and $\eta=-x^-$, we have
\begin{equation}
    z^2=(\xi-u_1^+)(-u_2^--\eta)
       =(\eta+u_1^-)(u_2^+-\xi).
\end{equation}
The diamond conditions are
\begin{equation}
    u_1^+,-u_1^-\in[a_1,b_1],\qquad
    u_2^+,-u_2^-\in[a_2,b_2].
\end{equation}
Since the two products involve independent endpoint
coordinates, such endpoints exist for $z>0$ if and
only if $\xi,\eta\in[a_1,b_2]$ and
\begin{align}
    z^2&\geq\max\big\{
    [\xi-b_1]_+[a_2-\eta]_+,
    [\eta-b_1]_+[a_2-\xi]_+
    \big\},\\
    z^2&\leq\min\big\{
    (\xi-a_1)(b_2-\eta),
    (\eta-a_1)(b_2-\xi)
    \big\},
\end{align}
where $[s]_+=\max(s,0)$. Using $\xi=X+T$ and $\eta=X-T$, these inequalities
are equivalent to
\begin{align}
    \sqrt{(X-m_o)^2+z^2}&\leq R_o-|T|,\\
    \sqrt{(X-m_g)^2+z^2}&\geq R_g+|T|.
\end{align}
These are precisely the conditions defining the
connected wedge. Since the scalar images of $\mathsf M$ sweep out
the entire spacelike geodesic for each pair of
endpoints, the bilocals connecting $D(A)$ and $D(B)$
fill the connected wedge at every cross ratio.

\bibliographystyle{JHEP}
\bibliography{paper1}

\end{document}